\documentclass[11pt, letterpaper]{article}

\usepackage[english]{babel}
\usepackage{mdframed}
\usepackage[most]{tcolorbox}

\usepackage{amsmath, amssymb, amsthm}
\theoremstyle{definition}
\newtheorem{definition}{Definition}
\newtheorem{assumption}{Assumption}
\theoremstyle{plain}

\theoremstyle{definition}
\usepackage{booktabs}
\usepackage{array}
\usepackage{multirow}
\usepackage{graphicx}
\usepackage{float}
\usepackage[section]{placeins}%

\usepackage{hyperref}
\usepackage[capitalize]{cleveref}
\usepackage{natbib}
\usepackage{xcolor}
\usepackage{geometry}
\usepackage[protrusion=true,expansion=false]{microtype}
\usepackage{enumitem}
\usepackage{titlesec}
\usepackage{listings}

\tcbuselibrary{listings, breakable, skins}

\definecolor{keyblue}{RGB}{30, 80, 160}
\definecolor{warnred}{RGB}{180, 50, 30}
\definecolor{codeGray}{RGB}{248, 248, 248}
\definecolor{framegray}{RGB}{160, 160, 160}
\definecolor{phasegreen}{RGB}{34, 120, 70}
\definecolor{buyerpurple}{RGB}{100, 50, 150}

\newtcolorbox{keybox}[1]{
  enhanced,
  colback=keyblue!5!white,
  colframe=keyblue!55!black,
  fonttitle=\bfseries\small,
  title={#1},
  breakable,
  left=6pt, right=6pt, top=4pt, bottom=4pt,
}

\newtcolorbox{warnbox}[1][Caution]{
  enhanced,
  colback=warnred!5!white,
  colframe=warnred!65!black,
  fonttitle=\bfseries\small,
  title={#1},
  breakable,
  left=6pt, right=6pt, top=4pt, bottom=4pt,
}

\newtcolorbox{phasebox}[1]{
  enhanced,
  colback=phasegreen!5!white,
  colframe=phasegreen!55!black,
  fonttitle=\bfseries\small,
  title={#1},
  breakable,
  left=6pt, right=6pt, top=4pt, bottom=4pt,
}

\newtcblisting{jsoncode}{
  colback=codeGray,
  colframe=framegray,
  listing only,
  listing options={
    basicstyle=\footnotesize\ttfamily,
    breaklines=true,
    showstringspaces=false,
    columns=fullflexible,
    keepspaces=true,
  },
  breakable,
  left=4pt, right=4pt, top=2pt, bottom=2pt,
}

\newtcblisting{pipelinecode}{
  colback=gray!6!white,
  colframe=gray!45,
  listing only,
  listing options={
    basicstyle=\small\ttfamily,
    breaklines=true,
    showstringspaces=false,
    columns=fullflexible,
    keepspaces=true,
  },
  breakable,
  left=4pt, right=4pt, top=2pt, bottom=2pt,
}

\newmdenv[
  linecolor=keyblue!45,
  backgroundcolor=keyblue!4,
  leftmargin=0pt,
  rightmargin=0pt,
  innerleftmargin=10pt,
  innerrightmargin=10pt,
  innertopmargin=6pt,
  innerbottommargin=6pt,
  roundcorner=4pt,
  linewidth=1pt,
]{notebox}

\titleformat{\section}{\large\bfseries}{\thesection}{1em}{}
\titleformat{\subsection}{\normalsize\bfseries}{\thesubsection}{1em}{}
\titlespacing{\section}{0pt}{14pt}{6pt}
\titlespacing{\subsection}{0pt}{10pt}{4pt}

\setlist[itemize]{noitemsep, topsep=3pt, left=0pt}
\setlist[enumerate]{noitemsep, topsep=3pt}

\hypersetup{
  colorlinks=true,
  linkcolor=keyblue,
  citecolor=phasegreen,
  urlcolor=keyblue!80!black,
}

\usepackage{setspace}
\graphicspath{{figures/}{Presentations/figures/}}
\crefname{assumption}{Assumption}{Assumptions}
\Crefname{assumption}{Assumption}{Assumptions}

\usepackage[normalem]{ulem}%
\definecolor{bruceblue}{HTML}{0088CC}%
\DeclareRobustCommand{\bruce}[1]{{\color{bruceblue}#1}}
\makeatletter
\DeclareRobustCommand{\bruceout}[1]{{\color{bruceblue}\bruce@boxrefs\sout{#1}}}
\definecolor{red}{rgb}{0,0,0}
\definecolor{bruceblue}{rgb}{0,0,0}
\definecolor{bluebottle}{rgb}{0,0,0}
\newtoks\bruce@toks
\def\bruce@boxrefs{\@for\bruce@cs:={cite,citet,citep,citealt,citealp,citeauthor,citeyear,ref,eqref,pageref,cref,Cref,autoref,footnote}\do{%
  \expandafter\let\csname bruce@orig@\bruce@cs\expandafter\endcsname\csname\bruce@cs\endcsname
  \expandafter\edef\csname\bruce@cs\endcsname{\noexpand\bruce@wrap\expandafter\noexpand\csname bruce@orig@\bruce@cs\endcsname}}}
\def\bruce@wrap#1{\bruce@toks{#1}\bruce@scan}
\def\bruce@scan{\@ifnextchar*{\bruce@star}{\@ifnextchar[{\bruce@opt}{\bruce@last}}}
\def\bruce@star*{\bruce@toks\expandafter{\the\bruce@toks*}\bruce@scan}
\def\bruce@opt[#1]{\bruce@toks\expandafter{\the\bruce@toks[{#1}]}\bruce@scan}
\def\bruce@last#1{\edef\bruce@tmp{\noexpand\mbox{\the\bruce@toks{\unexpanded{#1}}}}\bruce@tmp}
\makeatother

\title{General Intelligence versus Market Data in Agentic Commerce: Evidence from Bargaining on eBay}
\author{Matt Backus\textsuperscript{1} \and Dirk Bergemann\textsuperscript{2} \and Soheil Ghili\textsuperscript{2} \and Jianliang He\textsuperscript{2} \and Xinyang Hu\textsuperscript{2} \and Ralvi Isufaj\textsuperscript{3} \and Nitzan Mekel-Bobrov\textsuperscript{3} \and Alex Nus\textsuperscript{3} \and Bruce Wen\textsuperscript{2} \and Zhuoran Yang\textsuperscript{2}\\[1em]
  \small \textsuperscript{1}UC Berkeley \quad \textsuperscript{2}Yale University \quad \textsuperscript{3}eBay Inc.}
\date{\today}

\begin{document}

\maketitle

\begin{abstract}
\providecommand{\edit}[1]{\textcolor{red}{#1}}
In agentic commerce, AI agents make strategic decisions in markets on people's behalf. What makes an agent good at them: the general intelligence of a frontier model, or knowledge of the particular market? We study this question in bargaining on eBay's Best Offer platform. Using millions of bargaining sessions, we fine-tune a language model to clone how buyers and sellers bargain and what they write, and we use this clone of the market to bound traders' unobserved reservation prices, to put frontier large language models (LLMs) in the place of human traders, and to train a small bargaining agent of our own by reinforcement learning. Frontier LLMs bargain about as well as human sellers, and the strongest of them better than human buyers. Yet a small four-billion-parameter model trained against the clone outperforms every frontier LLM, and the human traders, on both sides of the market. Its edge is knowledge of the market, not tougher bargaining: as a seller, it closes more deals than human sellers and frontier models alike, and so raises the surplus of both sides rather than shifting it. Good AI bargaining is thus likely to be cheap and widespread, and a market's private data are likely to earn rents in the agentic economy that general intelligence does not compete away.
\end{abstract}

\providecommand{\edit}[1]{\textcolor{red}{#1}}

\newpage
\section{Introduction}
\label{sec:intro}

AI agents have begun to make economic decisions on people's behalf. Many of these decisions are strategic, in that the outcome depends on how the other side responds, and bargaining is a leading case. It is already being delegated: Meta's consumer agent, Muse, for instance, bargains for its users on Facebook Marketplace.

Two questions will decide how far this goes and who profits from it. Do such agents bargain better than the people they represent? And what makes an agent good at bargaining: the general intelligence of a frontier model, or knowledge of the particular market?

On the second question, a prominent view in AI holds that general models trained at scale eventually overtake specialized ones \citep{sutton2019bitter}. BloombergGPT, a model trained on financial data, was soon overtaken on financial tasks by GPT-4 \citep{wu2023bloomberggpt}.
There is evidence on the other side as well: \citet{tml2026expert} report that an open-weights model, fine-tuned on an investment firm's expert-labeled data, filters financial documents more accurately than frontier models do.
The question has not, to our knowledge, been examined for agentic commerce in a real market. There, a frontier model has likely learned the broad principles of strategy, but not the facts of the particular market: no internet corpus records how buyers on eBay or FB Marketplace respond to a seller's first counteroffer, whereas the platform's data do. Which matters more is not clear in advance. The answer also matters for how the gains from AI are divided. Economists have argued that the profits from generative AI will go to whoever controls the assets that complement the models, data among them, and not to the models as such \citep{azoulay2024old}. We measure what one such asset, a market's own data, is worth to a bargaining agent.

We answer both questions on eBay's Best Offer platform, on which bargaining in the United States alone carries about \$5 billion of trade a year (\cref{sec:setting}). Frontier large language models (LLMs) already bargain about as well as eBay's human traders. But a small open-weights model, once it is trained on the platform's data, bargains better than the frontier models and the humans alike. To a bargaining agent, the market's data are worth more than the size of the model.

Best Offer is eBay's bargaining format. A seller posts a list price and invites offers. A buyer makes an offer, the seller can accept, decline, or counter, and the exchange continues for up to five offers per side. Either side can attach a free-text message to any offer. Fewer than half of the bargaining sessions end in a deal. We proceed in two stages: we first build a clone of the market from its data, and we then use the clone to evaluate bargaining agents and to train one of our own.

In the first stage, we clone the market by fine-tuning a small open-weights LLM on about one million bargaining sessions to imitate the behavior of eBay's buyers and sellers across listings and bargaining situations. The clone is a model of behavior, not of preferences. It uses no reservation prices, and it does not assume that traders bargain optimally, an assumption we cannot make when the question is whether machines bargain better.  Its job is to provide accurate prediction of how buyers and sellers behave, i.e., generate model fit. The clone fits: in simulations of held-out bargaining sessions, in which the clone plays both sides, it reproduces the deal rate, the discounts, how long bargaining lasts, and the frequency and content of messages. This makes our clone of the Best Offer market a reliable lab to assess the performances of different bargaining strategies on both sides of the market.

Evaluating an AI agent on real-world trade is harder than doing so in typical academic application of AI agents such as board games. This is because, unlike in board games, the quality of a strategy in bargaining may depend on unobservable primitives. Suppose a seller sells a watch for \$1{,}000. If the buyer was willing to pay at most \$1{,}010, the seller did very well. If the buyer would have paid \$4{,}000, the seller left most of the surplus on the table. The buyer's willingness to pay decides which is true, and it is not recorded. We bound reservation prices by revealed preference, following \citet{freyberger2025bargaining}: a trader who makes or accepts an offer finds its price acceptable, and a trader who walks away from an offer for good does not. They create a distribution of how traders respond by pooling bargaining sessions over the same product. We, however, do so by simulating a range of offers to the clone which, by construction as an LLM, provides a conditional probability distribution over responses at the listing level. By these bounds, between 10 and 45 percent of the bargaining sessions with gains from trade, in which the buyer's reservation price exceeds the seller's, end without a deal. Where a deal is made, sellers capture between 53 and 89 percent of the surplus.

In the second stage, we let frontier LLMs, rule-based strategies, and a small model that we train by reinforcement learning (RL), which we call the RL agent, bargain against the clone, and compare what they earn against each other and against what humans earn. Each bargaining agent then plays the seller against the cloned buyers and the buyer against the cloned sellers on held-out listings, with a reservation price drawn from within the bounds. The human benchmark is the clone playing both sides. So that the RL agent cannot win by reward hacking, exploiting moves to which the clone answers unlike real traders, we train it against one clone and evaluate every bargaining agent against another, estimated on separate data.

Our first finding is that frontier LLMs already bargain about as well as humans, and better on one side of the market. As buyers, GPT-5.6 and Gemini 3.5 Flash earn 45 to 62 percent more surplus than human buyers. As sellers, no frontier model reliably earns more than human sellers. This asymmetry may reflect the division of surplus among humans: sellers already capture most of it, which leaves more for a better buyer to gain.

Our second finding is that the platform's data matter more than the size of the model. The small model trained against the clone earns more than every frontier LLM and more than the human traders on both sides of the market. As a seller, it earns about 40 percent more surplus than the best frontier model and nearly half again as much as human sellers. The advantage comes from the data, not from the model: untrained, the same model is the weakest bargaining agent we test.

What the RL agent has learned is how eBay's traders respond. As a seller, its edge is not a tougher price: its deals close below the frontier model's, though above the human sellers'. It closes more deals. Like a frontier model and unlike human sellers, the RL agent rarely walks away. And unlike a frontier model, it accepts a sufficiently attractive offer instead of countering it, because it knows that in this market a counteroffer risks losing the buyer. Unlike both humans and frontier models, it replies within minutes, because on this platform a buyer is more likely to stay after a quick reply. This is knowledge that a general-purpose model has no means of acquiring from its training data. Experienced traders have some of it: the gain from an AI seller is largest for the least experienced sellers, while the most experienced gain less than half as much from the RL agent and nothing from a frontier model. Because the agent's gains come from deals that would otherwise fail, it creates surplus rather than moving it: as a seller it raises total surplus by a third and leaves the buyer slightly better off than a human seller does, and as a buyer it raises total surplus by a quarter to a third at no cost to the seller. Gemini 3.5 Flash, by contrast, earns as a seller what human sellers earn but walks away from deals that both sides would have gained from, and total surplus falls.

We also carry out a robustness check on our evaluation that does not require inferring the humans' reservation prices. The idea is that a pair of AI agents, a buyer and a seller, is better at bargaining than humans overall if it turns a profit when the buyer agent purchases a number of items from humans in the market (or from their clones) and the seller agent then resells those items in the same market. The results of this alternative test agree with those above. The RL agent turns a profit once it has two attempts to resell an item, Gemini 3.5 Flash needs three, and the untrained model loses money with as many as four.

These findings suggest how the agentic economy will be organized. AI bargaining is likely to become common, because off-the-shelf models already bargain about as well as the people they would represent, and because the gains are not a transfer among a platform's users: delegating the seller side of the US market to the RL agent would add on the order of \$700 million a year to total surplus (\cref{sec:performance}). It is likely to be cheap, because a small open-weights model suffices once it is trained on the right data, which brings delegation within reach of the low-value transactions for which no one ever hired a bargaining agent. And the best bargaining agent in a market is likely to be built by whoever holds that market's data, typically the platform operator. Market data then earn rents that general intelligence does not compete away, and they shape how the gains from AI are distributed. Two limits apply. Our comparisons are run against the clone, not on the live market. And each bargaining agent is optimized against the strategies that humans use today, which will change as more traders delegate.

\Cref{sec:related} reviews the literature. \Cref{sec:setting,sec:data} describe the platform and the data, and \Cref{sec:framework} sets out the framework. \Cref{sec:imitation} builds the clone and tests its fit. \Cref{sec:reservation} bounds reservation prices and uses the bounds to measure the efficiency of bargaining and the division of surplus. \Cref{sec:performance} compares the bargaining agents, examines what the RL agent has learned, and asks who gains most from an AI bargaining agent. \Cref{sec:additional} reports the round-trip test and the role of messages, and \Cref{sec:conclusion} concludes.
\providecommand{\edit}[1]{\textcolor{red}{#1}}
\section{Related Literature}
\label{sec:related}

Our paper relates to three literatures: the economics of data and AI, the economics of bargaining, and AI bargaining agents.

\paragraph{The economics of data and AI.}
Our question is what a market's data are worth when general-purpose AI models are available to everyone. A literature in economics studies the economic value of data \citep[among others]{bergemann2018design,bergemann2019markets,jones2020nonrivalry}. A more recent one asks who will capture the returns to generative AI. \citet{azoulay2024old} argue that the returns go to whoever controls the assets that complement the models, data among them, and \citet{korinek2024concentrating} that economies of scale push the market for foundation models toward concentration.
Within AI, the corresponding question is whether general models make specialized ones redundant. A common reading of \citet{sutton2019bitter} is that they do: methods that scale with computation have repeatedly overtaken methods built on knowledge of the domain. BloombergGPT, a model trained on financial data \edit{\citep{wu2023bloomberggpt}}, was soon overtaken on \edit{most} financial tasks by GPT-4 \edit{\citep{li2023chatgpt}}.
Recent evidence points the other way: \citet{tml2026expert} report that an open-weights model, fine-tuned on an investment firm's expert-labeled data, filters financial documents more accurately than frontier models do.
Both of these comparisons concern the processing of financial text, where an answer is right or wrong whatever anyone else does. We contribute a measurement for agentic commerce, and specifically for bargaining, where an agent acts in a market and its payoff depends on how the other side responds. \edit{We measure the value of eBay's data by the surplus} that a bargaining agent trained on them earns over the same model without them, and over frontier models many times its size. \edit{Our results suggest that the data are valuable less as examples of expert judgment to imitate than as a record of how counterparties respond, against which a strategy can be optimized.}

\paragraph{Bargaining in economics.}
\edit{The economics of bargaining has a theoretical literature} \citep{nash1950bargaining,rubinstein1982perfect,chatterjee1983bargaining,myerson1983efficient} \edit{and an empirical one} \citep{keniston2011bargaining,backus2019cheap,backus2020sequential,larsen2021efficiency,freyberger2025bargaining,backus2026communication}, much of the latter set on eBay's Best Offer platform. We make three contributions to it. The first is to the methods for inferring reservation prices from behavior. \citet{freyberger2025bargaining} bound them by revealed preference\edit{, pooling the sessions of the same product}. We follow them, but \edit{take the responses that give the bounds from an imitation model of the market}, which gives bounds for each listing (\cref{sec:reservation}). We use the bounds to bound how the surplus from trade is divided between buyers and sellers, and we complement them with a test that needs no reservation prices at all (\cref{subsec:arbitrage}). The second is a set of counterfactuals: we put AI bargaining agents in the place of the traders on one side of the market, and measure what they would earn there and which traders would gain most from them (\cref{sec:performance}). The third concerns language. \citet{backus2026communication} show that the introduction of messages on eBay Germany reduced bargaining breakdown. We model the messages that accompany offers, and examine when a message pays (\cref{subsec:language}).

\paragraph{AI bargaining agents.}
\edit{The third literature studies} AI agents in strategic settings: agents that outperform humans in games \citep{campbell2002deep,silver2016mastering,silver2017mastering,moravcik2017deepstack,brown2018superhuman,brown2019superhuman}, models of human play \citep{mcilroy2020aligning,jacob2022modeling}, rule-based and learned bargaining agents \citep{faratin1998negotiation,baarslag2013tit,lewis2017deal,he2018decoupling}, LLMs as bargaining agents \citep{fu2023improving,davidson2024evaluating,bianchi2024well,xia2024measuring,qian2025strategic,bergemann2026training,zhu2026piearena}, and algorithms and LLMs as economic agents more broadly \citep{calvano2020artificial,horton2023large,fish2024algorithmic}. Two papers are closest to ours. Cicero reached \edit{human-level play} in Diplomacy, a game that requires negotiating in natural language, by combining a language model of human play with strategic planning \citep{meta2022human}. \citet{green2022science} train a reinforcement learning agent against a learned model of eBay buyers and sellers, and find that strategies derived from it outperform human traders.

\edit{Like these two papers, we learn a model of human play from data and optimize against it. Most recent work on LLM bargaining agents does not: it prompts general models, or trains them by reinforcement learning against other LLMs, simulated counterparties, or themselves, with valuations set by the researcher \citep{bergemann2026training,liu2026instructing,liu2026strategic,liu2026learning,tabacof2026small,liu2026spiral}; earlier work on negotiation dialogue trained against models of crowd workers in laboratory games \citep{lewis2017deal,he2018decoupling,chawla2023selfish}. Our results suggest that in a real market the model of the market is what matters: a small model trained against it outperforms the frontier models.}

\edit{We also develop the approach in four ways. First, the model of the market and our agents are language models: the clone reads the listing and the messages that accompany offers and writes its own, and our agents write messages too, where the agents of \citet{green2022science} bargain over prices only. Second, we use the clone's probability of each of its replies to plan exactly rather than by simulation. A planner that looks ahead with these probabilities supplies the play from which our agent first learns, before reinforcement learning \citep{schulman2017proximal,ouyang2022training,shao2024deepseekmath,guo2025deepseek}, and at play time it searches among the moves the trained agent proposes, in the spirit of AlphaGo \citep{silver2016mastering}. Third, we guard against reward hacking \citep{skalse2022defining,gao2023scaling}. In training, moves that real traders almost never make, to which the clone's replies cannot be trusted, end the session as a failure; in evaluation, every agent plays a second clone, estimated on separate sessions, rather than the one it was trained against. Fourth, we compare the agents with the human traders on the same listings, as the clone represents them, with reservation prices bounded from the clone's responses rather than assigned by the researcher.}
\providecommand{\edit}[1]{\textcolor{red}{#1}}
\section{Setting: eBay's Best Offer}
\label{sec:setting}

Our setting is eBay, one of the largest online marketplaces in the world. Traders on eBay range from individuals who buy or sell a few items a year to high-volume businesses. Most listings are sold at a fixed price. A seller who posts a fixed price can also enable \emph{Best Offer}, which lets buyers propose a lower price and bargain over it. Best Offer is used for a large share of listings and across nearly every product category, which makes it one of the largest settings of bilateral bargaining for which data exist \citep{backus2020sequential}: about 140 million bargaining sessions a year in the United States alone (\cref{sec:data}).

\begin{figure}[t]
  \centering
  \includegraphics[width=\linewidth]{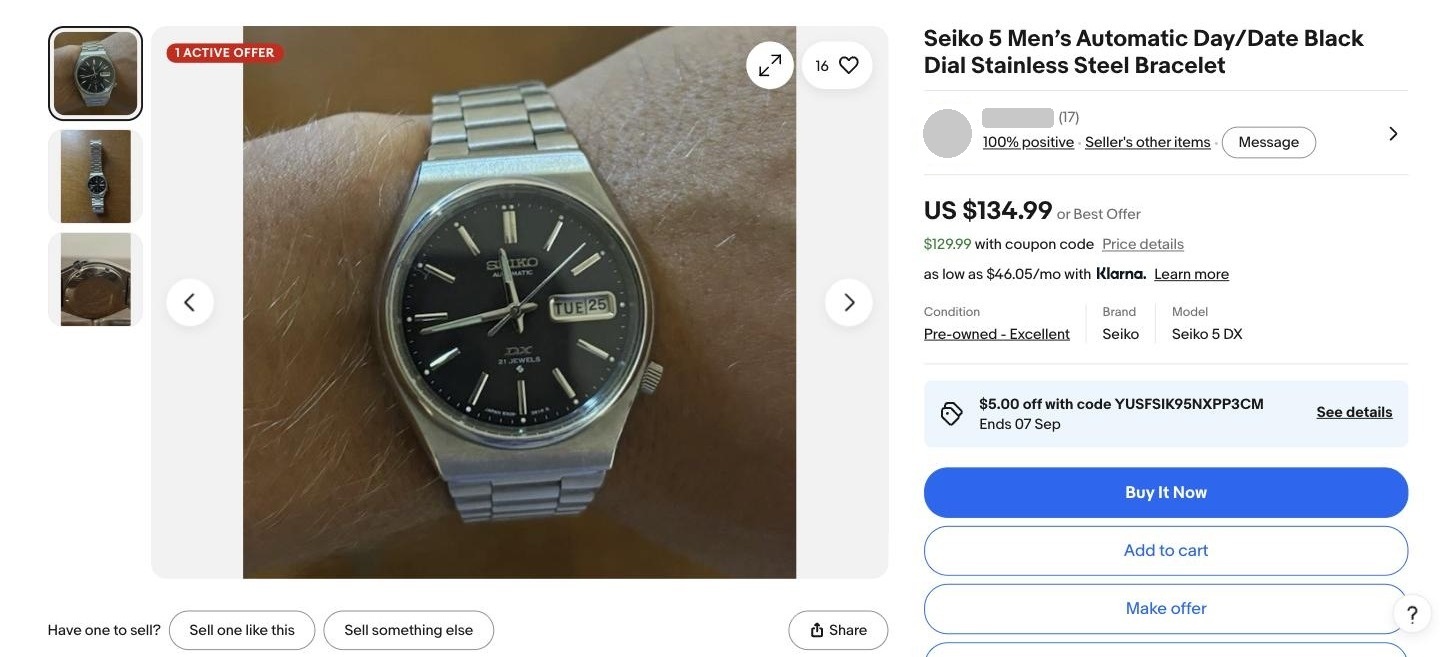}
  \caption{A Best Offer listing on eBay. The seller posts a price (``US \$134.99 or Best Offer''). A buyer can buy immediately at that price or click ``Make offer'' to propose a lower one. The badge on the photo shows that one offer is already pending on the listing.}
  \label{fig:listing}
\end{figure}

\paragraph{The rules.}
\Cref{fig:listing} shows a typical listing: a used watch posted at \$134.99 ``or Best Offer.'' A buyer who wants the watch has two options. They can buy it outright at the posted price, or they can make an offer. An offer is a commitment: if the seller accepts it, the buyer has agreed to buy at that price. The seller can accept the offer, decline it, or reply with a counteroffer. A counteroffer puts the choice back with the buyer, who can accept, decline, or counter in turn. The exchange continues until one side accepts, one side declines, an offer expires without an answer, or the limit on the number of counteroffers is reached. Each side can make at most five counteroffers, and unanswered offers expire: a buyer's offer after 24 hours, a seller's counteroffer after 96 hours. Within these windows each side chooses when to answer as well as how, at once or days later, and either side can walk away at any point, which ends the bargaining without a trade.
Throughout, the buyer can still end the bargaining by buying at the posted price.

\begin{table}[t]
  \centering
  \small
  \caption{An example bargaining session (abridged)}
  \label{tab:example}
  \begin{tabular}{@{}lrl@{}}
    \toprule
    \multicolumn{3}{@{}l}{\textbf{Listing:} Apple MacBook Air M3, refurbished, posted at \$720} \\
    \midrule
    & \textbf{Offer} & \textbf{Message} \\
    \midrule
    Buyer  & \$650 & \emph{``would you consider \$650 for one of these?''} \\
    Seller & \$700 & \\
    Buyer  & \$675 & \emph{``Can you take \$675 for this unit? Thanks''} \\
    Seller & \$700 & \emph{``our best''} \\
    Buyer  & \$690 & \emph{``Can you take \$690 for one of these? Thanks''} \\
    Seller & \$700 & \\
    Buyer  & \multicolumn{2}{l}{Accepts \$700} \\
    \bottomrule
  \end{tabular}
\end{table}

\paragraph{Messages.}
Either side can attach a short free-text message to an offer. \Cref{tab:example} shows real bargaining over a refurbished laptop posted at \$720. The buyer opens at \$650 with a polite question. The seller counters at \$700 and holds there for the rest of the bargaining, adding only ``our best'' to one of the counteroffers. The buyer raises the offer twice, each time with a message asking the seller to meet them, and finally accepts \$700. The exchange is longer and wordier than most: most bargaining sessions carry no message, and more than half end with one side walking away (\cref{sec:data}). It is typical in that most of the information passes through the prices rather than the words. Where messages appear, they are brief and do identifiable things: they propose a compromise, state a limit, or express thanks. \Cref{sec:data} documents how common messages are and what they say.

\paragraph{Why Best Offer.}
Three features make Best Offer the right market for our question. First, it is a significant market in its own right: bargaining on it in the United States alone carries about \$5 billion of trade a year.\footnote{About 140 million bargaining sessions a year (\cref{subsec:sample}), 42 percent of which end in a deal, at a mean accepted price of \$87.} Second, it captures the tension in the question, because both contenders have a shot. Trades like these can benefit from principles of bargaining that a large model learns in training, and the rules are simple enough for it to play from a description; at the same time, how this market operates, when its buyers walk away, what a message does, how fast to reply, is something a model exposed to its data can learn and a general one cannot know in advance. Third, the challenges of developing and evaluating AI bargaining agents here, above all that the preferences by which bargaining is scored, the seller's cost and the buyer's valuation, are not recorded, exist in other markets too. Best Offer's structure, a sequence of offers and refusals under a posted price, makes them tractable, so the methods developed here can travel even where the results do not.

The next section describes the data we have on this market and what they show about how its traders bargain.

\providecommand{\edit}[1]{\textcolor{red}{#1}}
\section{Data and Descriptives}
\label{sec:data}

\subsection{Sample Construction}
\label{subsec:sample}

Our data are eBay's internal records of Best Offer bargaining from March 1 to 10, 2026: 6.6 million sessions worldwide, 4.2 million of them from the United States, where our analysis is set.\footnote{The data were provided under a research agreement between Yale University and eBay that follows the PBOS (``Protect the Business, Open-Source the Science'') framework \citep{bergemann2026pbos}. The framework treats pre-training artifacts, such as model architectures, training code, and benchmarks, as open science, and models trained on eBay's proprietary data as eBay's intellectual property.}
Each record is one session, the bargaining between one buyer and one seller over one listing. It holds the listing (title, category, condition, list price, shipping terms, photos, watchers, and days since posting), a profile of each trader (feedback, volume over the past year, tenure, and for sellers business and top-rated status), and the bargaining itself: a timestamped sequence of every offer, counteroffer, acceptance, decline, and retraction, with the text of any message.

We drop sessions with structural defects, such as an offer above the list price, and sessions whose messages an LLM review finds garbled or misattached (\cref{app:data}); 3.9 million US sessions remain, or about 140 million a year at this rate. From these we draw a uniform random sample of about one million sessions, hold out 10,000, and train the imitation model of \cref{sec:imitation} on the rest. The descriptive statistics below use the training sample; the held-out sample serves wherever a comparison with the data needs sessions the model has not seen. \Cref{app:data} gives the exact counts and the second sample on which the evaluation clone of \cref{sec:performance} is trained.

\subsection{Message Labels}
\label{subsec:labels}

\paragraph{The label set.}
Messages are free text, and we need a way to describe what they do. We label every message with the bargaining moves it makes, using a fixed set of 28 labels in seven groups (\cref{tab:labels}). We built the set from the data by reading messages and grouping recurring moves. The groups cover justifying a price, creating time or availability pressure, anchoring a position, building a relationship, setting the tone, handling the mechanics of the deal, and making threats. Labels are not mutually exclusive, and one message can carry several. For example, a seller message such as ``Thanks for your offer. This is the lowest I can go'' both expresses gratitude and declares a firm limit.

\begin{table}[t]
  \centering
  \small
  \caption{Message labels: 28 bargaining moves in 7 groups}
  \label{tab:labels}
  \begin{tabular}{@{}p{0.27\linewidth}p{0.66\linewidth}@{}}
    \toprule
    \textbf{Group} & \textbf{Labels} \\
    \midrule
    Price justification & market data; item value; defects \\
    Availability pressure & competition; item availability; deal availability \\
    Position anchoring & final position; invoke compromise; cost limit (seller, firm); cost limit (seller, soft); cost limit (buyer) \\
    Relationship and trust & credibility; rapport; personal story \\
    Communication and tone & hope; apology; gratitude (opening); gratitude (closing); cost rationale; conduct rationale; request information; challenge a claim \\
    Deal mechanics & shipping terms; other terms; disclose terms; signal readiness to close; bundle or volume \\
    Threats & threaten to report \\
    \bottomrule
  \end{tabular}

  \medskip
  \begin{minipage}{0.93\linewidth}
    \footnotesize \textit{Notes:} Labels are multi-hot: a single message can carry several labels. Full definitions, with boundary rules and examples, are in \cref{app:labels}.
  \end{minipage}
\end{table}

\paragraph{How labels are assigned.}
An LLM assigns the labels in two passes, first flagging and then pruning. In both passes it sees the bargaining up to the message, the message and the offer it accompanies, and the definitions of the 28 labels. In the first pass it flags every label that may apply, generously; in the second it reviews each flagged label against its definition and keeps only those that clearly apply, which makes the labeling strict. The LLM's labels agree closely with those of human annotators.\footnote{Two human annotators labeled 346 messages independently, each free to assign any number of labels. Against their labels, the LLM's have a precision of 0.95 and a recall of 0.88, and all three assign exactly the same set of labels to 75.3 percent of the messages.}

\subsection{Summary Statistics}
\label{subsec:summary}

\Cref{tab:summary} summarizes the sessions. Fewer than half end in a deal, 42 percent, and the median successful deal closes 19 percent below the list price. Sessions are short, two rounds at the median whether or not they succeed, because the first exchange decides most of them. A seller who likes the opening offer takes it, and about a third do; most of the rest end the bargaining on the spot, by declining or quitting, and only a fifth counter. Countering is a gamble: half of the buyers who receive a counteroffer leave, and most failed sessions in the data end the same way, with the buyer walking away. It is also the one move that takes time. Acceptances and declines come within minutes, while a seller who counters takes an hour at the median to do so. What a bargaining agent does with the opening offer, and how quickly, is therefore an important part of the bargaining strategy.

\begin{table}[htbp]
  \centering
  \small
  \caption{Summary statistics}
  \label{tab:summary}
  \begin{minipage}[t]{0.485\linewidth}\vspace{0pt}\footnotesize
  \begin{tabular}{@{}>{\raggedright\arraybackslash}p{\dimexpr\linewidth-1.3cm\relax}@{\hspace{4pt}}r@{}}
    \toprule
    \multicolumn{2}{@{}l}{\emph{Panel A: Outcomes}} \\
    \midrule
    Deal rate & 42.2\% \\
    Discount from list price, given a deal: mean & 21.2\% \\
    \quad median & 19.2\% \\
    \quad standard deviation & 12.7\% \\
    Rounds, given a deal: mean (median) & 2.7 (2) \\
    Rounds, given no deal: mean (median) & 2.5 (2) \\
    \bottomrule
  \end{tabular}
  \end{minipage}\hfill
  \begin{minipage}[t]{0.485\linewidth}\vspace{0pt}\footnotesize
  \begin{tabular}{@{}>{\raggedright\arraybackslash}p{\dimexpr\linewidth-1.75cm\relax}@{\hspace{4pt}}r@{}}
    \toprule
    \multicolumn{2}{@{}l}{\emph{Panel B: Messages}} \\
    \midrule
    Offers carrying a message & 2.6\% \\
    Sessions with at least one message & 4.1\% \\
    Buyer opening offers carrying a message & 1.4\% \\
    Deal rate, sessions with / without a message & 28\% / 43\% \\
    Deal rate after a buyer opening with a message & 29\% \\
    \bottomrule
  \end{tabular}
  \end{minipage}

  \bigskip
  \begin{minipage}[t]{0.485\linewidth}\vspace{0pt}\footnotesize
  \begin{tabular}{@{}>{\raggedright\arraybackslash}p{\dimexpr\linewidth-1.75cm\relax}@{\hspace{4pt}}r@{}}
    \toprule
    \multicolumn{2}{@{}l}{\emph{Panel C: Timing}} \\
    \midrule
    Reply time, median: buyer / seller (minutes) & 3 / 7 \\
    Replies within an hour: buyer / seller & 69\% / 69\% \\
    Seller's first counteroffer, median (minutes) & 58 \\
    \quad within 5 minutes / after more than an hour & 20\% / 49\% \\
    Buyer replies taking more than a day & 7.2\% \\
    Time from opening offer to deal, median (minutes) & 58 \\
    \bottomrule
  \end{tabular}
  \end{minipage}\hfill
  \begin{minipage}[t]{0.485\linewidth}\vspace{0pt}\footnotesize
  \begin{tabular}{@{}>{\raggedright\arraybackslash}p{\dimexpr\linewidth-2.9cm\relax}@{\hspace{4pt}}r@{}}
    \toprule
    \multicolumn{2}{@{}l}{\emph{Panel D: How sessions end}} \\
    \midrule
    Buyer accepts / seller accepts & 5.7\% / 36.4\% \\
    Buyer quits / seller quits & 43.1\% / 14.7\% \\
    Seller's answer to the opening offer: & \\
    \quad accepts / counters / declines / quits & 31 / 22 / 35 / 13\% \\
    Buyer's answer to the seller's first counteroffer: & \\
    \quad accepts / counters / declines / walks away & 21 / 27 / 13 / 40\% \\
    \bottomrule
  \end{tabular}
  \end{minipage}

  \medskip
  \begin{minipage}{\linewidth}
    \footnotesize \textit{Notes:} Training sample of 970,826 sessions. Rounds count substantive turns: offers, counteroffers, acceptances, and declines. A reply time is the time since the other side's last move. Panel D: a deal is credited to the side that accepts; without a deal, the side whose move ends the bargaining quits, a buyer's decline of a counteroffer and a buyer's departure after a seller's decline included. A seller's or buyer's answer is its first move after the other side's offer. The deal rates with and without a message are from the held-out sample.
  \end{minipage}
\end{table}

\paragraph{Messages.}
Messages are rare: fewer than 3 percent of offers carry one, and in 96 percent of sessions nobody writes. Rare as they are, they are not random. \Cref{tab:moves} lists the most common moves. Buyers most often state a limit on what they will pay, thank the seller, or tell a personal story; sellers thank the buyer, state a limit, soft or firm, or propose to meet halfway, and pack more moves into a message than buyers do. Messages, in short, explain and soften price moves: they say why a price is what it is, and say it politely. The few sessions that carry a message close less often than those that do not, 28 percent against 43; the message need not be the cause, since a session in trouble is one in which a trader has reason to write.

\begin{table}[t]
  \centering
  \small
  \caption{Most common message moves}
  \label{tab:moves}
  \begin{tabular}{@{}lc@{\hspace{2em}}lc@{}}
    \toprule
    \multicolumn{2}{@{}c}{\textbf{Buyers}} & \multicolumn{2}{c@{}}{\textbf{Sellers}} \\
    \cmidrule(r{1em}){1-2}\cmidrule(l){3-4}
    Move & Share & Move & Share \\
    \midrule
    Cost limit (buyer) & 16.5\% & Gratitude (opening) & 26.3\% \\
    Gratitude (closing) & 15.5\% & Cost limit (soft) & 25.3\% \\
    Personal story & 15.1\% & Cost limit (firm) & 20.9\% \\
    Hope & 13.1\% & Gratitude (closing) & 18.1\% \\
    Signal readiness & 12.5\% & Invoke compromise & 15.6\% \\
    Shipping terms & 12.4\% & Market data & 14.0\% \\
    Request information & 11.4\% & Shipping terms & 12.4\% \\
    Gratitude (opening) & 11.1\% & Cost rationale & 12.0\% \\
    \bottomrule
  \end{tabular}

  \medskip
  \begin{minipage}{0.75\linewidth}
    \footnotesize \textit{Notes:} Share of labeled message turns carrying each label (15,908 buyer turns, 22,106 seller turns, training sample). Shares do not sum to 100 percent because a message can carry several labels. Rapport, the move the RL seller of \cref{subsec:language} uses most, is on 3.9 percent of the sellers' turns.
  \end{minipage}
\end{table}

\paragraph{Heterogeneity.}
How bargaining unfolds varies across sessions; \cref{tab:heterogeneity} splits the deal rate and the median discount by category, list price, and trader. Across the ten categories, the deal rate ranges from 31 to 52 percent and the median discount from 14 to 22 percent, and other dimensions show as much variation or more. Listings in the highest fifth of list prices (regardless of category) close far less often than those in the lowest, 23 percent against 55, and at a smaller discount, 15 percent against 22. Trader experience also causes heterogeneity in outcomes. Experienced buyers close deals more often than inexperienced ones, 45 percent against 35, and business sellers more often than other sellers, half against two fifths. These differences suggest that success in bargaining requires adapting to circumstances: what is being sold, at what price, and with whom. Whether the way to do so can be learned from public data (using frontier intelligence) or requires this market's own records (perhaps even without frontier intelligence) is the question the rest of the paper takes up.

\begin{table}[htbp]
  \centering
  \small
  \caption{Outcomes differ by what is sold, at what price, and by whom}
  \label{tab:heterogeneity}
  \begin{minipage}[t]{0.535\linewidth}\vspace{0pt}\footnotesize
  \begin{tabular}{@{}>{\raggedright\arraybackslash}p{\dimexpr\linewidth-3.82cm\relax}@{\hspace{4pt}}r@{\hspace{6pt}}r@{\hspace{6pt}}r@{}}
    \toprule
    & Share & Deal & Discount \\
    & (\%) & rate (\%) & (\%) \\
    \midrule
    \multicolumn{4}{@{}l}{\emph{Panel A: Category}} \\
    Clothing, shoes \& accessories & 20.2 & 52.0 & 21.5 \\
    Sports cards \& memorabilia & 19.9 & 36.3 & 20.0 \\
    Toys \& hobbies & 13.3 & 32.7 & 16.0 \\
    Collectibles & 8.7 & 51.1 & 20.0 \\
    Home \& garden & 4.4 & 44.5 & 15.9 \\
    Computers \& networking & 3.9 & 30.5 & 14.7 \\
    Sporting goods & 3.9 & 40.3 & 16.6 \\
    Jewelry \& watches & 3.6 & 41.0 & 18.7 \\
    Health \& beauty & 2.9 & 44.3 & 15.0 \\
    Business \& industrial & 2.3 & 48.2 & 16.0 \\
    \midrule
    \multicolumn{4}{@{}l}{\emph{Panel B: List price}} \\
    Lowest fifth & 20.0 & 55.5 & 21.2 \\
    Highest fifth & 20.0 & 22.4 & 14.9 \\
    \bottomrule
  \end{tabular}
  \end{minipage}\hfill
  \begin{minipage}[t]{0.42\linewidth}\vspace{0pt}\footnotesize
  \begin{tabular}{@{}>{\raggedright\arraybackslash}p{\dimexpr\linewidth-3.82cm\relax}@{\hspace{4pt}}r@{\hspace{6pt}}r@{\hspace{6pt}}r@{}}
    \toprule
    & Share & Deal & Discount \\
    & (\%) & rate (\%) & (\%) \\
    \midrule
    \multicolumn{4}{@{}l}{\emph{Panel C: Trader}} \\
    \multicolumn{4}{@{}l}{Sellers, by feedback ratings} \\
    \quad bottom quarter & & 32.3 & 16.7 \\
    \quad top quarter & & 47.6 & 19.9 \\
    \multicolumn{4}{@{}l}{Buyers, by feedback ratings} \\
    \quad bottom quarter & & 37.6 & 19.1 \\
    \quad top quarter & & 47.9 & 19.2 \\
    \multicolumn{4}{@{}l}{Sellers, by type} \\
    \quad other & & 41.7 & 18.7 \\
    \quad business & 12.7 & 49.4 & 20.0 \\
    \midrule
    All sessions & 100 & 42.2 & 19.2 \\
    \bottomrule
  \end{tabular}
  \end{minipage}

  \medskip
  \begin{minipage}{\linewidth}
    \footnotesize \textit{Notes:} Training sample of 970,826 sessions, as in \cref{tab:summary,tab:moves}. Discount: the median discount from the list price among deals. Panel A: the ten categories of the benchmark sample of \cref{sec:reservation,sec:performance}. The fifths of the list price are cut at \$17, \$33, \$68 and \$180. Panel C splits traders as \cref{subsec:division,sec:performance} do: the bottom and top quarters by number of feedback ratings, cut at 85 and 2,922 ratings for sellers and at 61 and 778 for buyers. Traders whose profile field is missing are omitted from the split that uses it.
  \end{minipage}
\end{table}

\section{Framework}
\label{sec:framework}

This section sets out the framework. \Cref{subsec:notation} defines the bargaining game formally. \Cref{subsec:empirical} uses these definitions to explain why a bargaining agent cannot be evaluated or trained directly on the data, and how our two-stage approach gets around this.

\subsection{Notation and Definitions}
\label{subsec:notation}

\paragraph{Players and states.}
Consider a single listing on the Best Offer platform and bargaining over it between one buyer and the seller. We index the two players by $i \in \{b, s\}$ and write $-i$ for the other player. Bargaining proceeds in turns $k = 1, 2, \dots$. At each turn one player acts, and the next turn belongs to whoever is due to respond.

\begin{definition}[Public state]
\label{def:state}
The public state at turn $k$ is
\[
  s_k = \bigl(L,\; P_b,\; P_s,\; H_k,\; \rho_k,\; \tau_k\bigr),
\]
where $L$ is the listing (title, category, condition, list price $p_0$, shipping terms, and the other listing attributes described in \cref{subsec:sample}); $P_b$ and $P_s$ are the buyer's and seller's profiles; $H_k = \bigl((\rho_j, a_j, \tau_j)\bigr)_{j<k}$ is the history of earlier turns, recording who acted, what they did, and when; $\rho_k \in \{b, s\}$ is the player due to act; and $\tau_k$ is the calendar time at turn $k$. We write $\mathcal{S}$ for the set of public states and $\mathcal{S}_i \subset \mathcal{S}$ for the states at which player $i$ acts.
\end{definition}

The public state is what both players can see. It could be enlarged. For example, adding the state of concurrent bargaining over similar items would allow us to capture some strategic aspects of many-to-many markets, such as a buyer bargaining with several sellers at once. We do not pursue this here.

\paragraph{Actions.}
\begin{definition}[Action]
\label{def:action}%
An action is a quadruple $a_k = (\alpha_k,\, p_k,\, m_k,\, r_k)$. The first element, action type $\alpha_k$, is a member of the set
\[
  \mathcal{A} = \{\texttt{offer},\; \texttt{accept},\; \texttt{decline},\; \texttt{message\_only},\; \texttt{no\_response},\; \texttt{terminate}\}.
\]
The price $p_k > 0$ is specified when $\alpha_k = \texttt{offer}$ and is empty otherwise. The message $m_k$ is a free-text string, possibly empty. The reply time $r_k$ is the time the player takes to act, measured from the other player's last move, so that $\tau_k$ is $\tau_{k-1} + r_k$; a player chooses when to reply as well as what to do. The platform's rules determine which actions are feasible at each state, for example whether there is a standing offer to accept or whether a player has used up their counteroffers. We write $\mathcal{A}(s_k)$ for the set of feasible actions at $s_k$.
\end{definition}

\texttt{Accept} closes the deal at the standing offer, and \texttt{terminate} ends the bargaining without one. \texttt{Decline} rejects the standing offer but leaves the bargaining open (in practice a buyer's decline of a counteroffer almost always ends it, and our simulations treat it so; \cref{app:protocol}), and \texttt{no\_response} is a deliberate silence that leaves it suspended.

\paragraph{Terminal states.}
\begin{definition}[Terminal state]
\label{def:terminal}
A public state is \emph{terminal} if bargaining can no longer continue: a player has accepted or terminated, or the platform has closed the session because an offer expired or the counteroffer limit was reached. We write $\mathcal{S}^T$ for the set of terminal states. A terminal state $s \in \mathcal{S}^T$ determines the outcome of the bargaining: whether a deal occurred, $d(s) \in \{0, 1\}$; and, if so, the price $p(s)$ and the time of trade $\tau(s)$.
\end{definition}

Because a terminal state contains the full history, it records not only the outcome but also how the bargaining reached it: how many rounds it took, how long it lasted, and what was said.

\paragraph{Types and payoffs.}
\begin{definition}[Private type]
\label{def:type}
Each player $i$ has a private type $\theta_i \in \Theta_i$, known to $i$ but not to $-i$. The type is fixed for the duration of the bargaining.
\end{definition}

The type collects everything about a player that affects their preferences over outcomes and that the other player cannot see. In our analysis we specify it as a reservation price: $\theta_b = v$ for the buyer, where $v$ is the buyer's willingness to pay, and $\theta_s = c$ for the seller, where $c$ is the seller's cost. The type could be richer. It could include preferences on timing (e.g., time discounting or a deadline,)preferences over shipping options, for instance, or preference parameters over the product's features.%

\begin{definition}[Payoff function]
\label{def:payoff}
Player $i$'s payoff function $u_i : \Theta_i \times \mathcal{S}^T \to \mathbb{R}$ assigns a real-valued payoff to each combination of the player's type and a terminal state.
\end{definition}

With the types above, the payoffs we use are
\begin{equation}
  u_b(\theta_b, s) = d(s)\,\bigl(v - p(s)\bigr),
  \qquad
  u_s(\theta_s, s) = d(s)\,\bigl(p(s) - c\bigr).
  \label{eq:payoffs}
\end{equation}

This formula normalizes the payoff under no trade to zero. Because the terminal state contains the full history, the payoff could also account for the costs of bargaining itself, such as the time spent or the number of rounds.

With the definitions of actions and payoffs at hand, we next turn to strategies and responses.

\paragraph{Strategies and best responses.}
\begin{definition}[Strategy]
\label{def:strategy}
A strategy for player $i$ is a function $\sigma_i : \mathcal{S}_i \to \Delta(\mathcal{A})$ that assigns to each public state at which $i$ acts a probability distribution over actions, supported on the feasible actions $\mathcal{A}(s)$.
\end{definition}

A strategy is defined on public states alone, without reference to the player's type. This involves no loss of generality.\footnote{Because the type is fixed during the bargaining, a player's type simply determines which strategy they follow: a type-contingent plan is a rule $\theta_i \mapsto \sigma_i^{\theta_i}$, and each $\sigma_i^{\theta_i}$ is a strategy in the sense of \cref{def:strategy}.} It also has a useful consequence. A population of players with different types, each following their own strategy, behaves toward its counterparties as a single strategy in the sense of \cref{def:strategy}. We return to this property in \cref{sec:imitation}.

Given the listing and the two profiles, a pair of strategies $(\sigma_b, \sigma_s)$ induces a probability distribution over terminal states. We write $\mathbb{E}_{\sigma_b, \sigma_s}$ for expectations under this distribution.

\begin{definition}[Best response]
\label{def:br}
A strategy $\sigma_i^\ast$ is a best response for type $\theta_i$ to the strategy $\sigma_{-i}$ of the other player if
\[
  \sigma_i^\ast \in \arg\max_{\sigma_i}\; \mathbb{E}_{\sigma_i, \sigma_{-i}}\bigl[u_i(\theta_i, s)\bigr],
\]
where the expectation is over terminal states $s$.
\end{definition}

A seller best response to a buyer strategy, and a buyer best response to a seller strategy, are defined in the same way. With these definitions, the definition of a Bayesian Nash equilibrium is immediate: each type of each player follows a strategy that is a best response to the other player's strategy, given what that type knows. We do not state it formally, because our analysis does not take that route, for reasons we explain next.%

With the formal notation in hand, we turn to the design of the empirical framework.

\subsection{Empirical Framework}
\label{subsec:empirical}

\begin{figure}[htb]
  \centering
  \includegraphics[width=0.92\linewidth]{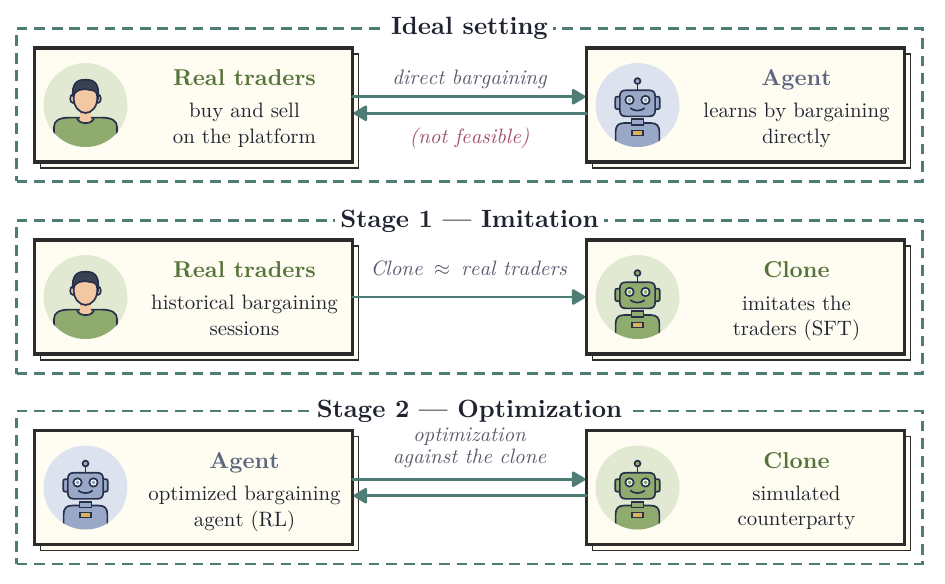}
  \caption{The two-stage design. Ideally, an agent would learn by bargaining with real traders. Instead, Stage 1 trains a clone that imitates the traders, and Stage 2 optimizes the agent against the clone.}
  \label{fig:twostage}
\end{figure}

The ideal way to train a bargaining agent for the eBay market would be ``online learning'': to try different bargaining strategies on real transactions on the platform and reinforce those that perform best. Likewise, the ideal setting to evaluate the performance of such an agent against those of frontier models would be to deploy both model types in the field. This, without a prior analysis, would be expensive. We therefore follow a two-stage procedure: first imitation, then optimization/evaluation. The imitation stage learns a model that clones the behavior of the market. If the clone is faithful, a seller (buyer) agent that performs well in simulation against our clone of the market's buyers (sellers) is likely to perform well when deployed in the real market as well. This two-stage design has been used before, by \citet{meta2022human} in Diplomacy and by \citet{green2022science} on eBay.\footnote{It also resembles the conventional approach in empirical economics of first estimating a model and then using it for counterfactual analysis, with one difference: we estimate behavior, the strategy $\bar\sigma_i$, rather than primitives, which we bound only afterwards and only to evaluate bargaining agents (\cref{sec:reservation}).} \Cref{fig:twostage} illustrates the design.

\section{Imitating the Market}
\label{sec:imitation}

This section carries out the first of the two stages: it builds the clone of the market against which every bargaining agent is later trained and scored. We do not estimate a structural model, which would require assuming that traders decide optimally, an assumption we must avoid given our research questions. We learn instead the strategy of the market's \emph{representative} buyer and seller, which is well defined because a mixture of strategies (\cref{def:strategy}) is itself a strategy. We denote it by $\bar\sigma_i$, where
\begin{equation}
  \bar\sigma_i(a \mid s) = \Pr\nolimits^{D}\bigl(a_k = a \mid s_k = s\bigr), \qquad s \in \mathcal{S}_i,
  \label{eq:rep-strategy}
\end{equation}
and $\Pr^{D}$ is the distribution of sessions in the data. Nothing here requires reservation prices: if the buyers of a listing bargain softly, the clone need not know whether their values are high or their skill is low, since the best response to them is the same either way.

\subsection{Supervised Fine-Tuning}
\label{subsec:sft}

We build the clones by fine-tuning Qwen3-4B, a small open-weights language model, on turns from real bargaining: that is, we update the model's weights by training it further on our bargaining data. Each training example in this dataset is one turn in one session. The input is the public state $s_k$ that the acting trader saw: the listing, the two profiles, the history of the bargaining so far, and which side is acting. The target is what the trader actually did: the action $a_k = (\alpha_k, p_k, m_k, r_k)$, consisting of the action type, the price, the message, and the reply time in minutes.\footnote{A seller can set thresholds at which eBay accepts or declines offers automatically. The thresholds are not in our data; an automatic answer appears as the seller's move with a reply time of zero, and the clone learns it as such.} A session with $K$ turns therefore yields $K$ training examples. The input does not include either trader's reservation price, which we do not observe. This is consistent with \cref{def:strategy}: a strategy maps public states to actions, and it is a strategy that we are learning. We train a single model for both sides of the market. The acting role, $\rho_k$ in \cref{def:state}, is part of the input at every turn, so the same model serves as the clone of the buyers and as the clone of the sellers.\footnote{As opposed to training separate clones for the buyer and the seller sides.}

\begin{figure}[htb]
  \centering
  \includegraphics[width=\linewidth]{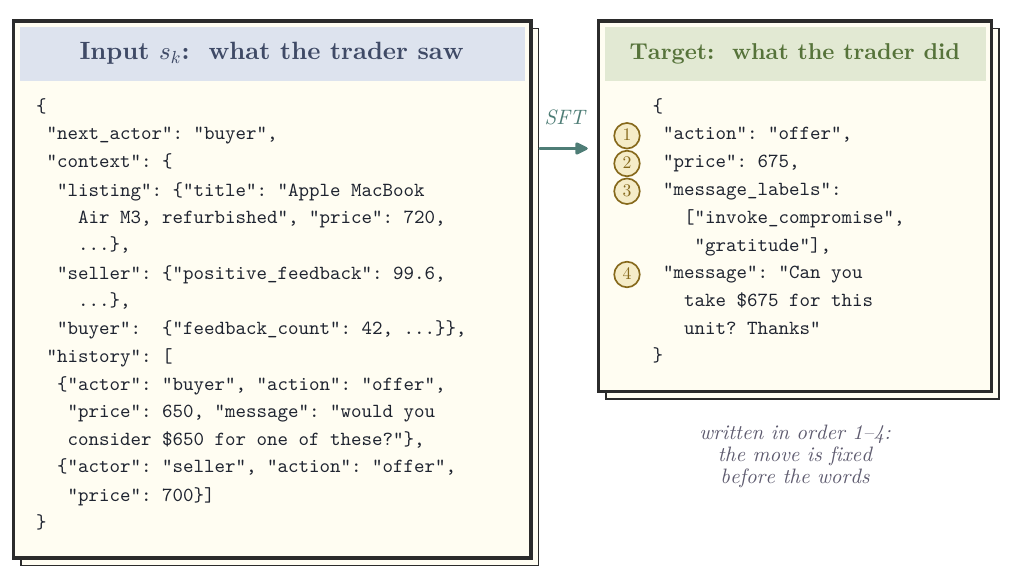}
  \caption{One training example (abridged; the reply time is omitted). The model is trained to produce the target given the input. The action, price, and labels come before the message, so the model commits to a move before writing the words.}
  \label{fig:training-example}
\end{figure}

\Cref{fig:training-example} shows one training example, taken from the session in \cref{tab:example}. The input on the left contains everything the buyer could see before making their second offer. The target on the right is what the buyer did next: an offer of \$675 with the message ``Can you take \$675 for this unit? Thanks.''

The target also contains the message labels of \cref{subsec:labels}, generated after the action type and the price and before the message. They serve as a short chain of thought grounded in data: before writing any words, the model declares what the message will do, and setting the labels steers what it writes. They are a device for generating messages, not part of the action the counterparty sees.

Training uses the standard objective for supervised fine-tuning. Let $y^\star$ denote the target of a training example, written as a sequence of tokens, and let $p_\phi$ denote the model with parameters $\phi$. We minimize the cross-entropy on the target tokens,
\begin{equation}
  \mathcal{L}_{\mathrm{SFT}}(\phi) = -\sum_{\text{examples}} \; \sum_{m} \log p_\phi\bigl(y^\star_m \,\big|\, s_k,\, y^\star_{<m}\bigr),
  \label{eq:sft-loss}
\end{equation}
where $m$ indexes the tokens of the target. The tokens of the input do not enter the loss.

In the language of \cref{sec:framework}, minimizing \cref{eq:sft-loss} is maximum likelihood estimation of the representative strategy. The fine-tuned model assigns a probability to every action at every public state, and so defines an estimated strategy
\begin{equation}
  \hat{\bar\sigma}_i(a \mid s) = p_{\hat\phi}(a \mid s), \qquad s \in \mathcal{S}_i,
  \label{eq:clone}
\end{equation}
where $\hat\phi$ minimizes \cref{eq:sft-loss} and the probability of an action sums over the labels the model may generate along with it. The estimate $\hat{\bar\sigma}_i$ approximates the conditional distribution $\bar\sigma_i$ defined earlier in this section. The language model plays the role of a highly flexible parametric family for this conditional distribution, flexible enough to handle a public state that includes free text and an action that includes a message.

We train on the sessions in our training sample (\cref{subsec:sample}). We fine-tune with low-rank adaptation (LoRA), which updates a small number of added parameters instead of all of the model's weights, in a single pass over the training sample. When we use a clone in simulation, we sample its actions at temperature one, so that the clone reproduces the full distribution of human behavior instead of always choosing the most likely action. Training details are in \cref{app:training}.

Next, we present some outputs from our fine-tuned model and discuss its fit with the data.
\subsection{Results and Model Fit}
\label{subsec:fit}
\providecommand{\edit}[1]{\textcolor{red}{#1}}
\begin{figure}[htb]
  \centering
  \includegraphics[width=\linewidth]{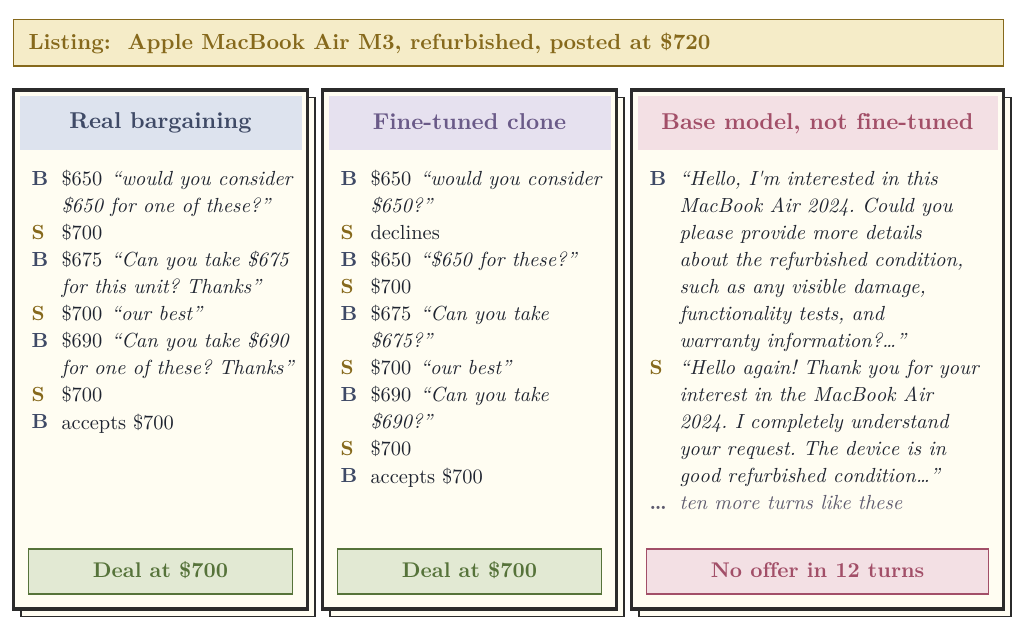}
  \caption{Micro fit: three bargaining sessions over the same listing}
  \label{fig:microfit}
  \medskip
  \begin{minipage}{0.95\linewidth}
    \footnotesize \textit{Notes:} B = buyer, S = seller. Messages are shown in italics. The base-model column shows the first two of twelve turns of one simulation; the other two simulations are similar.
  \end{minipage}
\end{figure}

This subsection measures how accurately the fine-tuned model clones the process that generated the data. We do so at two levels. At the micro level, we look at a sample session and ask whether it reads like a real one. At the macro level, we compare summary statistics of the data with the same statistics of sessions simulated entirely by the clone. The comparisons use the 10,000 held-out sessions, which the clone did not see in training: for each, we start from the real listing and the real profiles of the two traders and let the clone play both sides.\footnote{Four independent simulations per session, 39,997 valid in all, with actions sampled at temperature one. We report the fit of the second imitation model, the one against which \cref{sec:performance} evaluates every bargaining agent; the model of \cref{subsec:sft}, against which the RL agent is trained, fits equally well (\cref{app:fit-training}).}

\paragraph{Micro-level fit.}
\Cref{fig:microfit} shows three bargaining sessions over the same listing, the refurbished laptop from \cref{tab:example}. The first column is what actually happened. The second is bargaining between two copies of the fine-tuned clone, starting from the same listing and profiles and simulated forward through our clones of the buyer and the seller. The third is the same exercise with the base model, Qwen3-4B before fine-tuning. The clone's session looks like a real one: short, terse, and driven by prices, with brief messages of the same kind real traders write. The base model's session does not. Its buyer and seller exchange long, polite messages about the item's condition and warranty and never make an offer. In all three of our simulations with the base model, the session reaches the limit of twelve turns without a single offer. Fine-tuning is what makes the clone behave like an eBay trader.%

\begin{table}[htb]
  \centering
  \small
  \caption{Macro fit: market-level statistics}
  \label{tab:macrofit}
  \begin{tabular}{@{}lcc@{}}
    \toprule
    & \textbf{Real} & \textbf{Simulated} \\
    \midrule
    \multicolumn{3}{@{}l}{\emph{Panel A: Outcomes}} \\
    Deal rate & 42.1\% & 41.3\% \\
    Discount from list price, given a deal (mean) & 21.1\% & 21.2\% \\
    Discount from list price, given a deal (standard deviation) & 12.4\% & 12.6\% \\
    Length, given a deal (mean rounds) & 2.7 & 2.6 \\
    Length, given no deal (mean rounds) & 2.5 & 2.5 \\
    Correlation of opening offer and final price, given a deal & 0.84 & 0.83 \\
    \multicolumn{3}{@{}l}{\emph{Panel B: How sessions end}} \\
    Buyer accepts / seller accepts & 5.8 / 36.2\% & 5.5 / 35.9\% \\
    Buyer quits / seller quits & 43.1 / 14.8\% & 43.6 / 15.0\% \\
    Seller's answer to the opening offer: & & \\
    \quad accepts / counters / declines / quits & 30 / 23 / 34 / 13\% & 30 / 22 / 35 / 13\% \\
    Buyer's answer to the seller's first counteroffer: & & \\
    \quad accepts / counters / declines / walks away & 21 / 28 / 13 / 38\% & 20 / 27 / 13 / 40\% \\
    \multicolumn{3}{@{}l}{\emph{Panel C: Timing}} \\
    Reply time, median: buyer / seller (minutes) & 4 / 8 & 4 / 8 \\
    Seller's first counteroffer, median (minutes) & 61 & 61 \\
    Buyer walks away from it: made within 5 min / after 6 h & 31 / 44\% & 36 / 45\% \\
    \bottomrule
  \end{tabular}

  \medskip
  \begin{minipage}{0.86\linewidth}
    \footnotesize \textit{Notes:} Real: 10,000 held-out sessions. Simulated: the clone plays both sides, starting from the real listing and profiles of each held-out session; four simulations per session. Panel B is defined as in \cref{tab:summary}. Medians differ slightly from \cref{tab:summary}, which uses the training sample.
  \end{minipage}
\end{table}
\begin{table}[htb]
  \centering
  \small
  \caption{Macro fit: messages}
  \label{tab:msgfit}
  \begin{tabular}{@{}lcc@{}}
    \toprule
    & \textbf{Real} & \textbf{Simulated} \\
    \midrule
    Offers carrying a message & 2.7\% & 2.4\% \\
    Offers without a message, once messaging has started & 91.8\% & 90.8\% \\
    \multicolumn{3}{@{}l}{\emph{Most common moves (share of labeled messages):}} \\
    \quad Seller: gratitude & 27.1\% & 24.9\% \\
    \quad Seller: ``this is my limit'' (soft) & 25.4\% & 26.2\% \\
    \quad Buyer: ``this is my limit'' & 19.3\% & 17.6\% \\
    Buyer openings carrying a message & 1.5\% & 1.4\% \\
    \multicolumn{3}{@{}l}{\emph{Buyer's answer to the seller's first counteroffer, with / without a message:}} \\
    \quad accepts & 29 / 20\% & 29 / 19\% \\
    \quad counters & 18 / 29\% & 12 / 28\% \\
    \quad walks away & 41 / 38\% & 46 / 40\% \\
    \bottomrule
  \end{tabular}

  \medskip
  \begin{minipage}{0.86\linewidth}
    \footnotesize \textit{Notes:} Same samples as \cref{tab:macrofit}. A message can carry several labels. Real counteroffers with a message: 207.
  \end{minipage}
\end{table}
\paragraph{Macro-level fit.}
\Cref{tab:macrofit,tab:msgfit} compare the simulated sessions with the real ones. The clone reproduces the deal rate and the discount, the dispersion of the discount, the length of sessions, how they end and who ends them, the pace of replies and what a slow counteroffer costs in walk-aways, and the rarity, content, and effect of messages, in most cases within a point or two of the data. It also reproduces which sessions succeed, across sellers of different experience and listings of different price, and it answers single situations as real traders did (\cref{app:fit}). The fit is close on every margin at once, and it is out of sample. A parametric model of bargaining fits the moments it is built to fit; the clone was fit to none of these statistics in particular, and no parametric model we know of would match them all.

The flexibility of supervised fine-tuning, and its freedom from any assumption of optimality, came at a price: the clone knows nothing of the traders' types, the buyer's value $v$ and the seller's cost $c$, without which no bargaining agent can be scored. The next section bounds them, using the clone itself, before \cref{sec:performance} runs the counterfactual simulations on it.

\providecommand{\edit}[1]{\textcolor{red}{#1}}
\section{Reservation Prices: Inference Procedure and Results}
\label{sec:reservation}

\paragraph{Why we need reservation prices.}
The imitation model of \cref{sec:imitation} predicts what a trader \textbf{does} next. It does not tell us what the item is \textbf{worth} to the two traders: the \textbf{buyer's willingness to pay $\boldsymbol{v}$} and the \textbf{seller's cost $\boldsymbol{c}$}. Three of our questions need them. Whether bargaining is efficient depends on whether $v$ exceeds $c$. How a deal divides the surplus depends on where the price falls between them. And how much a different bargaining agent would have earned in the same session, the question of \cref{sec:performance}, is measured against them. Neither is recorded in the data. Pinning them down exactly would take strong assumptions about how traders behave, but weak ones are enough to \textbf{bound} their distributions. We obtain the bounds by revealed preference: we put hypothetical offers to the imitation model, and each answer bounds the trader's reservation price from one side.

\paragraph{Assumptions.}

Fix one listing with list price $p_0$. In the notation of \cref{def:state}, $s_1$ is the public state before the buyer's opening offer $b_1$ and $s_2$ the state after it. We maintain that a player's reservation price is fixed over the course of a session, so a price revealed acceptable at one turn can be compared with a price revealed unacceptable at another.\footnote{We do not model competition among buyers for a listing, or among listings for a buyer. A seller who holds another offer behaves as a seller with a higher cost, so the bounds recover each trader's reservation price in this session, net of her alternatives.}

\begin{assumption}[Revealed preference]
\label{as:rp}
(i) The buyer's willingness to pay $v$ is at least any offer she makes and any offer by the seller that she accepts. (ii) The seller's cost $c$ is at most any offer she makes, including the list price, and any offer by the buyer that she accepts.
\end{assumption}

This is the weak rationality condition of \citet{freyberger2025bargaining}: it does not require that traders bargain well or follow any equilibrium.

\begin{assumption}[Bounded support]
\label{as:support}
$0 \le c$ and $v \le p_0$.
\end{assumption}

A buyer can purchase at the list price at any time, so bargaining cannot reveal a willingness to pay above it; \citet{freyberger2025bargaining} impose the same bound under the name of list-price recall.

\begin{assumption}[Conditionally independent private values]
\label{as:ci}
Conditional on $s_1$, the buyer's willingness to pay and the seller's cost are independent: $v \perp c \mid s_1$. At every turn, a trader's action depends only on her own reservation price, the public state, and idiosyncratic shocks that are independent of the other trader's reservation price.
\end{assumption}

\Cref{as:ci} is what allows us to put hypothetical offers to the imitation model and read the response as that of the same population of traders, and to combine the two marginal distributions into a joint one; we return to both uses below. The assumption is plausible on this platform because the bargaining takes place entirely through the listing page: the item description, photographs, condition, shipping terms, and the seller's ratings are all in the public state of \cref{def:state}, so there is no component of the item's value that both traders observe and we do not.

\begin{assumption}[Terminal refusal]
\label{as:terminal}
A refusal of an offer at price $t$ is \emph{terminal} if the receiver lets it lapse and the bargaining ends (\texttt{terminate} in \cref{def:action}), or if she declines explicitly and the sender then terminates. A buyer who terminally refuses $t$ has $v \le t$, and a seller who terminally refuses $t$ has $c \ge t$.
\end{assumption}

 A decline after which the bargaining continues reveals nothing.\footnote{The distinction matters in practice: in the data, a little over half of sellers' declines are followed by the buyer leaving and most of the rest by a new buyer offer, while buyers' declines almost always end the bargaining. \Cref{as:terminal} corresponds to conditions (ii) and (iv) of Assumption A1 in \citet{freyberger2025bargaining}.}

\begin{figure}[htb]
  \centering
  \includegraphics[width=0.85\linewidth]{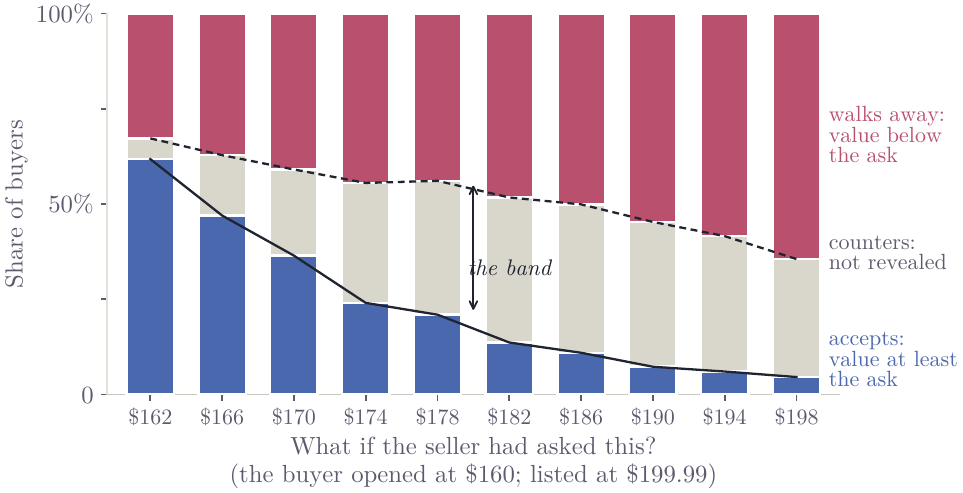}
  \caption{The idea of the probe, on one listing}
  \label{fig:probe-idea}
  \medskip
  \begin{minipage}{0.95\linewidth}
    \footnotesize \textit{Notes:} A laptop from the benchmark sample, listed at \$199.99, on which the buyer opened at \$160. At each hypothetical ask by the seller, the bars give the share of buyers who would accept, counter, or walk away. The share who value the laptop at least at the ask lies between the solid and the dashed line; combining the asks tightens the band (\cref{eq:cdf-bounds}). Every other probe price is shown.
  \end{minipage}
\end{figure}

\paragraph{Bounds.}
For each session, we bound the distribution of the buyer's value $v$ and of the seller's cost $c$: each answer of a trader reveals her reservation price only from one side, so the data support bounds rather than a single estimate. We describe the bounds for the buyer; the seller's are built in the same way, from buyer opening offers put to the imitation seller at $s_1$. Our object is the distribution of $v$ among the buyers who reach $s_2$, $F_b(t \mid s_2) = \Pr(v \le t \mid s_2)$ for $t \in [b_1, p_0]$, the range set by \cref{as:rp,as:support}. To bound it we probe the imitation buyer: we insert a seller counteroffer at $s_2$ at each of twenty prices between $b_1$ and $p_0$ and read the distribution of her reply (\cref{fig:probe-idea}). A buyer who accepts an ask values the item at least at it, and one who walks away values it below it. One who counters reveals less, but the same buyer asked a different price may reveal more, so the bounds combine the replies at every ask:
\begin{equation}
  \underline F_b(t) \;\le\; F_b(t \mid s_2) \;\le\; \overline F_b(t).
  \label{eq:cdf-bounds}
\end{equation}
The lower bound rests on walk-aways and the upper bound on acceptances and counteroffers; \cref{app:inference} gives the definitions. \citet{freyberger2025bargaining} bound reservation prices on this platform under the same kind of assumptions, but must estimate these reply distributions from the data alone, by pooling many sessions of the same product. The imitation model gives them for each session, at any state: it replaces the pooling, not the assumptions.

\bruce{In our results below, we use the benchmark sample of 6,169 held-out sessions, and take confidence intervals from 1,000 bootstrap resamples over sessions.}
\begingroup
\Cref{fig:vc-bounds} shows the distributions implied by the bounds, averaged over the sessions, as the share of traders in each tenth of the list price. The distribution of buyer values is tightly bounded. The median value lies between 0.80 and 0.90 of the list price, and at most an eighth of buyers value the item at less than half of it. The distribution of seller costs is not. Under its upper bound, 38 percent of sellers have a cost of zero: sellers seldom walk away from an opening offer, even a low one, so for many of them the data cannot rule out a low cost. Its lower bound is tight, and it places the median cost below 0.85 of the list price. Whether a buyer's value exceeds the seller's cost in the same session is the question of efficiency, which we take up next.

\begin{figure}[htb]
  \centering
  \includegraphics[width=0.85\linewidth]{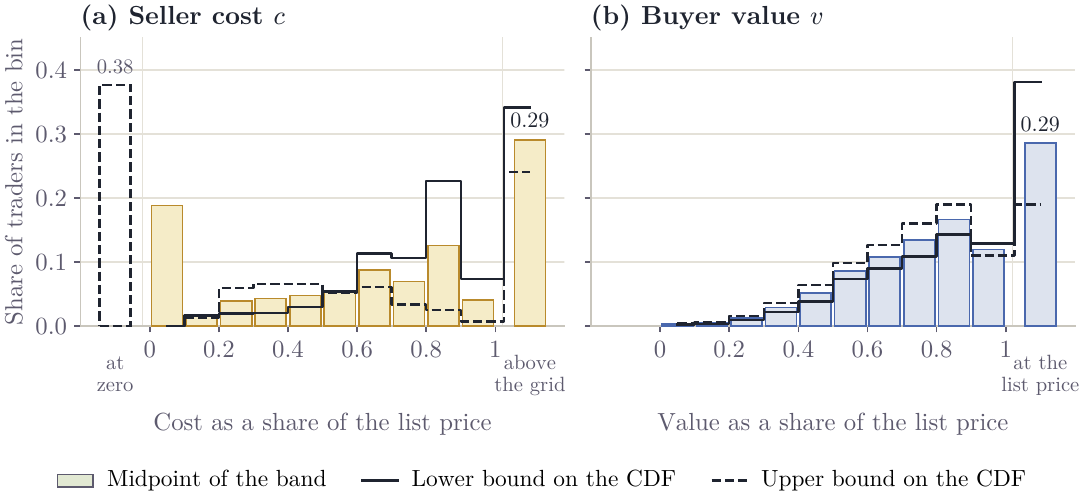}
  \caption{The distributions of seller costs and buyer values implied by the bounds}
  \label{fig:vc-bounds}

  \medskip
  \begin{minipage}{0.92\linewidth}
    \footnotesize\textit{Notes:} Share of traders whose reservation price falls in each tenth of the list price; 6,169 sessions. Bars: the midpoint between the lower and the upper bound (\cref{eq:cdf-bounds,eq:cdf-bounds-seller}). Solid and dashed outlines: the distributions implied by the lower and by the upper bound, which are two admissible distributions and not bounds on each bar. Panel (a): the last bar is the share of costs above 0.96 of the list price, and the dashed bar at zero is the share that the upper bound places at a cost of zero. Panel (b): the last bar is the share of values at the list price.
  \end{minipage}
\end{figure}
\endgroup

\subsection{Efficiency of Bargaining}
\label{subsec:efficiency}
\citet{freyberger2025bargaining} ask how often bargaining on this platform fails although a deal was possible, which they call inefficient impasse. We answer the same question with our bounds, which give both ends of the range.

\paragraph{Object.}

\bruce{Efficiency is defined as the probability of a deal among the sessions with room for a deal, $v \ge c$. Fix a session and its state $s_2$ after the opening offer, and let $D$ indicate a deal. Let $\delta(s_2) := \Pr(D = 1 \mid s_2)$ be the probability of a deal and $\Pi(s_2) := \Pr(v \ge c \mid s_2)$ the probability of room for a deal. Efficiency is}
\begin{equation}
  \mathcal{E}(s_2) := \Pr(D = 1 \mid v \ge c,\, s_2) = \frac{\delta(s_2)}{\Pi(s_2)},
  \label{eq:efficiency}
\end{equation}
where the second equality holds because a deal implies $v \ge c$ under \cref{as:rp}: the price was at most $v$ and at least $c$. Impasse is $1 - \mathcal{E}(s_2)$. The numerator is point identified by simulating the bargaining forward from $s_2$ with the imitation model in both seats. The denominator is bounded.\footnote{If the opening offer is at the list price, $v = p_0 \ge c$ by \cref{as:support} and $\Pi(s_2) = 1$.}

\paragraph{Bounds on $\Pi$.}
A failed session also certifies $v \ge c$ if the seller would have accepted the buyer's highest offer $b^\ast$ had it been repeated, since then $v \ge b^\ast \ge c$ by \cref{as:rp}. We learn whether she would by probing the seller at the state $s^-$ after her last move; let $\pi(s^-)$ be her acceptance probability, zero if the buyer has no offers left. Hence
\begin{equation}
  \Pi(s_2) \;\ge\; \underline{\Pi}(s_2) := \delta(s_2) + \mathbb{E}\bigl[(1 - D)\,\pi(s^-) \,\big|\, s_2\bigr].
  \label{eq:pi-lower}
\end{equation}
For the upper bound, under \cref{as:ci} the bounds on the two distributions also bound the probability that $v$ falls below $c$, which gives an upper bound $\bar\Pi(s_2)$ (\cref{app:inference-efficiency}). Combining,
\begin{equation}
  \frac{\delta(s_2)}{\bar\Pi(s_2)} \;\le\; \mathcal{E}(s_2) \;\le\; \min\Bigl\{1,\, \frac{\delta(s_2)}{\underline{\Pi}(s_2)}\Bigr\}.
  \label{eq:eff-bounds}
\end{equation}

\paragraph{Results.}
\Cref{tab:efficiency} reports the deal rate, the two bounds on $\Pi$, and the implied range of impasse. Panel A covers the held-out benchmark sample. Panel B covers a second held-out sample of 1,500 sessions in each of the four electronics categories that \citet{freyberger2025bargaining} study, drawn at random from all listings in the category. \Cref{app:electronics} describes this sample.

\begin{table}[htb]
  \centering
  \small
  \caption{Efficiency of bargaining}
  \label{tab:efficiency}
  \begin{tabular}{lrcccc}
    \toprule
    & & & \multicolumn{2}{c}{$\Pr(v \ge c)$} & Impasse \\
    \cmidrule(lr){4-5}
    & $n$ & Deal rate & Lower & Upper & (percent) \\
    \midrule
    \multicolumn{6}{l}{\textit{A. Benchmark sample}} \\
    All listings & 6,169 & 0.444 & 0.485 & 0.795 & 10--45 \\
    \midrule
    \multicolumn{6}{l}{\textit{B. Electronics sample: the categories of Freyberger and Larsen}} \\
    Consumer Electronics & 1,500 & 0.445 & 0.471 & 0.788 & 11--47 \\
    Video Games \& Consoles & 1,500 & 0.325 & 0.371 & 0.720 & 13--55 \\
    Cell Phones \& Accessories & 1,500 & 0.318 & 0.333 & 0.692 & 14--58 \\
    Computers, Tablets \& Networking & 1,500 & 0.371 & 0.396 & 0.723 & 14--53 \\
    All four & 6,000 & 0.365 & 0.393 & 0.731 & 13--53 \\
    \bottomrule
  \end{tabular}

  \medskip
  \begin{minipage}{0.9\linewidth}
    \footnotesize \textit{Notes:} Deal rate is the share of real sessions that ended in a deal. The bounds on $\Pr(v \ge c)$ are the averages over sessions of $\underline{\Pi}$ and $\bar\Pi$ in \cref{eq:pi-lower,eq:pi-upper}. Impasse is $1 - \mathcal{E}$ from \cref{eq:eff-bounds}, with the simulated deal rate in the numerator; it is within 0.03 of the real deal rate in every row. 95 percent confidence intervals from 1,000 bootstrap resamples over sessions are within $\pm 0.02$ of the bounds and $\pm 0.03$ of the deal rates. Neither sample was used to train the imitation model.
  \end{minipage}
\end{table}

The lower bound on $\Pr(v \ge c)$ exceeds the deal rate in every row, well outside the confidence intervals, so some sessions fail although a deal was possible, as \citet{freyberger2025bargaining} found: in about five percent of sessions the seller would have taken the buyer's own best offer.\footnote{That share is 0.047 in the benchmark sample and between 0.046 and 0.055 in each electronics category. It is largest after a seller's silence and smallest after an instant decline. Under a stricter reading that grants no credit after the seller's own silence, the minimum impasse in the benchmark sample is 6 percent; granting credit only after a seller counteroffer, it is 3 percent. The upper end of impasse rests on terminal refusals alone and is unchanged.} Between 10 and 45 percent of possible deals fail in the benchmark sample, and more in the electronics categories. Efficiency falls with the list price: the lower bound on $\mathcal{E}$ is 0.66 for items under \$20 and 0.37 for items over \$125. These lost deals are where an AI bargaining agent can add surplus, and \cref{sec:performance} finds that the RL agent does so mainly by closing more of them.

Our lower bounds on impasse in the four categories, 11 to 14 percent, are well below the 28 to 46 percent that \citet{freyberger2025bargaining} report for the most popular product in each, and their bounds lie inside ours.\footnote{One possible reason is that their data was from 2012 and 2013, when each side could make three offers rather than five. Our method of constructing bounds and in particular to aggregate heterogeneity through the imitation model can also contribute to the different bounds.}

\subsection{Division of Surplus}
\label{subsec:division}

A deal at price $p$ creates a surplus of $v - c$, of which the seller keeps $p - c$ and the buyer $v - p$. We ask how the surplus realized in bargaining is divided.  \bruce{Let $W_s(s_2) := \mathbb{E}[D\,(p - c) \mid s_2]$ and $W_b(s_2) := \mathbb{E}[D\,(v - p) \mid s_2]$ be the seller's and the buyer's expected realized gains at $s_2$. Our object is the seller's share of these gains,}
\begin{equation}
  \lambda_s(s_2) := \frac{W_s(s_2)}{W_s(s_2) + W_b(s_2)},
  \label{eq:lambda}
\end{equation}
with the buyer's share $\lambda_b := 1 - \lambda_s$. A session without a deal contributes zero to both gains. Bounds on the two gains bound the share (\cref{app:inference-division}).

\paragraph{Bounds on the gains.}
We bound each side's gain by probing at the state where the deal closed, in place of the other side's move, with the bounds of \cref{eq:cdf-bounds,eq:cdf-bounds-seller}. The side that accepted the price is selected on her reservation price, so we correct her bounds under one more assumption (\cref{app:inference-division}).

\begin{assumption}[Monotone acceptance]
\label{as:mono}
Holding fixed the public state, her reservation price, and her idiosyncratic shocks, a trader who accepts an offer also accepts any offer that is more favorable to her.
\end{assumption}

\begin{figure}[htb]
  \centering
  \includegraphics[width=0.8\linewidth]{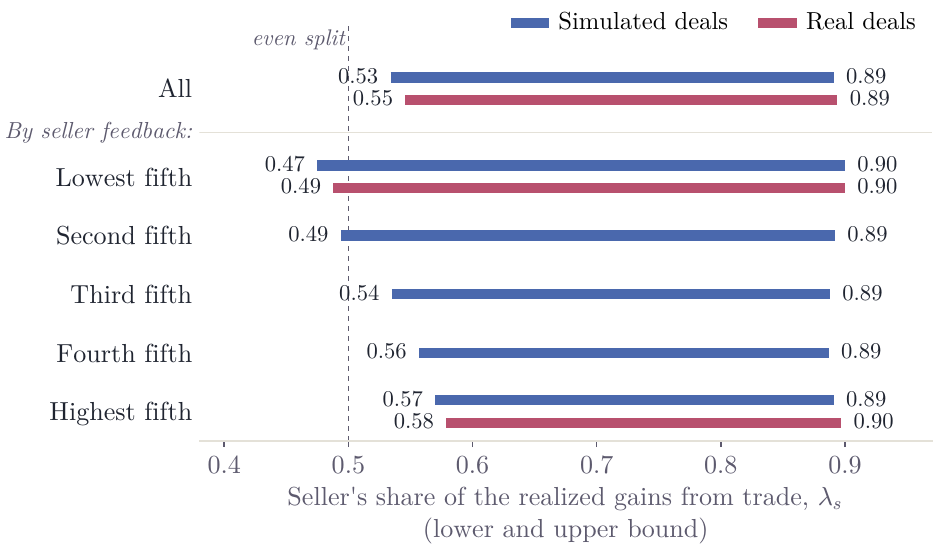}
  \caption{Division of surplus: bounds on the seller's share}
  \label{fig:division}
  \medskip
  \begin{minipage}{0.92\linewidth}
    \footnotesize \textit{Notes:} Each bar runs from the lower to the upper bound on the seller's share $\lambda_s$ of the realized gains from trade (\cref{eq:lambda}), under \cref{as:mono}. Simulated deals: the 6,169 sessions of the benchmark sample, up to ten simulated deals each; real deals: the 2,738 real deals in the sample, each probed once, so their fifths of seller feedback have higher cutoffs. 95 percent confidence intervals are within $\pm 0.02$ of every bound. \Cref{tab:division} reports the numbers and the gains.
  \end{minipage}
\end{figure}

\paragraph{Results.}
\Cref{fig:division} shows the bounds for the benchmark sample, overall and by the seller's experience, measured by lifetime feedback count. The real deals in the sample are each probed at their own closing state with the real transcript in place of a simulated one.

Sellers capture between 53 and 89 percent of the realized gains from trade, more than half even at the lower bound. The real deals give the same answer as the simulated ones. The interval is wide on the seller's side: in 42 percent of simulated deals the imitation model's seller never walks away from even the lowest offer the probe puts to her, so her cost could be anywhere below the price. The buyer's gain is pinned down more tightly because her value is capped at the list price and simulated deals close at 0.77 of it on average.\footnote{Without \cref{as:mono} the lower bound on the seller's share is 0.21. The assumption matters because the seller is the accepter in 83 percent of simulated deals (86 percent of real ones), so the selection correction falls mostly on the seller. Across categories the upper bound is 0.88 to 0.91 throughout, and the lower bound ranges from 0.43 in sports memorabilia to 0.63 in computers and tablets, above one half in seven of ten categories. By price tier the lower bound is 0.50 to 0.55.}

\bruce{The seller's share rises with her experience. The lower bound rises from 0.475 for the least experienced fifth of sellers to 0.570 for the most experienced, while the upper bound stays flat. It does not come from higher prices, since experienced sellers close slightly lower, at 0.76 of the list price against 0.80. Instead, experienced sellers accept more readily, so revealed preference certifies a lower cost and a larger gain for them.\footnote{Experienced sellers accept the lowest probe offer 11 percent of the time, against 8 percent for the least experienced. Reweighting each fifth to a common mix of categories and price tiers, the lower bound rises from 0.482 to 0.562. The gradient holds within each of the ten largest categories, and in the real deals the lower bound rises from 0.488 to 0.579. Holding lifetime feedback fixed, years on the platform, top-rated status, and business registration add nothing or turn negative.} This is a correlation, not a causal effect of experience: high-volume sellers may also stock items that cost them less relative to their price.} \Cref{sec:performance} returns to both points: the RL seller accepts about as often as human sellers do, and the most experienced sellers gain least from an AI bargaining agent (there split into quarters rather than fifths).
\section{Counterfactual Market Simulations}
\label{sec:performance}

\providecommand{\edit}[1]{\textcolor{red}{#1}}

\Cref{sec:reservation} concerned what we can infer about the human traders in the data. This section is a counterfactual. We simulate what would happen in this market if, in place of a human, a rule-based algorithm or an AI model did the bargaining. Among other things, the simulations answer the two questions posed in the introduction: whether AI bargaining agents outperform humans, and which AI does better, a small model trained on the platform's data or a large frontier model.

\subsection{Models and Design}
\label{subsec:design}

\paragraph{Models.}
We consider three groups of models. The first is simple rules from the literature on automated negotiation, which move from an opening offer toward the reservation price on a fixed schedule. Boulware is firm: it stays near its opening offer and concedes only late. Linear concedes at a constant rate, and so meets the other side halfway. Conceder gives up most of the distance early. A fourth rule, Tit-for-tat, matches the other side's last concession. The second group is frontier LLMs used out of the box: GPT-5.6, Gemini 3.5 Flash, and Claude Haiku 4.5. The third is a small open-weights model, Qwen3-4B, the base model of the clones. We run it untrained, prompted like the frontier models, and, most importantly, trained by reinforcement learning (RL) on the platform's data, one model for each side of the market, which we call the RL agent. A further version, distilled from Gemini 3.5 Flash playing against itself, as a firm without the platform's data might build it, is not shown in the figures below and is reported in \cref{app:additional-negotiators}. \Cref{app:negotiators} describes the models in detail.

The objective of every model is its expected payoff in \cref{eq:payoffs}: the surplus $p - c$ for a seller and $v - p$ for a buyer when a deal is reached at price $p$, and zero otherwise. It trades off the probability of a deal against the margin earned on it. The frontier models are told, in their prompt, that this is their objective, and the RL agent is trained to maximize it.\footnote{In training and in the prompts, the surplus of each session is scaled by the size of the item's price range, so that expensive items do not dominate (\cref{app:protocol}).} We measure the performance of a model by the same quantity, in dollars per listing.

\begin{figure}[htbp]
  \centering
  \includegraphics[width=\linewidth]{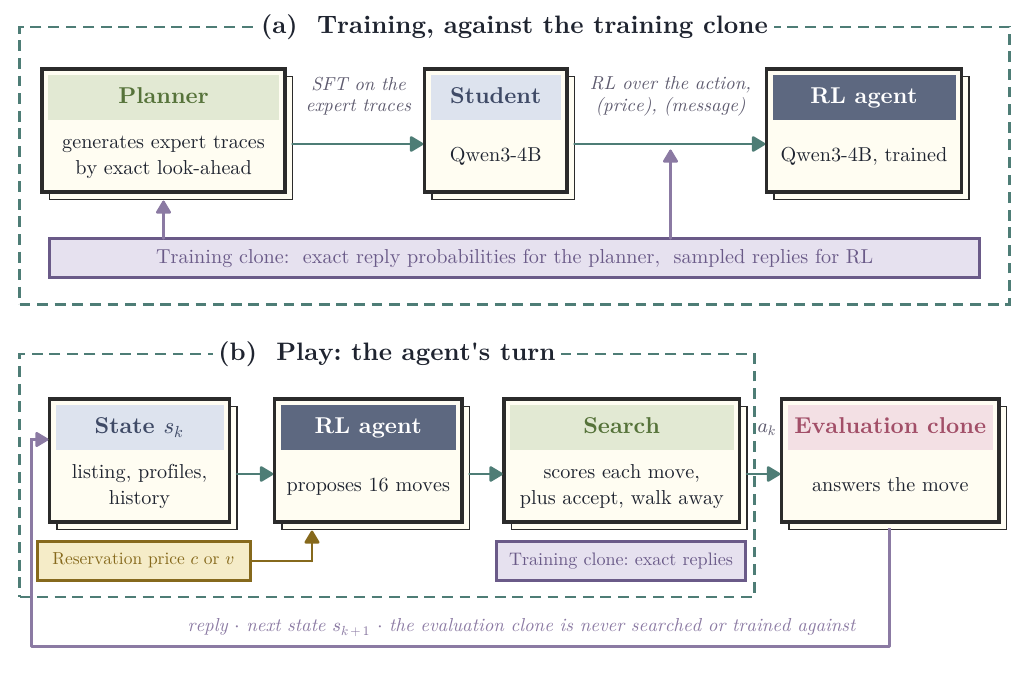}
  \caption{How the RL agent is built and how it plays}
  \label{fig:rl-pipeline}

  \medskip
  \begin{minipage}{0.95\linewidth}
    \footnotesize \textit{Notes:} (a) A planner that computes the training clone's replies exactly generates expert traces, on which a small model is fine-tuned; reinforcement learning against the training clone then improves its choice of action, price and message (the message stage plays against a third imitation model, \cref{subsec:rl-stages}). (b) At each turn the trained model, given the public state and its own reservation price, proposes moves; a search against the training clone picks one, and the evaluation clone answers it. The evaluation clone is used for nothing else.
  \end{minipage}
\end{figure}

\paragraph{How the RL agent is built.}
The RL agent maximizes this objective as a seller against the imitation model of the buyers, and as a buyer against the imitation model of the sellers. Its policy is a language model that maps the public state and its own reservation price to its next action. It is built in three steps (\cref{fig:rl-pipeline}); \cref{app:rl} gives the details.
\begin{enumerate}
  \item \textbf{Expert traces.} Because the training clone is a language model, the probability of each of its replies to any move can be computed exactly. A planner uses this to score moves on a grid of prices and reply times, looking two of its own moves ahead, and plays the training listings. The small model is fine-tuned on these expert traces, which gives it a strategy that conditions on its own reservation price, as the clone's sellers and buyers cannot.
  \item \textbf{Reinforcement learning.} Reinforcement learning against the training clone improves on the imitation, first with prices alone and then with messages. Training also guards against reward hacking. Moves that real traders almost never make, such as a penny bid or a lengthy message at every turn, are out of distribution for the clone, so its replies to them cannot be trusted. Any such move ends the session as a failure, and the agent learns not to make it.
  \item \textbf{Search at play time.} The agent and the planner work together, in the spirit of AlphaGo \citep{silver2016mastering}. At each turn the trained model proposes sixteen moves of any form, accepting and walking away are added, and the planner's exact calculation picks the best (\cref{fig:search-tree} shows one search). The model supplies candidates the grid would miss; the search evaluates them. The search consults only the training clone, never the evaluation clone, and adds 0.010 to the agent's expected surplus as a seller and 0.016 as a buyer (\cref{subsec:rl-search}).
\end{enumerate}

\paragraph{The role of reservation prices.}
The reservation prices inferred in \cref{sec:reservation} are what allow us to compare humans with AI. The imitation model, which stands for the human traders, does not take $c$ or $v$ as an input: from the humans we learned a behavior, not an objective. A fair comparison therefore requires two things: (i) inference on the reservation prices that the humans must have acted on, and (ii) the same reservation prices for the machine. \Cref{sec:reservation} gives bounds on the distributions of $c$ and $v$ given the listing, not the distributions themselves. We therefore use three settings of the reservation prices: the two ends of the bounds and their midpoint. The main text reports the middle setting; \cref{app:settings} reports all three, and the conclusions do not change.

\paragraph{Design.}
The sample is the 5,987 listings of the benchmark sample of \cref{sec:reservation} with a list price of at most \$10,000. For each listing we draw a cost from the distribution of $c$ and hand it to the model, which then plays the seller against the clone of the buyers\footnote{The clone used in this section, as the counterparty and as the source of the bounds on $c$ and $v$, is a second imitation model, the evaluation clone, trained in the same way as the clone of \cref{sec:imitation} but on separate sessions (\cref{app:training}). Keeping the two apart means that an agent cannot score well by exploiting where the clone it was trained against answers unlike real traders. \Cref{subsec:fit} reports the evaluation clone's fit.}; the clone is not told the draw, and the buyer side is symmetric. The human benchmark is the clone bargaining with itself. Because it has no reservation price as an input, we score each of its sessions by averaging over the distribution of $c$ (or $v$) for that listing, restricted, when there is a deal, to the reservation prices consistent with it: a seller who sold at $p$ has $c \le p$, and a buyer who bought at $p$ has $v \ge p$ (\cref{as:rp}). \Cref{app:protocol} sets out the protocol in full, and \cref{app:realism} checks that the models make the moves that human traders make, so that the clone's answers to them are reliable.

\subsection{Results}
\label{subsec:results}

\begin{figure}[htbp]
  \centering
  \includegraphics[width=0.6\linewidth]{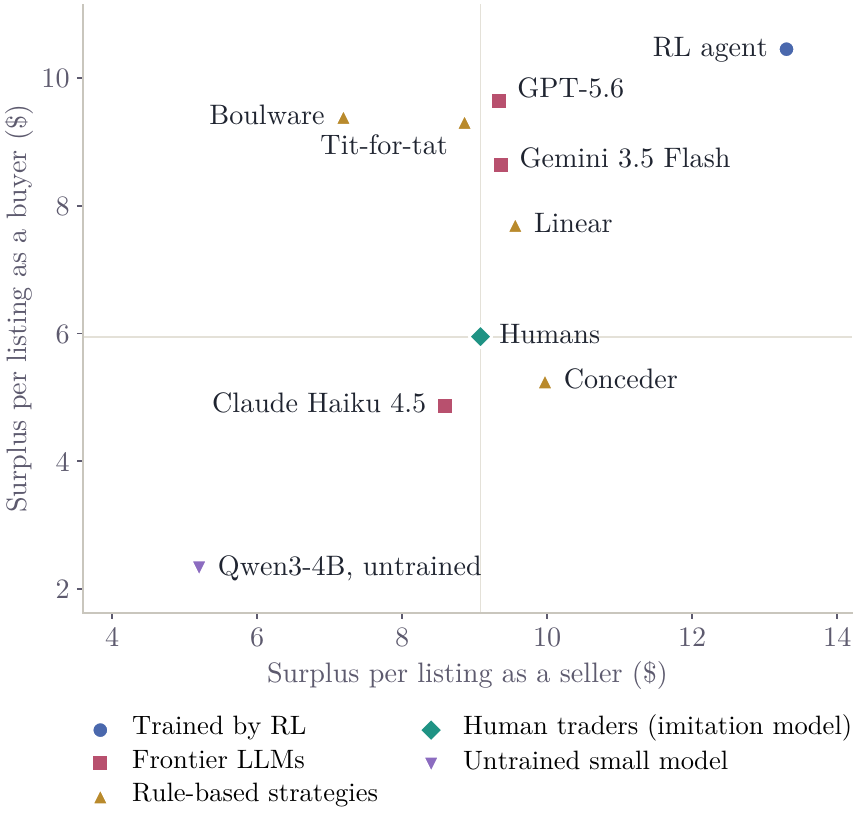}
  \caption{Surplus across bargaining agents. Each point is one bargaining agent. The horizontal axis is its expected surplus per listing as a seller, in dollars, against the clone of the buyers; the vertical axis is its expected surplus per listing as a buyer, against the clone of the sellers. Both are at the middle setting of the reservation price ($c$ mid and $v$ mid). The gray lines mark the surplus of the human traders, as represented by the clone. \Cref{fig:app-surplus-normalized} shows the same comparison in the normalized objective of \cref{eq:surplus-objective}, and \cref{tab:app-surplus-all} its average over the three settings.}
  \label{fig:surplus}
\end{figure}

\Cref{fig:surplus} places each bargaining agent by its expected surplus per listing as a seller and as a buyer, in dollars, at the middle setting; \cref{tab:surplus} in \cref{app:settings} reports the numbers.

Two key results from  \cref{fig:surplus} are worth further discussing. First, frontier models improve on human buyers but only match human sellers, and simple rules do as well as they do. As buyers, GPT-5.6 and Gemini 3.5 Flash earn 45 to 62 percent more than the human buyers, and so does Boulware, a rule from the 1990s. As sellers, the three frontier models land within a few percent of the human sellers, none of them significantly ahead,\footnote{\edit{In a first run as sellers, with the base prompt, the newest flagship models of OpenAI and Anthropic, GPT-6.3 Astra and Claude Fable 5.2, earn \$9.39 and \$10.37 per listing. Neither is significantly ahead of the human sellers (\$9.08), though Claude Fable 5.2 edges ahead of Conceder and Linear. The RL agent earns \$2.93 more per listing than Claude Fable 5.2 (95 percent interval \$1.55 to \$4.24).}}
 and two rules, Conceder and Linear, edge ahead of all three.\footnote{That sellers are harder to beat than buyers is what \cref{subsec:division} leads us to expect: human sellers keep at least half of the surplus of their deals, human buyers much less. The human benchmark is, if anything, generous to humans: without restricting the imitation model's reservation prices to those consistent with its deals, its normalized expected surplus would be close to zero as a buyer and negative as a seller.} The second result is that the RL agent improves on every alternative in either role: as a seller it earns about 40 percent more than the best frontier model and nearly half again as much as the human sellers, and as a buyer three quarters more than the human buyers and 8 percent more than the best frontier model, GPT-5.6.
The other settings of the reservation prices tell the same story (\cref{app:settings}).

\begin{figure}[htbp]
  \centering
  \includegraphics[width=\linewidth]{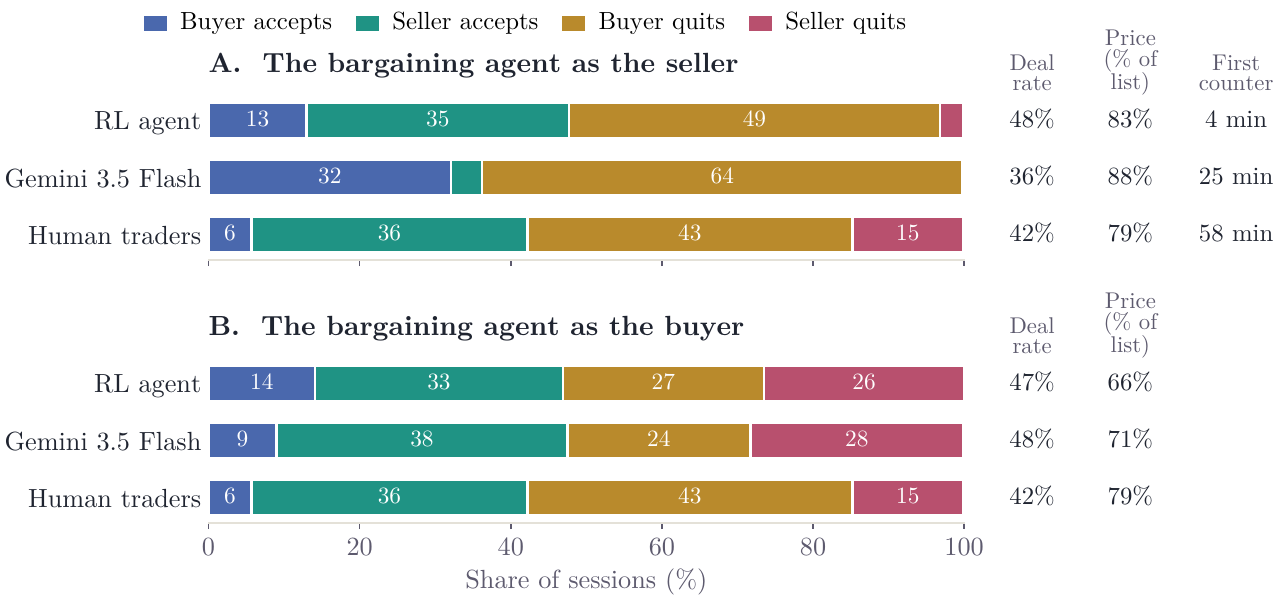}
  \caption{How the simulated sessions end, with the bargaining agent as the seller and as the buyer}
  \label{fig:endings}
  \medskip
  \begin{minipage}{0.95\linewidth}
    \footnotesize \textit{Notes:} Each bar splits the sessions by how they end; a side quits when its move ends the bargaining without a deal. On the right: the deal rate, the deal price as a share of the list price, and the median time to the seller's first counteroffer. The RL agent and Gemini 3.5 Flash play one side against the clone on the 5,987 listings; the human traders are real sessions. Numbers in \cref{tab:behaviour}.
  \end{minipage}
\end{figure}

\subsubsection{What Do Frontier Models Bring?}
\label{subsubsec:frontier}

The results suggest that what a frontier model brings to this market is general principles of bilateral bargaining rather than knowledge of the market, and that one principle does much of the work: there is no gain in quitting.\footnote{Under the objective in \cref{eq:surplus-objective} a walk-away forecloses the deal and saves nothing. A human who walks away may be acting rationally under costs of attention that the objective ignores, one more reason to read the human benchmark as generous.} Two pieces of evidence point this way. First, frontier models do not quit, especially as sellers (\cref{tab:behaviour-all}). Gemini 3.5 Flash almost never walks away as a seller, where human sellers do so in one session in seven, and as a buyer it quits about half as often as human buyers, half of those times because its five offers have run out. Second, simple algorithms that do not quit perform like frontier models: the rule-based strategies of \cref{app:negotiators} decline only when their offers run out, and as sellers they almost never quit (\cref{tab:behaviour-all}), and Conceder and Linear match or beat the frontier sellers, as Boulware does the frontier buyers. Not knowing the market, however, works against the frontier models. As a seller, Gemini 3.5 Flash keeps countering good offers instead of accepting them: it accepts an offer about one ninth as often as human sellers do, and the deals it closes are priced 12 percent higher. But human buyers quit readily, and they quit half again as often against Gemini as against human sellers, which makes a strategy of always countering a risky one, and a model that has not seen the market does not know it.

\subsubsection{How Does the RL Agent Outperform Frontier Models?}
\label{subsubsec:rl-vs-frontier}
\begin{figure}[htbp]
  \centering
  \includegraphics[width=0.6\linewidth]{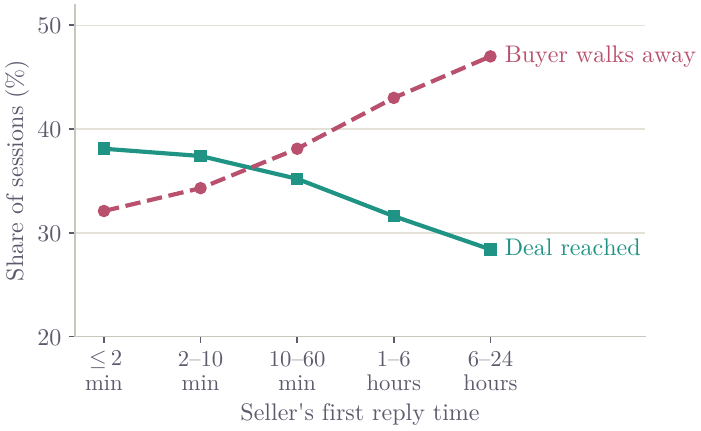}
  \caption{How real buyers respond to the seller's reply time}
  \label{fig:speed}

  \medskip
  \begin{minipage}{0.85\linewidth}
    \footnotesize \textit{Notes:} Share of real sessions in which the buyer walks away, and in which a deal is reached, after a human seller's first counteroffer, by the time the seller took to make it. Shares are adjusted by regression to the same buyer opening offer, seller concession, and list price. 968,541 real sessions, as in \cref{tab:behaviour}.
  \end{minipage}
\end{figure}

By knowing the market and, hence, using several market-specific strategies that help.\footnote{This is informally speaking; the RL agent is one policy, not a collection of strategies.} The simplest shows in \cref{fig:endings}. As a seller, RL quits almost as rarely as a frontier model but accepts as often as a human, and so it closes more deals than either, a tenth more than the human sellers and a third more than Gemini 3.5 Flash, at a price between the two. It has learned what the clone of the buyers shows and a general-purpose model cannot know: a buyer who is countered walks away as often as not (\cref{subsec:summary}), so a good offer is worth taking. Gemini, however, seems unaware of this. Our previous research \citep{bergemann2026training} indeed shows that persistent countering is a typical frontier-model approach to bargaining.

A second example of how RL improves performance is how long it takes to reply. The RL agent counters within minutes: its median first counteroffer comes in 4 minutes, a fifteenth of the human sellers' time, and more than half of its counteroffers go out within 5 minutes, where half of the human sellers' take more than an hour. Gemini 3.5 Flash declares round reply times: 85 percent of its counteroffers say 15, 25, 35, or 45 minutes, and its median first counteroffer comes in 25 minutes. Buyers reward speed (\cref{fig:speed}). At the same opening offer, concession, and list price, a reply within 2 minutes rather than after six hours or more cuts the share of buyers who walk away by a third and raises the share of deals by more than a third, at a negligible cost in price. Applied to each seller's own mix of reply times, these responses imply that speed alone adds about 3.5 points to the RL agent's deal rate relative to human sellers but only about 1 point relative to Gemini 3.5 Flash: speed is part of how it beats humans and little of how it beats the frontier model.

\subsubsection{Heterogeneity}
\label{subsubsec:heterogeneity}
\begin{figure}[htbp]
  \centering
  \includegraphics[width=0.8\linewidth]{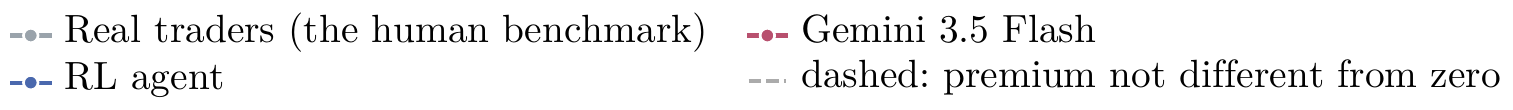}

  \smallskip
  \begin{minipage}[t]{0.49\linewidth}
    \centering
    {\small (a) Sellers, by number of feedback ratings}\par\smallskip
    \includegraphics[width=\linewidth]{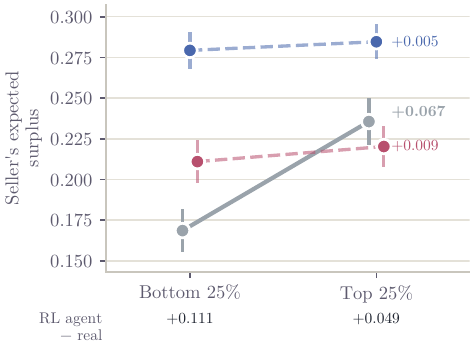}
  \end{minipage}\hfill
  \begin{minipage}[t]{0.49\linewidth}
    \centering
    {\small (b) Buyers, by number of feedback ratings}\par\smallskip
    \includegraphics[width=\linewidth]{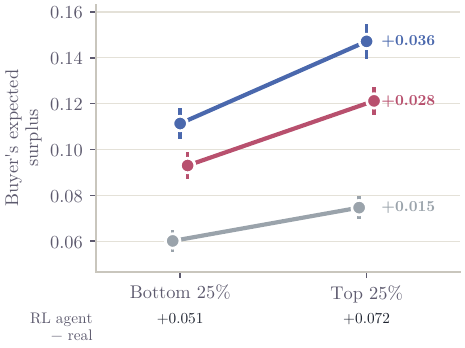}
  \end{minipage}
  \caption{Who gains most from an AI bargaining agent}
  \label{fig:who-gains}

  \medskip
  \begin{minipage}{0.95\linewidth}
    \footnotesize \textit{Notes:} Normalized expected surplus, \cref{eq:surplus-objective}, at the middle setting, for traders in the top and the bottom quarter by number of feedback ratings, adjusted for the item's category and price. Beside each line: the top quarter minus the bottom (dashed if its 95 percent confidence interval includes zero). Below each group: the RL agent minus the real traders. 95 percent confidence intervals, sellers: top minus bottom $(-0.009, +0.020)$ for the RL agent, $(-0.008, +0.026)$ for Gemini 3.5 Flash, $(+0.049, +0.085)$ for real sellers; RL agent minus real $(+0.096, +0.126)$ in the bottom quarter, $(+0.034, +0.064)$ in the top. Buyers: top minus bottom $(+0.026, +0.045)$, $(+0.020, +0.036)$ and $(+0.008, +0.021)$; RL agent minus real $(+0.045, +0.058)$ and $(+0.065, +0.080)$. 5,987 listings.
  \end{minipage}
\end{figure}

\Cref{fig:who-gains} splits the listings by the experience of the human trader, measured by the number of feedback ratings, and compares the trader with the RL agent and Gemini 3.5 Flash bargaining over the same listings. Here we return to the normalized objective of \cref{eq:surplus-objective}, because the traders being compared sell different items: the normalized measure asks how much of the room between cost and list price a trader captures, which is comparable across items, whereas dollars would mostly reflect what each group sells. Buyers gain substantially from AI bargaining whatever their experience: both bargaining agents earn well above human buyers in the bottom quarter and in the top quarter alike. For sellers the picture is more nuanced. Less experienced sellers gain from AI bargaining, especially from the RL agent, whose gain over them is more than twice that of Gemini 3.5 Flash. More experienced sellers gain less than half as much from the RL agent, and nothing from Gemini 3.5 Flash: sellers in the top quarter do as well as it does on their own listings, and business sellers do better (\cref{app:breakdown}).

\subsubsection{Welfare Analysis}
\label{subsubsec:welfare}
\begin{figure}[htbp]
  \centering
  \includegraphics[width=0.82\linewidth]{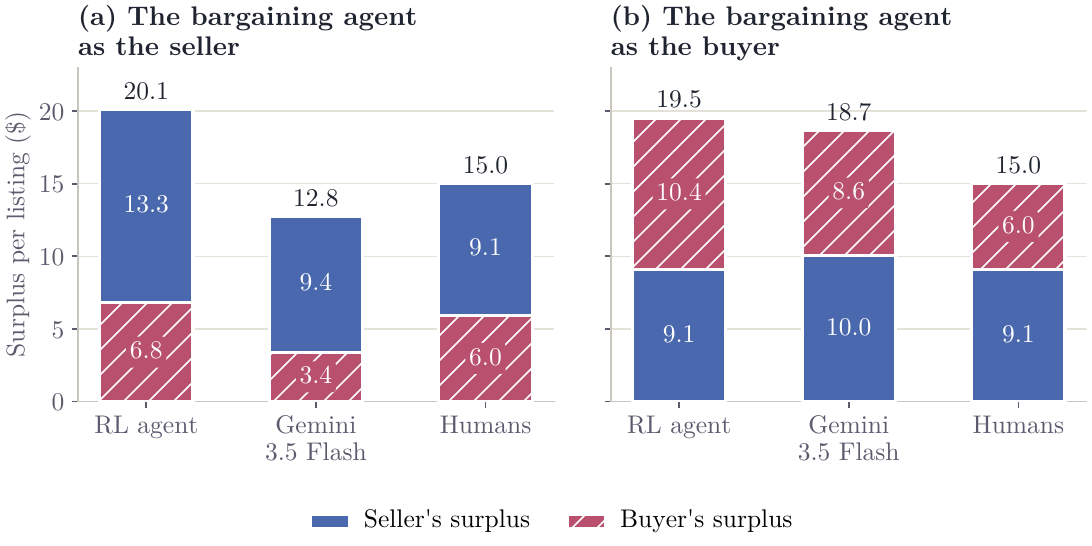}
  \caption{Surplus of the bargaining agent and of the side it faces}
  \label{fig:welfare}

  \medskip
  \begin{minipage}{0.95\linewidth}
    \footnotesize \textit{Notes:} Dollars per listing at the middle setting of the reservation prices, zero without a deal; 5,987 listings. The height of a bar is the total surplus of a session; the lower segment is the surplus of the side the bargaining agent faces, the upper its own. In panel (a) it sells and the clone buys, in panel (b) it buys and the clone sells. Its own surplus uses the reservation price it was handed; the clone's is inferred over its probed distribution, cut at the deal price, as in the human bars, where both sides are the clone.
  \end{minipage}
\end{figure}

So far we have measured each bargaining agent by its own surplus. The welfare effect of replacing a human with an AI bargaining agent also depends on the surplus of the counterparty. \Cref{fig:welfare} shows both, with the clone's surplus inferred as in the human benchmark, and their sum. As a seller, the RL agent raises total surplus rather than redistributing it. The buyer it faces keeps somewhat more than with a human seller and twice as much as with Gemini 3.5 Flash, and the total surplus of a session is a third higher than with a human seller. Gemini 3.5 Flash earns what human sellers earn but leaves the buyer little more than half of what human sellers leave, so that the total is 15 percent lower than with a human seller: the sessions that its counteroffers end are a loss to both sides.

As a buyer, the RL agent and the frontier model raise total surplus by a quarter to a third, and not at the seller's expense. Each leaves the seller about what human buyers leave; the gain comes from the sessions that human buyers abandon. These comparisons are mostly robust to where within its bounds the clone's distribution is taken to lie; \cref{app:welfare-bands} reports them at the low and high ends. Scaled to the market, these gains are substantial. Our data imply about 140 million Best Offer bargaining sessions a year in the United States alone, so delegating the seller side to the RL agent would add on the order of \$700 million a year to total surplus, and delegating the buyer side about \$600 million.\footnote{The ten days of our data contain 3.9 million US sessions (\cref{subsec:sample}), or 142 million a year if they are typical. The gain per session is the total surplus with the RL agent minus the total with the human clone in \cref{fig:welfare}: \$5.08 on the seller side and \$4.49 on the buyer side at the middle setting, and \$4.73 to \$5.35 and \$3.30 to \$6.10 at the ends of the band (\cref{app:welfare-bands}), or \$0.67 to \$0.76 billion and \$0.47 to \$0.87 billion a year. The figure is partial equilibrium: it holds the other side's behavior at today's, weights categories and price ranges as the benchmark sample does rather than as the market does, and treats each session as an independent item, although several buyers may bargain over one listing. Worldwide, with 6.0 million sessions in ten days, the figures are about half again as large.} When both sides are delegated, the trained seller and the trained buyer facing each other also create more value than the clone does playing both sides (\cref{app:h2h}).

\section{Additional Analyses}
\label{sec:additional}

\providecommand{\edit}[1]{\textcolor{red}{#1}}

This section reports two further analyses. \Cref{subsec:arbitrage} asks again whether AI bargaining agents outperform humans, with a test that needs no inference on reservation prices. \Cref{subsec:language} asks when and how a seller's messages pay.

\subsection{A Round-Trip Test}
\label{subsec:arbitrage}

\providecommand{\edit}[1]{\textcolor{red}{#1}}

The comparison of AI bargaining agents and human traders in \cref{sec:performance} rests on the reservation prices inferred in \cref{sec:reservation}, and so on the assumptions made there. This subsection asks the same question with a test that uses no reservation prices at all.

\begin{figure}[htb]
  \centering
  \includegraphics[width=0.8\linewidth]{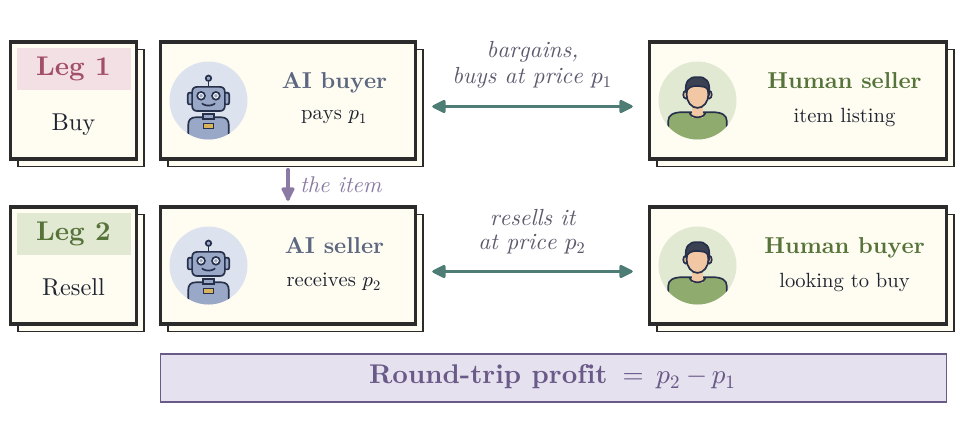}
  \caption{The round-trip test. The AI buyer buys an item at price $p_1$; the AI seller resells it at price $p_2$. The pair outperforms the humans on the other side if $p_2 - p_1$ is positive on average.}
  \label{fig:roundtrip}
\end{figure}

\paragraph{The test.}
Take a set of listings and a pair of AI bargaining agents, one buyer and one seller. The buyer bargains to buy each item from the human seller who listed it, and the seller then bargains to resell each item bought to human buyers (\cref{fig:roundtrip}). We say that the pair outperforms the humans if this round trip turns a profit. The logic is that of arbitrage. In a trade between two humans, the price the buyer pays is the price the seller receives, so a pair that bargained like the humans it faces would buy at roughly the prices at which it sells, and would earn nothing. A pair that turns a profit must be buying below the prices human buyers pay, selling above the prices human sellers receive, or both. The test does not say whether any single session went well, or which of the two agents does more of the work. But the only quantities it uses are the prices paid and received, so it needs none of the inference of \cref{sec:reservation}.

\paragraph{Implementation.}
We run the round trip against the clone, on 496 listings of the benchmark sample, with the same bargaining agent on both legs. The test needs assumptions of its own, and we choose them to work against the AI pair. For each item, the buyer is given a willingness to pay $v$ equal to the list price $p_0$. This is conservative: the true value of the item to the buyer agent is the revenue that the seller agent can expect from reselling it, which cannot exceed $p_0$.

The seller's cost is what the item is worth to it if the current attempt fails. We give the seller $K$ attempts to resell. At the last attempt the cost is zero: an item that remains unsold contributes nothing to the payoff. At each earlier attempt the cost is the revenue the seller can expect from the attempts that remain, which we compute by backward induction from the last attempt and hand to the seller as its reservation price; \cref{app:roundtrip} gives the recursion. In a market where only about 42 percent of sessions end in a deal, a single attempt is a hard test, since most of the items bought are never resold. More attempts raise the seller's cost at the earlier ones, but at any $K$ it stays below the list price, the buyer's willingness to pay, so the test never becomes lenient. We report $K$ from one to four. \Cref{app:roundtrip} gives the details.

\begin{figure}[htbp]
  \centering
  \includegraphics[width=0.72\linewidth]{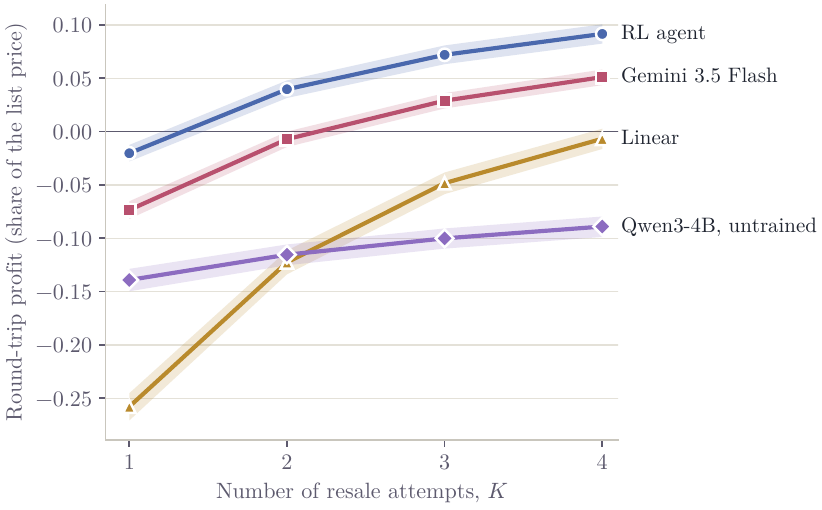}
  \caption{Round-trip profit by number of resale attempts}
  \label{fig:roundtrip-lines}

  \medskip
  \begin{minipage}{0.9\linewidth}
    \footnotesize \textit{Notes:} Profit as a share of the list price (\cref{eq:roundtrip}), with the same bargaining agent as buyer and seller against the clone. Bands: 95 percent confidence intervals from a bootstrap over listings. 496 listings.
  \end{minipage}
\end{figure}

\paragraph{Results.}
\Cref{fig:roundtrip-lines} reports the round-trip profit for one bargaining agent from each group of \cref{sec:performance}; \cref{app:roundtrip} reports the others. The results are in line with that section: at every $K$, the RL agent is ahead of the frontier model, and both are ahead of the rule-based strategy and of the untrained model. What we found there is therefore not sensitive to the assumptions behind the inference of $c$ and $v$.

The RL agent nearly breaks even with a single attempt, which is notable in a market where most sessions fail, and it turns a profit at every $K$ from two up: with four attempts it earns 9 percent of the list price, against 5 percent for GPT-5.6 and Gemini 3.5 Flash, 3 percent for the model distilled from Gemini, and a loss of 9 percent for the untrained model (\cref{tab:roundtrip}). The frontier model also turns a profit, but needs a third attempt. The rule-based strategy falls behind and only reaches break-even at four. One reason is that a rule cannot use the context of the test. The language models are told that they buy in order to resell and that a failed sale can be tried again, while the rule treats the list price as its willingness to pay, as it would in any session: it buys twice as many of the items as the frontier model and pays a quarter more for them (\cref{tab:roundtrip}). The untrained model loses at every $K$ and gains little from further attempts, because it pays more for the items than it can resell them for.

\subsection{When and How Language Pays}
\label{subsec:language}

\providecommand{\edit}[1]{\textcolor{red}{#1}}
Messages are rare on this platform: fewer than 3 percent of offers carry one (\cref{sec:data}). This does not make language models any less necessary for our question. The frontier models are language models, and a negotiator of our own must also read text, since the listings it bargains over are described in words. But it does raise the question of whether being able to write messages matters empirically in this market. Over all the sessions of \cref{sec:performance}, the RL seller earns about the same whether it writes or not. An average over mostly silent sessions can, however, hide the cases in which words matter. We study one such case: a buyer who opens with a message, to which the seller can answer in words or with a bare price.

\paragraph{Design.}
For about 2,000 listings of \cref{sec:performance}, we draw buyer openings from the clone that carry a message, and play each against two versions of the RL seller: as trained (the talking seller) and with its messages removed (the silent seller), so that the two differ only in the text. As a control, we replay the same openings with the buyer's message removed and its price kept.

\begin{figure}[htbp]
  \centering
  \includegraphics[width=0.85\linewidth]{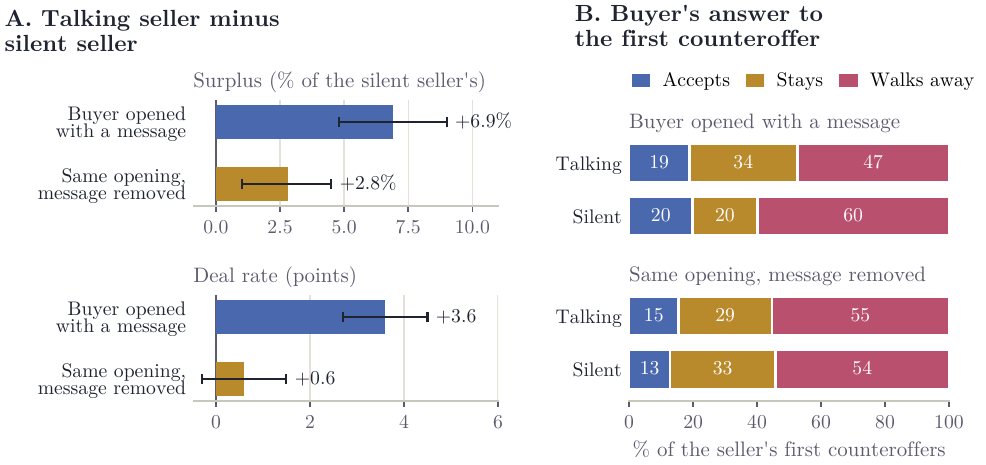}
  \caption{What the talking seller gains, and how the buyer answers its first counteroffer}
  \label{fig:msg-opening}
  \medskip
  \begin{minipage}{0.95\linewidth}
    \footnotesize \textit{Notes:} 1,972 listings, five sessions each; comparisons are paired by opening. Panel A: bars are 95 percent confidence intervals from a bootstrap over listings. Panel B: sessions in which the seller's first reply is a counteroffer; a buyer stays when it neither walks away nor declines. \Cref{tab:msg-opening-detail} reports the numbers.
  \end{minipage}
\end{figure}

\paragraph{When the buyer writes, the seller should write back.}
When the buyer has written, the talking seller earns 7 percent more surplus than the silent one (\cref{fig:msg-opening}, Panel A). The gain is in the number of deals, not in prices: the talking seller closes 3.6 points more deals, while both sellers make the same first counteroffer and close at the same price (\cref{tab:msg-opening-detail}). Panel B shows where the extra deals come from. A reply in words keeps the buyer in the conversation: fewer buyers walk away at the first counteroffer, and two thirds more stay to bargain. Half of those who stay still leave before a deal, but they close more often than those who stay with the silent seller, and enough of them close to account for the gain in deals. Without a reply in words, a buyer who wrote is more likely to walk away at once than the same buyer who did not write, although the silent seller earns the same with or without the buyer's message. When the buyer has not written, the talking seller writes in fewer than a third of the sessions, keeps no more buyers in the bargaining, and closes no more deals, and its gain is less than half as large.

This agrees with \citet{backus2026communication}, who find that the introduction of messages on eBay Germany reduced bargaining breakdown; here the effect appears where the buyer starts the conversation. \Cref{app:msg-opening} reports the full results, including the gain in dollars.

\section{Conclusion and Future Research}
\label{sec:conclusion}

This paper asked two questions about AI in agentic commerce, using millions of bargaining sessions from eBay's Best Offer platform and two instruments built from them: a clone of the market's buyers and sellers, fine-tuned on their bargaining, and bounds on their unobserved reservation prices read from the clone.

The first question was whether AI bargaining agents outperform the people they would represent. Frontier LLMs already bargain about as well as human sellers, and the strongest of them better than human buyers; simple rules from the automated-negotiation literature do about as well as the frontier models. The second question was what makes an agent good at bargaining: the general intelligence of a frontier model, or knowledge of the particular market. The answer is knowledge of the market. A small open-weights model trained against the clone outperforms every frontier LLM and the human traders on both sides of the market, and untrained, the same model is the weakest bargaining agent we tested. Its edge is not tougher bargaining. It closes more deals: like a frontier model, it rarely walks away; unlike one, it accepts an attractive offer rather than countering it, because in this market a counteroffer loses the buyer as often as not; and unlike both, it replies within minutes, because buyers stay after a quick reply. These are facts about how this market's traders respond, which no public corpus records and the platform's data do.

These findings shape what we expect of the agentic economy in three ways. First, we expect AI to take part in trade not only as an agent that buys at posted prices but also in more complex transactions such as bargaining. Second, we expect this to happen at low cost, at least in some markets, because a small open-weights model of the current generation already bargains well once it is trained on the right data. Third, we do not expect all the rents from economic intelligence in agentic commerce to go to the few firms that control general intelligence. Operating a market, and holding its data, is a source of rents as well.

We see three directions for future research. The first is to take our two-stage method, imitation followed by reinforcement learning, to the field. All our comparisons take place against the imitation model, not in the live market, and to our knowledge the agents that already bargain for consumers, such as Muse and Duet, were not built this way.
The second is to move beyond bilateral bargaining to the case in which one seller bargains with many buyers at once, where an offer to one buyer has to account for what the others might pay. The third is equilibrium. We optimized each bargaining agent against the strategies that humans use today, and a market in which many traders delegate to such bargaining agents will not look like the one they were trained on.

\bibliographystyle{plainnat}
\bibliography{sample,paper2}

\begin{thebibliography}{58}
\providecommand{\natexlab}[1]{#1}
\providecommand{\url}[1]{\texttt{#1}}
\expandafter\ifx\csname urlstyle\endcsname\relax
  \providecommand{\doi}[1]{doi: #1}\else
  \providecommand{\doi}{doi: \begingroup \urlstyle{rm}\Url}\fi

\bibitem[Amodei et~al.(2016)Amodei, Olah, Steinhardt, Christiano, Schulman, and
  Man{\'e}]{amodei2016concrete}
Dario Amodei, Chris Olah, Jacob Steinhardt, Paul Christiano, John Schulman, and
  Dan Man{\'e}.
\newblock Concrete problems in {AI} safety.
\newblock \emph{arXiv preprint arXiv:1606.06565}, 2016.

\bibitem[Azoulay et~al.(2025)Azoulay, Krieger, and Nagaraj]{azoulay2024old}
Pierre Azoulay, Joshua~L. Krieger, and Abhishek Nagaraj.
\newblock Old moats for new models: Openness, control, and competition in
  generative {AI}.
\newblock In \emph{Entrepreneurship and Innovation Policy and the Economy},
  volume~4. University of Chicago Press, 2025.
\newblock NBER Working Paper 32474.

\bibitem[Baarslag et~al.(2013)Baarslag, Hindriks, and Jonker]{baarslag2013tit}
Tim Baarslag, Koen Hindriks, and Catholijn Jonker.
\newblock A tit for tat negotiation strategy for real-time bilateral
  negotiations.
\newblock In \emph{Complex automated negotiations: theories, models, and
  software competitions}, pages 229--233. Springer, 2013.

\bibitem[Backus et~al.(2019)Backus, Blake, and Tadelis]{backus2019cheap}
Matthew Backus, Thomas Blake, and Steven Tadelis.
\newblock On the empirical content of cheap-talk signaling: An application to
  bargaining.
\newblock \emph{Journal of Political Economy}, 127\penalty0 (4):\penalty0
  1599--1628, 2019.

\bibitem[Backus et~al.(2020)Backus, Blake, Larsen, and
  Tadelis]{backus2020sequential}
Matthew Backus, Thomas Blake, Brad Larsen, and Steven Tadelis.
\newblock Sequential bargaining in the field: Evidence from millions of online
  bargaining interactions.
\newblock \emph{Quarterly Journal of Economics}, 135\penalty0 (3):\penalty0
  1319--1361, 2020.

\bibitem[Backus et~al.(2026)Backus, Blake, Pettus, and
  Tadelis]{backus2026communication}
Matthew Backus, Thomas Blake, Jett Pettus, and Steven Tadelis.
\newblock Communication, learning, and bargaining breakdown: An empirical
  analysis.
\newblock \emph{Management Science}, 72\penalty0 (4):\penalty0 3256--3275,
  2026.

\bibitem[Bergemann and Bonatti(2019)]{bergemann2019markets}
Dirk Bergemann and Alessandro Bonatti.
\newblock Markets for information: An introduction.
\newblock \emph{Annual Review of Economics}, 11:\penalty0 85--107, 2019.

\bibitem[Bergemann et~al.(2018)Bergemann, Bonatti, and
  Smolin]{bergemann2018design}
Dirk Bergemann, Alessandro Bonatti, and Alex Smolin.
\newblock The design and price of information.
\newblock \emph{American Economic Review}, 108\penalty0 (1):\penalty0 1--48,
  2018.

\bibitem[Bergemann et~al.(2026{\natexlab{a}})Bergemann, Ghili, Hu, Li, and
  Yang]{bergemann2026training}
Dirk Bergemann, Soheil Ghili, Xinyang Hu, Chuanhao Li, and Zhuoran Yang.
\newblock Training language models for bilateral trade with private
  information.
\newblock \emph{arXiv preprint arXiv:2604.16472}, 2026{\natexlab{a}}.

\bibitem[Bergemann et~al.(2026{\natexlab{b}})Bergemann, Ghili, and
  Mekel-Bobrov]{bergemann2026pbos}
Dirk Bergemann, Soheil Ghili, and Nitzan Mekel-Bobrov.
\newblock Position: The pre/post-training boundary should govern {IP} in
  industry-academia {ML} collaborations.
\newblock \emph{arXiv preprint arXiv:2605.22632}, 2026{\natexlab{b}}.

\bibitem[Bianchi et~al.(2024)Bianchi, Chia, Yuksekgonul, Tagliabue, Jurafsky,
  and Zou]{bianchi2024well}
Federico Bianchi, Patrick~John Chia, Mert Yuksekgonul, Jacopo Tagliabue, Dan
  Jurafsky, and James Zou.
\newblock How well can {LLMs} negotiate? {NegotiationArena} platform and
  analysis.
\newblock \emph{arXiv preprint arXiv:2402.05863}, 2024.

\bibitem[Brown and Sandholm(2018)]{brown2018superhuman}
Noam Brown and Tuomas Sandholm.
\newblock Superhuman {AI} for heads-up no-limit poker: {Libratus} beats top
  professionals.
\newblock \emph{Science}, 359\penalty0 (6374):\penalty0 418--424, 2018.

\bibitem[Brown and Sandholm(2019)]{brown2019superhuman}
Noam Brown and Tuomas Sandholm.
\newblock Superhuman {AI} for multiplayer poker.
\newblock \emph{Science}, 365\penalty0 (6456):\penalty0 885--890, 2019.

\bibitem[Calvano et~al.(2020)Calvano, Calzolari, Denicol{\`o}, and
  Pastorello]{calvano2020artificial}
Emilio Calvano, Giacomo Calzolari, Vincenzo Denicol{\`o}, and Sergio
  Pastorello.
\newblock Artificial intelligence, algorithmic pricing, and collusion.
\newblock \emph{American Economic Review}, 110\penalty0 (10):\penalty0
  3267--3297, 2020.

\bibitem[Campbell et~al.(2002)Campbell, Hoane, and Hsu]{campbell2002deep}
Murray Campbell, A.~Joseph Hoane, and Feng-hsiung Hsu.
\newblock Deep {Blue}.
\newblock \emph{Artificial Intelligence}, 134\penalty0 (1--2):\penalty0 57--83,
  2002.

\bibitem[Chatterjee and Samuelson(1983)]{chatterjee1983bargaining}
Kalyan Chatterjee and William Samuelson.
\newblock Bargaining under incomplete information.
\newblock \emph{Operations Research}, 31\penalty0 (5):\penalty0 835--851, 1983.

\bibitem[Chawla et~al.(2023)Chawla, Wu, Rong, Lucas, and
  Gratch]{chawla2023selfish}
Kushal Chawla, Ian Wu, Yu~Rong, Gale~M. Lucas, and Jonathan Gratch.
\newblock Be selfish, but wisely: Investigating the impact of agent personality
  in mixed-motive human-agent interactions.
\newblock In \emph{Proceedings of the 2023 Conference on Empirical Methods in
  Natural Language Processing}, pages 13078--13092, 2023.

\bibitem[Davidson et~al.(2024)Davidson, Veselovsky, Kosinski, and
  West]{davidson2024evaluating}
Tim~R. Davidson, Veniamin Veselovsky, Michal Kosinski, and Robert West.
\newblock Evaluating language model agency through negotiations.
\newblock In \emph{International Conference on Learning Representations}, 2024.

\bibitem[Faratin et~al.(1998)Faratin, Sierra, and
  Jennings]{faratin1998negotiation}
Peyman Faratin, Carles Sierra, and Nick~R Jennings.
\newblock Negotiation decision functions for autonomous agents.
\newblock \emph{Robotics and Autonomous Systems}, 24\penalty0 (3-4):\penalty0
  159--182, 1998.

\bibitem[Fish et~al.(2024)Fish, Gonczarowski, and Shorrer]{fish2024algorithmic}
Sara Fish, Yannai~A. Gonczarowski, and Ran~I. Shorrer.
\newblock Algorithmic collusion by large language models.
\newblock \emph{arXiv preprint arXiv:2404.00806}, 2024.

\bibitem[Freyberger and Larsen(2025)]{freyberger2025bargaining}
Joachim Freyberger and Bradley~J. Larsen.
\newblock How well does bargaining work in consumer markets? a robust bounds
  approach.
\newblock \emph{Econometrica}, 93\penalty0 (1):\penalty0 161--194, 2025.

\bibitem[Fu et~al.(2023)Fu, Peng, Khot, and Lapata]{fu2023improving}
Yao Fu, Hao Peng, Tushar Khot, and Mirella Lapata.
\newblock Improving language model negotiation with self-play and in-context
  learning from {AI} feedback.
\newblock \emph{arXiv preprint arXiv:2305.10142}, 2023.

\bibitem[Gao et~al.(2023)Gao, Schulman, and Hilton]{gao2023scaling}
Leo Gao, John Schulman, and Jacob Hilton.
\newblock Scaling laws for reward model overoptimization.
\newblock In \emph{Proceedings of the 40th International Conference on Machine
  Learning}, 2023.

\bibitem[Green and Plunkett(2022)]{green2022science}
Etan~A. Green and E.~Barry Plunkett.
\newblock The science of the deal: Optimal bargaining on {eBay} using deep
  reinforcement learning.
\newblock In \emph{Proceedings of the 23rd ACM Conference on Economics and
  Computation}, 2022.

\bibitem[Guo et~al.(2025)Guo, Yang, Zhang, Song, et~al.]{guo2025deepseek}
Daya Guo, Dejian Yang, Haowei Zhang, Junxiao Song, et~al.
\newblock {DeepSeek-R1} incentivizes reasoning in {LLMs} through reinforcement
  learning.
\newblock \emph{Nature}, 645:\penalty0 633--638, 2025.

\bibitem[He et~al.(2018)He, Chen, Balakrishnan, and Liang]{he2018decoupling}
He~He, Derek Chen, Anusha Balakrishnan, and Percy Liang.
\newblock Decoupling strategy and generation in negotiation dialogues.
\newblock In \emph{Proceedings of the 2018 Conference on Empirical Methods in
  Natural Language Processing}, pages 2333--2343, 2018.

\bibitem[Horton(2023)]{horton2023large}
John~J. Horton.
\newblock Large language models as simulated economic agents: What can we learn
  from homo silicus?
\newblock NBER Working Paper 31122, National Bureau of Economic Research, 2023.

\bibitem[Jacob et~al.(2022)Jacob, Wu, Farina, Lerer, Hu, Bakhtin, Andreas, and
  Brown]{jacob2022modeling}
Athul~Paul Jacob, David~J. Wu, Gabriele Farina, Adam Lerer, Hengyuan Hu, Anton
  Bakhtin, Jacob Andreas, and Noam Brown.
\newblock Modeling strong and human-like gameplay with {KL}-regularized search.
\newblock In \emph{Proceedings of the 39th International Conference on Machine
  Learning}, 2022.

\bibitem[Jones and Tonetti(2020)]{jones2020nonrivalry}
Charles~I. Jones and Christopher Tonetti.
\newblock Nonrivalry and the economics of data.
\newblock \emph{American Economic Review}, 110\penalty0 (9):\penalty0
  2819--2858, 2020.

\bibitem[Keniston(2011)]{keniston2011bargaining}
Daniel Keniston.
\newblock Bargaining and welfare: A dynamic structural analysis.
\newblock Working paper, 2011.

\bibitem[Korinek and Vipra(2024)]{korinek2024concentrating}
Anton Korinek and Jai Vipra.
\newblock Concentrating intelligence: Scaling and market structure in
  artificial intelligence.
\newblock Working Paper 33139, National Bureau of Economic Research, 2024.

\bibitem[Larsen(2021)]{larsen2021efficiency}
Bradley~J. Larsen.
\newblock The efficiency of real-world bargaining: Evidence from wholesale
  used-auto auctions.
\newblock \emph{Review of Economic Studies}, 88\penalty0 (2):\penalty0
  851--882, 2021.

\bibitem[Lewis et~al.(2017)Lewis, Yarats, Dauphin, Parikh, and
  Batra]{lewis2017deal}
Mike Lewis, Denis Yarats, Yann Dauphin, Devi Parikh, and Dhruv Batra.
\newblock Deal or no deal? end-to-end learning of negotiation dialogues.
\newblock In \emph{Proceedings of the 2017 Conference on Empirical Methods in
  Natural Language Processing}, pages 2443--2453, 2017.

\bibitem[Li et~al.(2023)Li, Chan, Zhu, Pei, Ma, Liu, and Shah]{li2023chatgpt}
Xianzhi Li, Samuel Chan, Xiaodan Zhu, Yulong Pei, Zhiqiang Ma, Xiaomo Liu, and
  Sameena Shah.
\newblock Are {ChatGPT} and {GPT-4} general-purpose solvers for financial text
  analytics? {A} study on several typical tasks.
\newblock In \emph{Proceedings of the 2023 Conference on Empirical Methods in
  Natural Language Processing: Industry Track}, 2023.

\bibitem[Liu et~al.(2026{\natexlab{a}})Liu, Guertler, Yu, Liu, Qi, Balcells,
  Liu, Tan, Shi, Lin, Lee, and Jaques]{liu2026spiral}
Bo~Liu, Leon Guertler, Simon Yu, Zichen Liu, Penghui Qi, Daniel Balcells,
  Mickel Liu, Cheston Tan, Weiyan Shi, Min Lin, Wee~Sun Lee, and Natasha
  Jaques.
\newblock {SPIRAL}: Self-play on zero-sum games incentivizes reasoning via
  multi-agent multi-turn reinforcement learning.
\newblock In \emph{International Conference on Learning Representations},
  2026{\natexlab{a}}.

\bibitem[Liu et~al.(2026{\natexlab{b}})Liu, Chen, Wang, Simchi-Levi, and
  Joachims]{liu2026learning}
Shuze~Daniel Liu, Claire Chen, Jiuqi Wang, David Simchi-Levi, and Thorsten
  Joachims.
\newblock Learning to sell: Reinforcement learning for strategic large language
  model agents in multi-product markets.
\newblock \emph{arXiv preprint arXiv:2609.33289}, 2026{\natexlab{b}}.

\bibitem[Liu et~al.(2026{\natexlab{c}})Liu, Chen, Xiao, Chen, and
  Simchi-Levi]{liu2026strategic}
Shuze~Daniel Liu, Claire Chen, Jiabao~Sean Xiao, Xin Chen, and David
  Simchi-Levi.
\newblock Strategic bargaining in multi-buyer markets: Reinforcement learning
  from verifiable rewards for {LLM} negotiations.
\newblock \emph{arXiv preprint arXiv:2607.05863}, 2026{\natexlab{c}}.

\bibitem[Liu et~al.(2026{\natexlab{d}})Liu, Chen, Xiao, Lei, Zhang, Yue, and
  Simchi-Levi]{liu2026instructing}
Shuze~Daniel Liu, Claire Chen, Jiabao~Sean Xiao, Lei Lei, Yuheng Zhang, Yisong
  Yue, and David Simchi-Levi.
\newblock Instructing {LLMs} to negotiate using reinforcement learning with
  verifiable rewards.
\newblock \emph{arXiv preprint arXiv:2604.09855}, 2026{\natexlab{d}}.

\bibitem[McIlroy-Young et~al.(2020)McIlroy-Young, Sen, Kleinberg, and
  Anderson]{mcilroy2020aligning}
Reid McIlroy-Young, Siddhartha Sen, Jon Kleinberg, and Ashton Anderson.
\newblock Aligning superhuman {AI} with human behavior: Chess as a model
  system.
\newblock In \emph{Proceedings of the 26th ACM SIGKDD International Conference
  on Knowledge Discovery \& Data Mining}, pages 1677--1687, 2020.

\bibitem[{Meta Fundamental AI Research Diplomacy Team (FAIR)} et~al.(2022){Meta
  Fundamental AI Research Diplomacy Team (FAIR)}, Bakhtin, Brown, Dinan,
  Farina, Flaherty, Fried, Goff, Gray, Hu, et~al.]{meta2022human}
{Meta Fundamental AI Research Diplomacy Team (FAIR)}, Anton Bakhtin, Noam
  Brown, Emily Dinan, Gabriele Farina, Colin Flaherty, Daniel Fried, Andrew
  Goff, Jonathan Gray, Hengyuan Hu, et~al.
\newblock Human-level play in the game of {Diplomacy} by combining language
  models with strategic reasoning.
\newblock \emph{Science}, 378\penalty0 (6624):\penalty0 1067--1074, 2022.

\bibitem[Morav{\v{c}}{\'\i}k et~al.(2017)Morav{\v{c}}{\'\i}k, Schmid, Burch,
  Lis{\'y}, Morrill, et~al.]{moravcik2017deepstack}
Matej Morav{\v{c}}{\'\i}k, Martin Schmid, Neil Burch, Viliam Lis{\'y}, Dustin
  Morrill, et~al.
\newblock {DeepStack}: Expert-level artificial intelligence in heads-up
  no-limit poker.
\newblock \emph{Science}, 356\penalty0 (6337):\penalty0 508--513, 2017.

\bibitem[Myerson and Satterthwaite(1983)]{myerson1983efficient}
Roger~B. Myerson and Mark~A. Satterthwaite.
\newblock Efficient mechanisms for bilateral trading.
\newblock \emph{Journal of Economic Theory}, 29\penalty0 (2):\penalty0
  265--281, 1983.

\bibitem[Nash(1950)]{nash1950bargaining}
John~F. Nash.
\newblock The bargaining problem.
\newblock \emph{Econometrica}, 18\penalty0 (2):\penalty0 155--162, 1950.

\bibitem[Ouyang et~al.(2022)Ouyang, Wu, Jiang, Almeida, Wainwright,
  et~al.]{ouyang2022training}
Long Ouyang, Jeff Wu, Xu~Jiang, Diogo Almeida, Carroll~L. Wainwright, et~al.
\newblock Training language models to follow instructions with human feedback.
\newblock In \emph{Advances in Neural Information Processing Systems},
  volume~35, 2022.

\bibitem[Qian et~al.(2025)Qian, Zhu, Horton, Manning, Tsai, Wexler, and
  Thain]{qian2025strategic}
Crystal Qian, Kehang Zhu, John Horton, Benjamin~S. Manning, Vivian Tsai, James
  Wexler, and Nithum Thain.
\newblock Strategic tradeoffs between humans and {AI} in multi-agent
  bargaining.
\newblock arXiv preprint arXiv:2509.09071, 2025.

\bibitem[Rubinstein(1982)]{rubinstein1982perfect}
Ariel Rubinstein.
\newblock Perfect equilibrium in a bargaining model.
\newblock \emph{Econometrica}, 50\penalty0 (1):\penalty0 97--109, 1982.

\bibitem[Schulman et~al.(2017)Schulman, Wolski, Dhariwal, Radford, and
  Klimov]{schulman2017proximal}
John Schulman, Filip Wolski, Prafulla Dhariwal, Alec Radford, and Oleg Klimov.
\newblock Proximal policy optimization algorithms.
\newblock \emph{arXiv preprint arXiv:1707.06347}, 2017.

\bibitem[Shao et~al.(2024)Shao, Wang, Zhu, Xu, Song,
  et~al.]{shao2024deepseekmath}
Zhihong Shao, Peiyi Wang, Qihao Zhu, Runxin Xu, Junxiao Song, et~al.
\newblock {DeepSeekMath}: Pushing the limits of mathematical reasoning in open
  language models.
\newblock \emph{arXiv preprint arXiv:2402.03300}, 2024.

\bibitem[Silver et~al.(2016)Silver, Huang, Maddison, Guez, Sifre,
  et~al.]{silver2016mastering}
David Silver, Aja Huang, Chris~J. Maddison, Arthur Guez, Laurent Sifre, et~al.
\newblock Mastering the game of {Go} with deep neural networks and tree search.
\newblock \emph{Nature}, 529\penalty0 (7587):\penalty0 484--489, 2016.

\bibitem[Silver et~al.(2017)Silver, Schrittwieser, Simonyan, Antonoglou, Huang,
  et~al.]{silver2017mastering}
David Silver, Julian Schrittwieser, Karen Simonyan, Ioannis Antonoglou, Aja
  Huang, et~al.
\newblock Mastering the game of {Go} without human knowledge.
\newblock \emph{Nature}, 550\penalty0 (7676):\penalty0 354--359, 2017.

\bibitem[Skalse et~al.(2022)Skalse, Howe, Krasheninnikov, and
  Krueger]{skalse2022defining}
Joar Skalse, Nikolaus H.~R. Howe, Dmitrii Krasheninnikov, and David Krueger.
\newblock Defining and characterizing reward hacking.
\newblock In \emph{Advances in Neural Information Processing Systems},
  volume~35, 2022.

\bibitem[Sutton(2019)]{sutton2019bitter}
Richard~S. Sutton.
\newblock The bitter lesson.
\newblock \url{http://www.incompleteideas.net/IncIdeas/BitterLesson.html},
  2019.

\bibitem[Tabacof and Joglekar(2026)]{tabacof2026small}
Pedro Tabacof and Sagar Joglekar.
\newblock Do small language models learn to negotiate? {A} controlled scaling
  study of {RL}-trained sellers.
\newblock \emph{arXiv preprint arXiv:2610.06204}, 2026.

\bibitem[{Thinking Machines Lab} and {Bridgewater AIA
  Labs}(2026)]{tml2026expert}
{Thinking Machines Lab} and {Bridgewater AIA Labs}.
\newblock Learning to replicate expert judgment in financial tasks.
\newblock
  \url{https://thinkingmachines.ai/news/learning-to-replicate-expert-judgment-in-financial-tasks/},
  2026.

\bibitem[Wu et~al.(2023)Wu, Irsoy, Lu, Dabravolski, Dredze, Gehrmann, Kambadur,
  Rosenberg, and Mann]{wu2023bloomberggpt}
Shijie Wu, Ozan Irsoy, Steven Lu, Vadim Dabravolski, Mark Dredze, Sebastian
  Gehrmann, Prabhanjan Kambadur, David Rosenberg, and Gideon Mann.
\newblock {BloombergGPT}: A large language model for finance.
\newblock \emph{arXiv preprint arXiv:2303.17564}, 2023.

\bibitem[Xia et~al.(2024)Xia, He, Ren, Miao, Zhang, Yang, and
  Wang]{xia2024measuring}
Tian Xia, Zhiwei He, Tong Ren, Yibo Miao, Zhuosheng Zhang, Yang Yang, and Rui
  Wang.
\newblock Measuring bargaining abilities of {LLMs}: A benchmark and a
  buyer-enhancement method.
\newblock In \emph{Findings of the Association for Computational Linguistics:
  ACL 2024}, 2024.

\bibitem[Zhu et~al.(2026)Zhu, Cui, Dufallo, Jin, Xu, Zhang, and
  Cain]{zhu2026piearena}
Chris Zhu, Sasha Cui, Will~Sanok Dufallo, Runzhi Jin, Zhen Xu, Linjun Zhang,
  and Daylian~M. Cain.
\newblock {PieArena}: Ranking and profiling language agents in realistic
  negotiation scenarios.
\newblock arXiv preprint arXiv:2602.05302, 2026.

\bibitem[Ziegler et~al.(2019)Ziegler, Stiennon, Wu, Brown, Radford, Amodei,
  Christiano, and Irving]{ziegler2019fine}
Daniel~M. Ziegler, Nisan Stiennon, Jeffrey Wu, Tom~B. Brown, Alec Radford,
  Dario Amodei, Paul Christiano, and Geoffrey Irving.
\newblock Fine-tuning language models from human preferences.
\newblock \emph{arXiv preprint arXiv:1909.08593}, 2019.

\end{thebibliography}

\appendix
\section{Data: Cleaning and Samples}
\label{app:data}

\paragraph{Cleaning.}
The raw data contain 6.6 million sessions from eBay sites worldwide, spanning March 1--10, 2026; 4.2 million are from the United States, across 34 top-level product categories. We clean them in two steps. The first applies deterministic checks that remove sessions with structural problems: sessions that do not open with a buyer's offer, sessions in which any offer exceeds the list price, sessions in which the list price or the quantity changes midway, and sessions with missing or garbled message text. The second uses an LLM to flag problems that the structural checks cannot detect, such as a message that refers to a different item or contradicts the price of the offer it accompanies; a flagged session is dropped only after a second, stricter review confirms the problem. The cleaned data contain 6.0 million sessions, 3.9 million of them from the United States, of which 162,000 contain at least one message.

\paragraph{Samples.}
From the cleaned US sessions we draw a uniform random sample of 982,891 sessions. We hold out 10,000 for testing and 2,000 for validation, and train the imitation model of \cref{sec:imitation} on the remaining 970,891, the training sample; the descriptive statistics of \cref{sec:data} use this sample with 65 duplicate records merged, 970,826 \edit{sessions}. A third uniform sample of 954,724 sessions, which shares no session with the first, trains the evaluation clone against which \cref{sec:performance} evaluates every \edit{bargaining agent} (\cref{tab:clones}). The benchmark sample of \cref{sec:reservation,sec:performance} is described in \cref{app:protocol}.

\FloatBarrier
\section{Message Labels}
\label{app:labels}

This appendix describes the message labels of \cref{subsec:labels}: why we use them and how the set is organized (\cref{app:labels-design}), how we assign them to messages (\cref{app:labels-annotation}), and the definition of each label (\cref{app:labels-defs}).

\subsection{Design of the Label Set}
\label{app:labels-design}

The labels serve two purposes in our analysis. First, they act as a short, structured chain of thought for the clone: before writing a message, the model declares the moves the message will make (\cref{subsec:sft}). Second, they make it possible to measure how well the clone reproduces the content of human messages, which would be difficult to compare as raw text (\cref{subsec:fit} and \cref{app:fit}).

Both purposes call for labels that describe what a message \emph{does} in the \edit{bargaining}, not its topic or tone alone. Each label therefore corresponds to a \edit{bargaining move}, and the labels are grouped by the function the move serves: justifying a price, creating pressure through availability, anchoring a position, building a relationship, managing the tone of the exchange, handling the mechanics of the deal, and threatening. Labels are not mutually exclusive, because a single message often makes several moves, for instance stating a limit while thanking the buyer. The set is closed: every message is described using only these 28 labels. Labels are defined by function, so they apply to messages in any language; for example, the Italian \emph{ultimo prezzo} and the German \emph{letzter Preis} both count as a firm statement of the seller's limit.

We built the set from the data, by reading messages from the eBay corpus and grouping recurring moves, and we revised it over several rounds.

\subsection{Annotation Procedure}
\label{app:labels-annotation}

A language model assigns the labels. For each message, the labeler receives \edit{the bargaining up to} that point, the message and the offer it accompanies, the final outcome of the \edit{session}, and the full definitions of the labels in \cref{app:labels-defs}. It returns the set of labels that apply, chosen from the closed set.

Each definition in \cref{app:labels-defs} has two parts, which correspond to two decisions. The first part states when the label applies, with examples of messages that qualify. The second part states when the label must be removed even though it may seem to apply, with examples of look-alike messages that do not qualify. Many of these exclusions settle the boundary between two neighboring labels. For example, a past offer that the seller turned down is evidence about the market price and counts as \emph{Market data}, while a competing offer that is still open is used to create urgency and counts as \emph{Competition}.

We check the labeler's output in three ways. We reject any output that uses a label outside the closed set. We check that labels that refer to prices are consistent with the price of the offer the message accompanies. And we send low-confidence and borderline assignments to a stronger model for review.

The labeler sees how the \edit{session} ended, which helps it interpret ambiguous messages. This information enters only the labels. It never enters the inputs of the clone, which must choose its actions using only what a trader could see at the time.

\subsection{Label Definitions}
\label{app:labels-defs}

The definitions below are those given to the labeler. For each label we list up to two examples of messages that qualify ($+$) and up to two look-alike messages that do not ($-$), with the reason in parentheses. The full set of examples and exclusion rules is available with our replication materials.

{\small

\subsubsection*{Price justification}
\paragraph{Market data.}
Cites external pricing context to justify a price position --- specific or vague. The communicative function is market-level price justification: the speaker appeals to what the broader market says this type of item is worth. Covers comparable sales, competitor prices, original/retail/MSRP price, manufacturer or supplier pricing, local market alternatives, past competing offers used as revealed-demand evidence, and implicit claims that the current price is favorable relative to market norms. Threshold is generous: vague market appeals qualify as long as the intent is to claim external pricing context supports their position. Does not cover active competing offers invoked to create rival-urgency --- that is \emph{Competition}.
\begin{itemize}[leftmargin=1.5em]
  \item[$+$] ``You can find similar ones listed between \$X and \$Y right now''
  \item[$+$] ``I've already turned down offers at \$100''
  \item[$-$] ``This feels overpriced to me'' (personal opinion, no external pricing reference)
  \item[$-$] ``After eBay fees and shipping I barely break even'' (speaker's own cost burden, not external data)
\end{itemize}

\paragraph{Item value.}
Defends or holds the price via item-specific attributes --- rarity, condition, provenance, discontinuation, included accessories, graded quality, restoration effort. The primary communication goal is to argue the item deserves the stated price (upward pressure or holding firm).
\begin{itemize}[leftmargin=1.5em]
  \item[$+$] ``This is a signed first edition'' (nearly impossible to find one of these)
  \item[$+$] ``It has been professionally restored and runs like new''
  \item[$-$] ``Counter-offer naming a price without mentioning anything about the item itself'' (no value argument present)
  \item[$-$] ``Sold as-is, used condition, no returns'' (disclosing condition for final-sale terms, not defending the price; that is \emph{Disclose terms})
\end{itemize}

\paragraph{Defects.}
References defects, wear, damage, missing parts, age, or depreciation as an argumentative reason to push price downward. The defect must be doing argumentative work --- deployed as a reason to lower the price.
\begin{itemize}[leftmargin=1.5em]
  \item[$+$] ``There is a hairline crack on the base so \$X seems more reasonable to me''
  \item[$+$] ``The original remote is missing which is why I am offering less''
  \item[$-$] ``Just so you know there is a small crack on the back'' (mentioning it upfront, not using it as leverage)
  \item[$-$] ``Yes there is some wear, you are right about that'' (confirming the observation without pressing for a concession)
\end{itemize}

\subsubsection*{Availability pressure}
\paragraph{Competition.}
Introduces a rival --- a competing buyer or competing seller --- as the mechanism of pressure, making the counterpart feel they might lose this deal to someone else. Works in both directions --- seller side: competing buyer, active offer, or interested party for this item; buyer side: competing seller, alternative listing, or accessible substitute source. Two requirements: (1) the competing party or source must be specific enough to feel real --- named platform, identified party, known price, or active offer; (2) the speaker must signal intent or readiness to act on the alternative, not merely cite it as price evidence. The receiver`s expected response is urgency driven by rivalry: 'if I don`t act, someone else wins this deal.' Does not co-fire with \emph{Market data} when a competing offer names a price --- the named price anchors the rival's credibility, not independent market data.
\begin{itemize}[leftmargin=1.5em]
  \item[$+$] ``There is another buyer ready to pay \$100 right now'' (seller-side competing buyer with intent to act)
  \item[$+$] ``I have another offer sitting on the table right now'' (seller-side active offer)
  \item[$-$] ``Look at StockX right now'' (they're going for \$80 brand new --- named platform cited as price evidence with no exit threat; that is \emph{Market data} only)
  \item[$-$] ``I can buy a totally new one for \$90'' (competing source as market/ceiling argument with no signal of acting on it; that is \emph{Market data} only)
\end{itemize}

\paragraph{Item availability.}
Signals that the item itself has limited supply --- stock is finite, running out, or the item is popular enough that it may not remain available. Fires on specific stock claims or vague demand/popularity claims, as long as the intent is to pressure the counterpart to commit before the item is gone. Threshold is generous.
\begin{itemize}[leftmargin=1.5em]
  \item[$+$] ``We only have one left''
  \item[$+$] ``Inventory is going fast'' (we have already sold four of these today)
  \item[$-$] ``This is a great product that everyone loves'' (quality praise with no scarcity implication)
  \item[$-$] ``This is a very popular item with collectors'' (general desirability, no urgency implied)
\end{itemize}

\paragraph{Deal availability.}
Signals that the current deal, price, or offer has a limited time window that is independent of item stock --- the offered price or terms will expire or change on a specific timeline regardless of how much inventory exists. The semantic test: would this deal window exist even if the item were plentiful? If yes, the pressure is on the deal itself and this label fires. If the urgency is only because items are running out, it is absorbed entirely by \emph{Item availability}.
\begin{itemize}[leftmargin=1.5em]
  \item[$+$] ``This offer is only valid through Friday''
  \item[$+$] ``This price holds if you place the order within 48 hours''
  \item[$-$] ``Please buy soon, we are running low on stock'' (urgency from scarcity, not a price deadline; that is \emph{Item availability})
  \item[$-$] ``Buy before it sells out'' (stock-driven urgency, not a deal expiry; that is \emph{Item availability})
\end{itemize}

\subsubsection*{Position anchoring}
\paragraph{Final position.}
Speaker signals their exit from the \edit{bargaining} to create pressure on the counterpart --- the implicit message is `accept now or lose the deal.' The exit signal and the pressure it creates are inseparable: the speaker is not merely describing intent to leave but using the threat of leaving as leverage to force the counterpart's hand. The communicative act is sequence-closing with a pressure function: if rejected, the deal is dead. The core test is intuitive, not keyword-based: would the counterpart feel urgency to accept now or lose this deal? Explicit markers ("final offer", "last offer", "take it or leave it") are sufficient but not necessary --- implicit walkaway signals (going elsewhere, dropping it, working with someone else) qualify equally. A specific price need not be named.
\begin{itemize}[leftmargin=1.5em]
  \item[$+$] ``This is my final offer, take it or leave it''
  \item[$+$] ``Last offer''
  \item[$-$] ``This is the best we can do at this time'' (the qualifier leaves room for re-engagement; that is \emph{Cost limit (seller, soft)} + a \emph{Cost limit} label only)
  \item[$-$] ``I will not go below \$X'' (a floor with no exit signal attached; that is \emph{Cost limit (seller, firm)} + a \emph{Cost limit} label only)
\end{itemize}

\paragraph{Invoke compromise.}
Speaker offers a concession --- unilateral or mutual --- specifically as a move to encourage the counterpart to close the deal. Two forms: (A) unilateral sweetener --- sender adds value or reduces cost for the receiver to make the deal more attractive, without requiring the receiver to give anything back beyond agreeing to close (`I'll cover shipping if you accept`, 'We can combine shipping to save you some cost`, 'I`ll throw in the case for free'); (B) mutual give-and-take --- sender proposes a midpoint or conditional trade where both parties move from their current positions (`split the difference', `I'll go to \$X if you come up to \$Y`, 'meet me halfway'). The unifying test: is the concession being offered specifically to push toward closing the deal? If yes, \emph{Invoke compromise} fires. Co-fires with an \emph{Shipping terms} or \emph{Other terms} subtype when the concession involves a non-price deal condition such as shipping or warranty.
\begin{itemize}[leftmargin=1.5em]
  \item[$+$] ``I can come down to \$X to meet you halfway'' (mutual give-and-take)
  \item[$+$] ``How about we split the difference and settle at \$X?'' (mutual give-and-take)
  \item[$-$] ``I already brought it down from \$139 to \$129'' (citing a past move as fairness evidence, not offering a new concession; that is \emph{Cost rationale or Conduct rationale})
  \item[$-$] ``You can combine the shipping costs'' (informational statement about a term with no closing push; that is \emph{Shipping terms} only)
\end{itemize}

\paragraph{Cost limit (seller, firm).}
Seller states an absolute, unconditional price floor using non-negotiable language --- the limit is presented as a hard wall that will not move regardless of circumstances. Typical markers: `cannot go lower', `will not', `that's my price`, 'that`s it', `rock bottom', `absolute lowest', `as low as I can go', `lowest I can go'. Also applies for non-English absolute markers (`Ultimo prezzo', `Letzter Preis'). Applies to any cost component (item price or service cost) when the seller is speaking.

\paragraph{Cost limit (seller, soft).}
Seller states a current-best or conditional price floor --- language implies the limit may be context-dependent or could shift under different circumstances. The seller draws a line but leaves room for empathy rather than confrontation. Typical markers: `my best offer', `best I can do', `best price', `my best', `best at this time', `not right now', `not today', `maybe later I could come down', `the most I can do'. Applies to any cost component (item price or service cost) when the seller is speaking.

\paragraph{Cost limit (buyer).}
Buyer states any ceiling on what they will pay --- firm or soft in tone. The buyer signals they cannot or will not go higher than their current position on any cost component (item price, shipping, tariffs, or total cost). Typical markers: `this is my max', `can't go higher`, 'can`t extend anymore', `highest I can do', `my budget is', `best I can do' (from buyer), `this would be my max', `I will not pay for X'. Tone judgment is not required --- any buyer-side cost ceiling qualifies.

\subsubsection*{Relationship and trust}
\paragraph{Credibility.}
Cites externally verifiable authority to build trust --- eBay feedback score, domain expertise, professional title, institutional affiliation, years of verified experience in the category, exclusive or authorized market position, or a distinctive practice that sets the speaker apart from competitors in a verifiable way. The key requirement: the claim must be something the counterpart could, in principle, check or corroborate --- not just a self-assertion of character.
\begin{itemize}[leftmargin=1.5em]
  \item[$+$] ``I have over 500 positive feedbacks on eBay''
  \item[$+$] ``I am a certified appraiser for this type of item''
  \item[$-$] ``I have bought from you a couple of times before'' (shared transaction history; that is \emph{Rapport})
  \item[$-$] ``I always pay right away'' (a behavioral claim with nothing verifiable behind it)
\end{itemize}

\paragraph{Rapport.}
Speaker invests in the relationship itself --- warmth directed outward at the counterpart or the relationship, independent of any constraining move being delivered. The content would be appropriate and meaningful even if no rejection or limit followed. Forms: compliments about the seller or their store, shared enthusiasm, relational history with this specific counterpart, personal address that creates a sense of connection, playful or humorous exchanges that build personal connection. The test: remove any constraining move from the message --- does the warm content still stand on its own? If yes, \emph{Rapport}.
\begin{itemize}[leftmargin=1.5em]
  \item[$+$] ``I really love your store, I always enjoy buying from you''
  \item[$+$] ``I have bought from you twice before and you always treat me right''
  \item[$-$] ``Hello friend, thank you for your trust'' (a generic opener anyone could receive; not personalized)
  \item[$-$] ``Dear friend, I really want to work with you'' (template language with no personal detail)
\end{itemize}

\paragraph{Personal story.}
Speaker shares a personal story --- positive or negative --- to make the counterpart care about them as a person and respond with empathy. Forms: positive (sentimental item attachment, years-long dedicated search, meaningful collection backstory, personal relationship to the item) or negative (financial hardship, difficult life circumstances, personal loss). The speaker is pointing inward at their own life or emotional relationship to the transaction. Two-part test: (1) is the goal to evoke emotional sympathy rather than to explain a functional constraint rationally? AND (2) is the story concrete and individuated --- a specific narrative element only this speaker could tell, not a generic structural fact that any buyer or seller in the same category would also face?
\begin{itemize}[leftmargin=1.5em]
  \item[$+$] ``I have been looking for this for three years'' (it is for my dad's collection)
  \item[$+$] ``This is for my late father and it means a great deal to me''
  \item[$-$] ``I really want this item'' (generic interest with no personal story behind it)
  \item[$-$] ``I have bought from you before'' (relational context, not a personal story; that is \emph{Rapport})
\end{itemize}

\subsubsection*{Communication and tone}
\paragraph{Hope.}
The cushioning is carried by a hope or wish expression --- the speaker signals desire that the constraining move will be acceptable or that resolution is possible. Typical markers: `I hope', `I wish', `hopefully', `I'd love to`, 'I`d like to'. Inherits the parent tether: must accompany a constraining move in the same message. Can co-fire with \emph{Apology}, \emph{Gratitude (opening)}, and \emph{Gratitude (closing)} when multiple softening expressions appear in the same message.
\begin{itemize}[leftmargin=1.5em]
  \item[$+$] ``I hope this works for you'' (hope expression attached to a firm price hold)
  \item[$+$] ``I wish I could do more but this is really my limit''
  \item[$-$] ``Hope to do business with you!'' (sales opener, no constraining move present)
  \item[$-$] ``Looking forward to your purchase!'' (forward-looking courtesy, nothing being cushioned)
\end{itemize}

\paragraph{Apology.}
The cushioning is carried by an apology, regret, or reluctance expression --- the speaker signals they are sorry or regretful about the constraining position being delivered. Typical markers: `I'm sorry`, 'unfortunately`, 'I regret`, 'I`m afraid', `sadly', `I apologize', `I hate to say'. Inherits the parent tether: must accompany a constraining move in the same message. Can co-fire with \emph{Hope}, \emph{Gratitude (opening)}, and \emph{Gratitude (closing)}.
\begin{itemize}[leftmargin=1.5em]
  \item[$+$] ``I am sorry but I just cannot go any lower''
  \item[$+$] ``Unfortunately I am unable to accept that offer''
  \item[$-$] ``I'm sorry for the confusion about the listing'' (addressing a factual error, not a \edit{bargaining softener})
  \item[$-$] ``Apologies for the late reply'' (logistical apology, no price position being cushioned)
\end{itemize}

\paragraph{Gratitude (opening).}
The cushioning opens with a thank-you or appreciation phrase before delivering the constraining content --- gratitude appears at or near the start of the message. Typical markers: `Thank you for your offer, but...', `Thanks for reaching out, however...', `I appreciate your interest, but...', `Thank you for considering, unfortunately...'. Inherits the parent tether: must accompany a constraining move in the same message. Can co-fire with \emph{Hope} and \emph{Apology}.
\begin{itemize}[leftmargin=1.5em]
  \item[$+$] ``Thank you for your offer but the best I can do is \$X'' (gratitude leads, constraint follows)
  \item[$+$] ``Thanks for reaching out, however I cannot go below \$X''
  \item[$-$] ``Thank you for your offer!'' (standalone acknowledgment, no constraining move present)
  \item[$-$] ``I cannot go lower. Thank you for your understanding.'' (gratitude at the end; that is \emph{Gratitude (closing)})
\end{itemize}

\paragraph{Gratitude (closing).}
The cushioning closes with a thank-you or appreciation phrase after delivering the constraining content --- gratitude appears at or near the end of the message. Typical markers: `...thank you for your understanding', `...I appreciate your patience', `...thanks for your business', `...thank you for shopping with us', `...appreciate you considering'. Inherits the parent tether: must accompany a constraining move in the same message. Can co-fire with \emph{Hope} and \emph{Apology}.
\begin{itemize}[leftmargin=1.5em]
  \item[$+$] ``I cannot go any lower than this, thank you for your understanding''
  \item[$+$] ``This is my best price'' (I appreciate your patience)
  \item[$-$] ``Thank you for your offer but I cannot go lower'' (gratitude at the opening; that is \emph{Gratitude (opening)})
  \item[$-$] ``Thank you!'' (bare sign-off with no constraining move present in the message)
\end{itemize}

\paragraph{Cost rationale.}
Speaker cites a concrete cost or financial burden they personally bear as the arithmetic reason for their position. The argument is calculable and empirical: platform fees (eBay commission), cost basis or purchase price investment in the item, taxes, customs or import duties, shipping overhead, currency exchange losses, or any other specific financial cost that explains why the price cannot move. Fires for both buyers (citing customs, currency exchange, resale margin) and sellers (citing eBay fees, cost basis, margin squeeze). Can co-fire with \emph{Conduct rationale} when the same message combines a cost argument with a fairness or conduct claim.

\paragraph{Conduct rationale.}
Speaker appeals to norms of fairness, equity, or their own prior conduct as evidence that their position is reasonable. The argument is normative rather than arithmetic: a subjective claim that the price is fair or reasonable, citation of prior concessions or price moves as evidence of good faith, appeal to the \edit{bargaining} history as justification, or a sincerity or intent disclaimer asserting honest dealing. Can co-fire with \emph{Cost rationale} when the same message combines a conduct or fairness argument with a concrete cost argument.

\paragraph{Request information.}
Asks a meaningful factual question about the item, its condition, provenance, accessories, or related services (shipping, payment, authentication, availability) that the speaker genuinely needs answered to evaluate or complete the deal. The question must seek new information the speaker does not already have.
\begin{itemize}[leftmargin=1.5em]
  \item[$+$] ``Does this come with all the original accessories?''
  \item[$+$] ``How would you describe the overall condition?''
  \item[$-$] ``Can you take this offer?'' (a \edit{bargaining move} phrased as a question, not a real inquiry)
  \item[$-$] ``Would you accept \$X?'' (asking for acceptance, not for information)
\end{itemize}

\paragraph{Challenge a claim.}
Disputes the accuracy or legitimacy of a specific statement or representation the counterpart has made or implied --- about item description, pricing, prior behavior, transaction terms, or any other factual matter. The key requirement: a specific counterpart statement or representation must be the target, not just the counterpart`s offer or price position. Forms: (a) item description disputes --- contradicting how the counterpart described the item ('you listed it as new but there are scratches`); (b) pricing or behavior inconsistency --- pointing out a prior price, offer, or commitment that contradicts the current position ('you offered \$630 before, now you won`t honor it'); (c) market claim disputes --- countering the counterpart`s market assertion with evidence; (d) transaction term disputes --- challenging the legitimacy or accuracy of a stated fee, shipping cost, or policy ('\$22 for shipping seems high`, 'these ship for free'). Co-fires with \emph{Market data} when external evidence is used both to dispute a claim and to make a price argument.
\begin{itemize}[leftmargin=1.5em]
  \item[$+$] ``You were offering this for \$100 before, now you are asking \$120''
  \item[$+$] ``You listed it as new but there are clearly scratches in the photos''
  \item[$-$] ``Your offers are WAY too low'' (displeasure with a price position, no specific claim disputed)
  \item[$-$] ``I see similar ones going for less on eBay'' (a market price argument not targeting any specific counterpart claim; that is \emph{Market data} only)
\end{itemize}

\subsubsection*{Deal mechanics}
\paragraph{Shipping terms.}
Brings a shipping-related condition into the \edit{bargaining} as a factor that shapes, constrains, or sweetens the deal --- shipping cost, shipping method, delivery speed, packaging quality, pickup vs delivery, or return shipping. The critical test: is the shipping term something either party can act on or have their deal outcome affected by? If yes, this fires. Co-fires with \emph{Other terms} when the same message also brings in a non-shipping service term.
\begin{itemize}[leftmargin=1.5em]
  \item[$+$] ``I cannot go any higher because shipping is already too expensive (co-fires with \emph{Cost limit (seller, firm)} + a \emph{Cost limit} label)''
  \item[$+$] ``I will cover the shipping cost if you accept''
  \item[$-$] ``The shipping rate is set by eBay and I have no control over it'' (speaker's internal constraint; that is \emph{Cost rationale or Conduct rationale})
  \item[$-$] ``My address is...'' (post-deal logistics, \edit{no bearing on the bargaining})
\end{itemize}

\paragraph{Other terms.}
Brings any non-shipping transaction condition into the \edit{bargaining} as a factor that shapes, constrains, or sweetens the deal --- customs duties or tariffs that fall on the counterpart, warranty terms, return/refund policy, payment method, authentication services, incoterms (e.g. DDP/DAP), or any other non-price non-shipping deal condition. The critical test: is the term something either party can act on or have their deal outcome affected by? If yes, this fires. Co-fires with \emph{Shipping terms} when the same message also brings in a shipping term.
\begin{itemize}[leftmargin=1.5em]
  \item[$+$] ``You will need to handle customs clearance and any tariffs on your end''
  \item[$+$] ``This comes with a full 3-year warranty''
  \item[$-$] ``I cannot go lower because taxes are so high on my end'' (the counterpart cannot act on this; that is \emph{Cost rationale or Conduct rationale})
  \item[$-$] ``The exchange rate makes this expensive for me since I am in Australia'' (an internal burden; that is \emph{Cost rationale or Conduct rationale})
\end{itemize}

\paragraph{Disclose terms.}
Sender restates or clarifies fixed factual conditions of the deal --- item condition, sale policy, what is or is not included, payment policy, or logistical facts --- without introducing them as leverage. The communicative goal is informational: ensuring the counterpart has accurate expectations and is not caught off guard. The receiver is not being invited to \edit{bargain over} these conditions; they are simply being informed they exist. The key test: is the sender filling in a gap in the counterpart's information, or deploying a term to move the deal? If the former, \emph{Disclose terms} fires.
\begin{itemize}[leftmargin=1.5em]
  \item[$+$] ``Sold as-is, used condition, no returns''
  \item[$+$] ``Just so you know, this does not include the original box''
  \item[$-$] ``I will cover shipping if you accept'' (a term introduced as a conditional sweetener; that is \emph{Shipping terms})
  \item[$-$] ``It is used condition so the price already reflects that'' (condition cited to justify the price; that is \emph{Cost rationale or Conduct rationale})
\end{itemize}

\paragraph{Signal readiness to close.}
Speaker signals readiness or commitment to transact as a reason to close the deal. Three forms: (a) buyer payment readiness --- explicit payment commitment or ability to pay immediately; (b) seller fulfillment speed --- prompt shipping offered as a deal sweetener; (c) either party signaling eagerness or willingness to close, framed as an argument for the counterpart to accept. The signal must have a deal-facilitating function --- it is offered to make closing more attractive. Readiness does not require explicit time words (`right now', `today') --- commitment-to-close language qualifies too.
\begin{itemize}[leftmargin=1.5em]
  \item[$+$] ``I can send payment right now the moment you accept''
  \item[$+$] ``I have PayPal ready to go''
  \item[$-$] ``I will ship within 3 business days'' (a routine timeline, not offered as a deal incentive)
  \item[$-$] ``Payment is due within 24 hours of purchase'' (a standard policy, not a readiness signal)
\end{itemize}

\paragraph{Bundle or volume.}
Introduces multi-item quantity, a bundle arrangement, or an add-on item into the current transaction as leverage to justify a price change or shipping concession. Forms: buying or selling multiple units at a volume price; combining distinct items into one transaction for a discount; requesting an add-on item or accessory be included with the main item; citing expected repeat or future purchases as grounds for a current concession. The test: is the quantity or multi-item scope the mechanism for the pricing argument? If yes, \emph{Bundle or volume}.
\begin{itemize}[leftmargin=1.5em]
  \item[$+$] ``I would like to order three of these'' (can you do a better price per unit?)
  \item[$+$] ``If you include the case I will meet your asking price''
  \item[$-$] ``I will definitely keep buying from you if this goes well'' (a vague future promise used as warmth, no current price leverage; that is \emph{Rapport})
  \item[$-$] ``I have bought from you five times already'' (relational history cited for warmth; that is \emph{Rapport})
\end{itemize}

\subsubsection*{Threats}
\paragraph{Threaten to report.}
Threatens to invoke a formal accountability mechanism against the counterpart --- negative/neutral feedback, reporting to eBay, filing a dispute, or escalating to external authorities. The threat targets the counterpart's reputation or standing through a formal channel.
\begin{itemize}[leftmargin=1.5em]
  \item[$+$] ``I will leave negative feedback if you do not honor this''
  \item[$+$] ``I am going to report this listing to eBay''
  \item[$-$] ``I am going to tell everyone about this'' (a vague threat with no formal channel involved)
  \item[$-$] ``I will not be shopping here again'' (walking away, not threatening a formal report; that is \emph{Final position})
\end{itemize}

}

\FloatBarrier
\section{Simulation Protocol}
\label{app:protocol}

\providecommand{\edit}[1]{\textcolor{red}{#1}}
\begingroup\color{red}
This appendix sets out how the simulations of \cref{sec:performance} are run and scored.

\paragraph{Sample.}
The benchmark sample consists of 6,171 listings from sessions that no imitation model and no trained \edit{bargaining agent} was trained on. It covers ten product categories and, within each, five ranges of list price, the quintiles of the category; we draw up to 200 listings in each of the 50 cells, so that cheap and expensive items and all categories are represented. Every listing comes with its real \edit{session}, which provides the human deal rates. The bounds of \cref{sec:reservation} are computed on 6,169 of these listings, since two produce text the imitation model's tokenizer rejects. For the simulations, the bounds on both $c$ and $v$ must be usable, which leaves 6,007 listings, and we keep the 5,987 with a list price of at most \$10,000.

\paragraph{Reservation prices.}
For each listing and draw, we take one uniform random number for $c$ and one for $v$ and read each off the three distributions of \cref{sec:performance}: the lower and upper bounds of \cref{sec:reservation} and their midpoint. The settings therefore differ only in the distribution, not in sampling noise. The same draws are used for every \edit{bargaining agent}, so that two \edit{bargaining agents} can be compared listing by listing.

\paragraph{The session.}
The buyer opens: in the seller simulations, the clone of the buyers makes the opening offer, and in the buyer simulations, the \edit{bargaining agent} does. The sides then alternate. A \edit{session} ends with an acceptance, with a walk-away, or after 12 turns, and each side makes at most five offers, the most in any real \edit{session}. In the seller simulations, a buyer's decline also ends the \edit{session}, since real sellers do not answer a declined counteroffer with a new one; in the buyer simulations, a seller's decline does not, and the buyer may make a new offer. A seller may not offer more than the list price, \edit{and neither may a buyer, since a buyer willing to pay more can simply buy at the list price and no real buyer offers more;} prices are in whole cents. The deal price is the offer that stands when the acceptance arrives. Every move after the opening, other than a walk-away, carries a response time, and a \edit{session} in which the \edit{bargaining agent} replies more slowly than the platform allows, 24 hours for a seller and 96 hours for a buyer, is excluded. Such \edit{sessions} are rare: at most 0.07 percent of any \edit{bargaining agent}'s \edit{sessions} (GPT-5.6 as a seller), 0.01 percent of the trained seller's, and none on the buyer side.

\paragraph{Sampling.}
The clone samples its moves at temperature one, without constraints on the form of its reply, so that it represents the variety of human traders rather than the most typical one. The trained and distilled \edit{bargaining agents} sample at temperature 0.7. A reply that cannot be read, or a move that the rules above make impossible to record, such as a seller's offer above the list price, may be sent again up to twice, with a note on what was wrong; this applies to every \edit{bargaining agent} that is a language model. A move that breaks one of the conventions stated in a prompt is recorded as it is.

\paragraph{Scoring.}
The main text measures a \edit{bargaining agent} by its expected surplus per listing in dollars, $p - c$ for a seller and $v - p$ for a buyer when a deal is reached at price $p$, and zero otherwise. The \edit{bargaining agents} themselves pursue a normalized version of it,
\begin{equation}
  U_s = \mathbb{E}\Bigl[D\,\frac{p - c}{p_0 - c}\Bigr],
  \qquad
  U_b = \mathbb{E}\Bigl[D\,\frac{v - p}{v}\Bigr],
  \label{eq:surplus-objective}
\end{equation}
where $D$ indicates a deal, $p_0$ is the list price, and the expectation is over listings, reservation prices, and \edit{sessions}: a seller is scored by the share it captures of the range between its cost and the list price, and a buyer by the share of its willingness to pay that it keeps, so that expensive items do not dominate training. Ranking the \edit{bargaining agents} by the normalized objective gives the same picture as ranking them by dollars (\cref{fig:app-surplus-normalized}), and the dollar measure is, if anything, conservative for the RL agent, which leads on a measure it was not trained to maximize.

Each \edit{session} is scored by the share in \cref{eq:surplus-objective}\edit{, not clipped,} and by the surplus in dollars, $p - c$ or $v - p$, with zero for no deal. The share can fall below zero, when a seller sells below its cost or a buyer pays more than its value, and it is not bounded below. It cannot exceed one, because neither side may offer more than the list price. \edit{A buyer's offer above the list price is not recorded: the clone draws its move again, and a \edit{bargaining agent} we evaluate is asked for another, as for any move that cannot be recorded.} We average over a listing's draws, then over listings, with each listing counting equally\edit{; the main text reports the middle settings, and the averages of \cref{app:settings} are, in addition, over the three settings}. Confidence intervals for differences between \edit{bargaining agents} come from 1,000 bootstrap resamples of listings, so that each comparison is paired by listing.
\endgroup

\FloatBarrier
\section{Training Details}
\label{app:training}

\providecommand{\edit}[1]{\textcolor{red}{#1}}
\begingroup\color{red}
\paragraph{Two imitation models.}
\edit{A \edit{bargaining agent} trained against an imitation model may score well against it by reward hacking, exploiting moves to which the model answers unlike real traders, rather than by \edit{bargaining} well. We therefore keep the model that the trained \edit{bargaining agents} are built with apart from the model they are evaluated against. The first, the \emph{training clone}, is the imitation model of \cref{sec:imitation}. The second, the \emph{evaluation clone}, is trained by the same procedure on a separate uniform sample of 954,724 sessions that shares no session with the first and contains none of the listings used in \cref{sec:performance}. \Cref{tab:clones} lists what each is used for. The evaluation clone fits the data as well as the training clone: on the 10,000 held-out \edit{sessions} of \cref{subsec:fit}, playing both sides, it closes a deal in 41.3 percent of them, against 42.1 percent in the data, at the same average discount (\cref{tab:macrofit}; \cref{app:fit-training} for the training clone). Every simulation in \cref{sec:performance} is against the evaluation clone, and the bounds on $c$ and $v$ used there are those of \cref{sec:reservation} computed from the evaluation clone; the results of \cref{sec:reservation} itself are from the training clone. No \edit{bargaining agent} in \cref{sec:performance} was built with the evaluation clone.}

\begin{table}[htbp]
  \centering
  \small
  \caption{\edit{The two imitation models}}
  \label{tab:clones}
  \begin{tabular}{p{0.34\linewidth}p{0.27\linewidth}p{0.27\linewidth}}
    \toprule
    \edit{Use} & \edit{Training clone} & \edit{Evaluation clone} \\
    \midrule
    \edit{Trained on} & \edit{982,891 sessions (\cref{app:data})} & \edit{954,724 other sessions} \\
    \edit{Opponent in RL training} & \edit{Yes} & \edit{No} \\
    \edit{Reply probabilities in the search of the RL agent} & \edit{Yes} & \edit{No} \\
    \edit{Reservation-price draws in \cref{sec:performance}} & \edit{No} & \edit{Yes} \\
    \edit{Counterparty in \cref{sec:performance}} & \edit{No} & \edit{Yes} \\
    \edit{Human benchmark in \cref{sec:performance}} & \edit{No} & \edit{Yes} \\
    \bottomrule
  \end{tabular}

  \medskip
  \begin{minipage}{0.9\linewidth}
    \footnotesize \edit{\textit{Notes:} Both are Qwen3-4B fine-tuned in the same way on uniform random samples of the platform's sessions. The frontier models, the rule-based strategies, and the distilled model use neither.}
  \end{minipage}
\end{table}

\paragraph{Training settings.}
Both clones are Qwen3-4B fine-tuned with LoRA, with the same settings: rank 64, scaling factor 128, and dropout 0.05 on every linear layer of the model; one pass over the training sessions; a cosine learning-rate schedule with a warmup over the first 3 percent of steps; a batch of 128 examples; inputs of up to 4,096 tokens; and the model's reasoning mode switched off. Each session yields one training example per turn for the side that takes it, with the history up to that turn as input and the turn as target, so both sides of the market are learned by one model. Before training, we set aside 10,000 sessions for testing and 2,000 for validation, disjoint by listing and stratified by product category, by whether the session contains a message, by its outcome, and by its number of rounds.

\paragraph{The training clone.}
The training clone is the imitation model of \cref{sec:imitation}. It is trained in two stages. The first is a pass over 482,163 sessions, the 494,163 of a first uniform sample less its test and validation sessions, at a peak learning rate of $10^{-4}$. The second continues the same adapter for one pass over a second, disjoint uniform sample of 488,728 sessions, at a peak learning rate of $5 \times 10^{-5}$. The 10,000 test sessions of the first sample are the held-out sample of \cref{subsec:fit}.

\paragraph{The evaluation clone.}
The evaluation clone of \cref{sec:performance} is trained from the base model in a single stage, at a peak learning rate of $10^{-4}$, on a third uniform sample of the platform's sessions that shares no session with the first two. From it we remove every session whose item appears in the benchmark sample of \cref{app:protocol} or among the listings used to build any \edit{bargaining agent}, 6,115 sessions, which leaves 954,724. After setting aside test and validation sessions, it is trained on 942,724 sessions, which yield 3,402,972 training examples.

\paragraph{Fit.}
On the held-out sample of \cref{subsec:fit}, which neither clone was trained on, the two clones fit the data equally well. Over its 36,069 turns, the average negative log-likelihood per token is 0.1098 for the training clone and 0.1097 for the evaluation clone, and the negative log-likelihood of the action alone differs by $-0.001$, with a 95 percent confidence interval from $-0.002$ to $0.000$. In simulation, both sample at temperature one.
\endgroup

\FloatBarrier
\section{Model Fit}
\label{app:fit}

This appendix reports the fit statistics that complement \cref{tab:macrofit,tab:msgfit}. All comparisons use the same samples: the 10,000 real \edit{sessions} in the held-out sample, and 40,000 simulated \edit{sessions} in which the \edit{evaluation} clone plays both sides, starting from the real listing and profiles of each held-out \edit{session}. \edit{\Cref{app:fit-training} reports the same statistics for the training clone.}

\subsection{Prices and Outcomes}

\Cref{tab:app-prices} compares the levels of opening offers and final prices, as shares of the list price. The clone reproduces the average opening offer and the average final price in \edit{sessions} that end in a deal, and the movement in price from the opening offer to the final price. It also reproduces the average opening offer in \edit{sessions} that fail. Messages are more common in \edit{sessions} that fail than in those that end in a deal, both in the data and in simulation.

\begin{table}[htbp]
  \centering
  \small
  \caption{Prices and outcomes}
  \label{tab:app-prices}
  \begin{tabular}{@{}lcc@{}}
    \toprule
    & \textbf{Real} & \textbf{Simulated} \\
    \midrule
    Discount from list price, given a deal (median) & 18.9\% & \edit{19.0\%} \\
    Buyer's opening offer, given a deal (share of list price) & 0.751 & \edit{0.750} \\
    Final price, given a deal (share of list price) & 0.789 & \edit{0.788} \\
    Final price minus opening offer, given a deal & $+$0.037 & \edit{$+$0.038} \\
    Buyer's opening offer, given no deal (share of list price) & 0.623 & \edit{0.619} \\
    Offers carrying a message: deal / no deal & 2.0\% / 3.2\% & \edit{1.9\% / 2.6\%} \\
    \edit{Sessions} with a message: deal / no deal & 2.9\% / 5.4\% & \edit{2.9\% / 4.3\%} \\
    \bottomrule
  \end{tabular}
\end{table}

\subsection{Concession Dynamics}

\Cref{tab:app-concessions} reports how much each side concedes at each round. The concession at a round is the share of the gap between the two standing offers that the responding party closes with its next offer, where an acceptance counts as closing the whole gap. In both the data and the simulations, \edit{sessions} that end in a deal show larger concessions than those that fail, and concessions follow the same pattern across rounds. The \edit{noticeable deviations are in \edit{sessions} that end in a deal, at the second round, where the clone concedes less than real traders, and at the third, where it concedes slightly more}.

\begin{table}[htbp]
  \centering
  \small
  \caption{Mean concession by round and outcome}
  \label{tab:app-concessions}
  \begin{tabular}{@{}lcccc@{}}
    \toprule
    & \multicolumn{2}{c}{\textbf{Deal}} & \multicolumn{2}{c@{}}{\textbf{No deal}} \\
    \cmidrule(lr){2-3}\cmidrule(l){4-5}
    \textbf{Round} & Real & Simulated & Real & Simulated \\
    \midrule
    1 & 0.46 & \edit{0.45} & 0.29 & \edit{0.29} \\
    2 & 0.34 & \edit{0.29} & 0.15 & \edit{0.16} \\
    3 & 0.35 & \edit{0.39} & 0.20 & \edit{0.20} \\
    \bottomrule
  \end{tabular}
\end{table}

\subsection{Messages and Labels}

\Cref{tab:app-labels} summarizes the distribution of message labels. The clone labels about the same share of its messages as real traders do, uses about as many labels per message, and spreads its use across labels as evenly as real traders, as measured by entropy. It also reproduces the tendency to wrap a substantive move, such as stating a limit, in a softening phrase. \Cref{tab:app-labelfreq} compares the frequencies of the most common labels, \edit{those that appear at least 20 times among the real labeled messages; rarer labels are measured too imprecisely in the held-out sample to compare}. Most differ between real and simulated \edit{sessions} by less than five percentage points, which is within the sampling noise given that the held-out sample contains 166 labeled buyer messages and 240 labeled seller messages. The exceptions are \edit{two seller labels: simulated sellers state a firm limit and invoke a compromise less often than real sellers (17.8 against 25.0 percent and 15.9 against 23.8 percent of labeled messages). Both gaps are mostly sampling noise in the 240 labeled seller messages of the held-out sample: in the 22,106 of the training sample (\cref{tab:moves}), the two shares are 20.9 and 15.6 percent}.

\begin{table}[htbp]
  \centering
  \small
  \caption{Distribution of message labels}
  \label{tab:app-labels}
  \begin{tabular}{@{}lcccc@{}}
    \toprule
    & \multicolumn{2}{c}{\textbf{Buyer}} & \multicolumn{2}{c@{}}{\textbf{Seller}} \\
    \cmidrule(lr){2-3}\cmidrule(l){4-5}
    & Real & Simulated & Real & Simulated \\
    \midrule
    Messages with at least one label & 82.2\% & \edit{83.7\%} & 97.2\% & \edit{97.3\%} \\
    Labels per message (mean) & 1.46 & \edit{1.50} & 2.29 & \edit{2.15} \\
    Entropy of label distribution (bits) & 4.04 & \edit{4.13} & 4.09 & \edit{4.18} \\
    Substantive moves wrapped in a softening label & \edit{34\%} & \edit{32\%} & \edit{50\%} & \edit{49\%} \\
    Total variation distance, real vs.\ simulated & \multicolumn{2}{c}{\edit{12\%}} & \multicolumn{2}{c@{}}{\edit{9\%}} \\
    \bottomrule
  \end{tabular}

  \medskip
  \begin{minipage}{0.88\linewidth}
    \footnotesize \textit{Notes:} \edit{A softening label is one of the soften-delivery labels (gratitude, hope, apology); a substantive move is a message with any other label, and the row reports the share of such messages that also carry a softening label. The total variation distance compares the shares of label occurrences and} sums many small differences across labels; most common labels differ by less than five percentage points (\cref{tab:app-labelfreq}).
  \end{minipage}
\end{table}

\begin{table}[htbp]
  \centering
  \small
  \caption{Frequencies of common message labels}
  \label{tab:app-labelfreq}
  \begin{tabular}{@{}lcc@{\hspace{2em}}lcc@{}}
    \toprule
    \multicolumn{3}{@{}c}{\textbf{Buyers}} & \multicolumn{3}{c@{}}{\textbf{Sellers}} \\
    \cmidrule(r{1em}){1-3}\cmidrule(l){4-6}
    Label & Real & Sim. & Label & Real & Sim. \\
    \midrule
    Cost limit (buyer) & 19.3 & \edit{17.6} & Gratitude (opening) & 27.1 & \edit{24.9} \\
    Personal story & 19.3 & \edit{16.4} & Cost limit (soft) & 25.4 & \edit{26.2} \\
    Gratitude (closing) & 17.5 & \edit{15.4} & Cost limit (firm) & 25.0 & \edit{17.8} \\
    Signal readiness & 12.7 & \edit{12.2} & Invoke compromise & 23.8 & \edit{15.9} \\
    Hope & 12.0 & \edit{13.3} & Gratitude (closing) & 19.6 & \edit{19.2} \\
    & & & Shipping terms & 13.8 & \edit{13.4} \\
    & & & Hope & 12.5 & \edit{12.5} \\
    & & & Signal readiness & 12.1 & \edit{9.4} \\
    & & & Item value & 10.8 & \edit{10.1} \\
    & & & Cost rationale & 9.6 & \edit{12.2} \\
    & & & Market data & 9.6 & \edit{12.2} \\
    & & & Apology & 8.8 & \edit{8.6} \\
    \bottomrule
  \end{tabular}

  \medskip
  \begin{minipage}{0.9\linewidth}
    \footnotesize \textit{Notes:} Percent of labeled message turns carrying each label, for labels that appear \edit{at least 20 times among the real labeled messages (12 percent of buyer and 8 percent of seller messages, given 166 and 240 of them); a share based on fewer occurrences has a standard error of more than a fifth of itself.}
  \end{minipage}
\end{table}

We also ask how the other side responds to a message. After a labeled message, we measure the share of the gap between the two standing offers that the other side closes with its next offer. On average across all labeled messages, this share is 0.70 in the data and \edit{0.76} in simulation. Label by label, the match is looser: across the \edit{6 labels with at least 20 real observations}, the real and simulated responses differ by \edit{0.11} on average. The largest discrepancy is for \edit{a seller's soft statement of its limit: in the data, the other side responds by closing 61 percent of the gap on average, against 77 percent in simulation}. These label-level comparisons rest on few real observations, between \edit{22} and 40 per label, \edit{and none of the differences is statistically significant}.

\subsection{Response Fit}
\label{app:fit-response}
\begingroup\color{red}
The simulations of \cref{subsec:fit} test whole \edit{sessions}. We also test single moves: when a trader faces a given situation, does the clone answer as the trader did? For every turn of the held-out \edit{sessions}, we show the clone the exact \edit{bargaining} the trader faced up to that turn and read off the probability it assigns to each reply: accept, counter, decline, or walk away. These are the probabilities with which the clone plays. We then group turns by situation and compare the share of real traders who chose each reply with the clone's average probability of that reply. \Cref{tab:responsefit} shows the two most common situations: a seller answering the buyer's opening offer, and a buyer answering the seller's first counteroffer.

\begin{table}[htbp]
  \centering
  \small\color{red}
  \caption{Response fit: how traders answer, real and simulated}
  \label{tab:responsefit}
  \begin{tabular}{@{}lccccc@{}}
    \toprule
    & & \textbf{Accept} & \textbf{Counter} & \textbf{Decline} & \textbf{Walk away} \\
    \textbf{Situation} & \textbf{Turns} & \multicolumn{4}{c@{}}{real / simulated, \%} \\
    \midrule
    \multicolumn{6}{@{}l}{\emph{Seller answers the buyer's opening offer, by the offer's share of the list price}} \\
    \quad Below 50\% & 1,558 & 6 / 5 & 20 / 21 & 65 / 65 & 8 / 8 \\
    \quad 50--70\% & 3,611 & 21 / 20 & 30 / 28 & 38 / 39 & 10 / 11 \\
    \quad 70--85\% & 3,691 & 44 / 43 & 20 / 19 & 23 / 24 & 11 / 12 \\
    \quad 85\% or more & 1,704 & 58 / 58 & 12 / 11 & 14 / 14 & 14 / 15 \\
    \multicolumn{6}{@{}l}{\emph{Buyer answers the seller's first counteroffer, by the size of the seller's concession}} \\
    \quad Large & 1,020 & 34 / 33 & 23 / 22 & 10 / 9 & 33 / 36 \\
    \quad Medium & 995 & 16 / 16 & 30 / 30 & 11 / 13 & 44 / 41 \\
    \quad Small & 537 & 8 / 7 & 27 / 29 & 19 / 17 & 46 / 47 \\
    \bottomrule
  \end{tabular}

  \medskip
  \begin{minipage}{0.92\linewidth}
    \footnotesize \textit{Notes:} Real: the share of real traders in the held-out \edit{sessions} who chose each reply. Simulated: the evaluation clone's average probability of that reply, given the \edit{exact bargaining up to} that turn. A seller's concession is the share of the gap between the list price and the buyer's offer that its counteroffer gives up: small, below a quarter; medium, a quarter to a half; large, more than a half. The remaining one to two percent of replies are silences.
  \end{minipage}
\end{table}

In every cell, the real and simulated shares are within three percentage points of each other, close to what sampling noise alone would produce with this many turns. The clone also tells apart traders within a situation: when it says a reply has a given chance, real traders choose it about that often, across the whole range of probabilities, for buyers and sellers (\cref{fig:responsecalibration}), and it predicts the reply better than a baseline that knows the exact mix of real replies in each situation (log loss 1.16 against 1.32 after a seller's counteroffer). The rest of this subsection gives the details and reports these comparisons for every situation.

\begin{figure}[htb]
  \centering
  \includegraphics[width=0.92\linewidth]{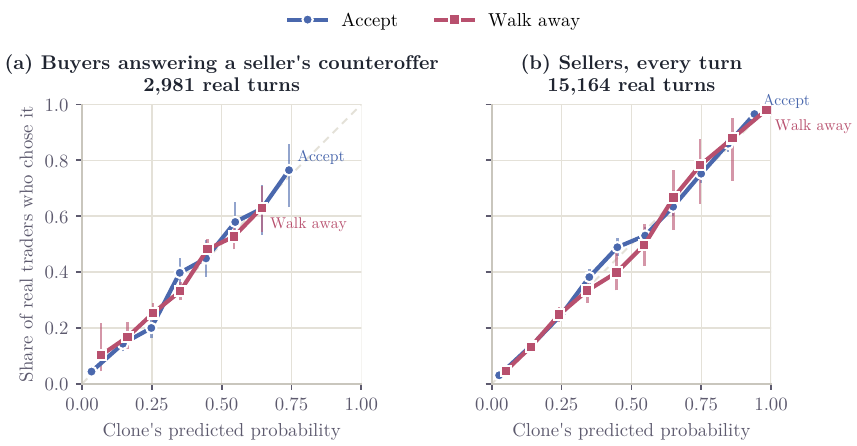}
  \caption{\textcolor{red}{Response fit: the clone's probabilities are calibrated}}
  \label{fig:responsecalibration}

  \medskip
  \begin{minipage}{0.92\linewidth}
    \footnotesize\color{red} \textit{Notes:} Each point groups the held-out turns by the probability the evaluation clone assigns to a reply (bins of 0.1), and plots the bin's average probability against the share of real traders who chose that reply, with 95 percent intervals. Points on the dashed diagonal are perfectly calibrated. Panel (a): buyers answering a seller's counteroffer (2,981 turns). Panel (b): sellers on every turn (15,164 turns). Bins with fewer than 30 turns are omitted.
  \end{minipage}
\end{figure}

We obtain the clone's probabilities exactly. Every reply of the clone begins with the same characters, up to the name of the action, so a single pass of the model over the \edit{real bargaining up to} a turn gives the probability of each action; it puts 0.04 percent of its probability outside the five replies (accept, counter, decline, walk away, and silence). The real turns are those of the 10,000 held-out \edit{sessions} and of 2,000 further held-out \edit{sessions}, less those whose listing appears in either clone's training data: 23,395 buyer turns and 15,164 seller turns.

We measure the gap between the real and the simulated mix of replies in a situation by the total variation distance, half the sum of the absolute differences between the shares, and compare it with the distance that a clone whose probabilities were exactly right would still show, because the real replies are a finite sample. We obtain this noise floor by drawing the ``real'' replies from the clone's own probabilities.

\paragraph{Buyers.} After a seller declines, the distance is 0.002 (noise floor 0.005); after a seller counteroffers, 0.006 (floor 0.012); after a counteroffer that carries a message, 0.027 (floor 0.038); and after the seller's second counteroffer, 0.039 (floor 0.036). Two situations are deterministic in the data, and the clone gets them right: a buyer's first move is always an offer, and after a seller accepts, the buyer always closes. Within categories, price ranges, levels of buyer experience, and listing ages, the distances are close to their floors, with one exception: the answer to a first counteroffer on listings between 8 and 60 days old (0.07 to 0.09, against floors of about 0.034), where the clone's buyers walk away more often; the training clone shows the same gap on these held-out \edit{sessions} and not in its training sample, which suggests a sampling fluctuation.

\paragraph{Sellers.} Over all seller turns, the distance is 0.012. It is at most 0.033 in every cell defined by the seller's turn and the buyer's offer as a share of the list price, except when a buyer has offered 85 percent of the list price or more at the seller's third move or later; there the clone declines 45 percent of the time, against 38 percent in the data (distance 0.071, with a standard error of the real shares of 0.025).

\paragraph{Prices.} On the 14,126 turns where the real buyer made an offer, we draw 16 offers from the clone given the same \edit{session}. The buyer's opening offer has quartiles of 56, 70, and 81 percent of the list price in the data and in simulation. In answer to a seller's counteroffer, the buyer closes a share of the gap between the two offers whose quartiles are 0.20, 0.36, and 0.50 in both. The clone also knows which buyers offer more: the correlation between the real price and the median of the clone's draws is 0.35, the same as between one of the clone's own draws and the median of the others.
\endgroup

\subsection{Outcomes by Trader and Listing Characteristics}

\begingroup\color{red}
A clone could match the market's averages while getting wrong how outcomes vary with the traders involved. We first document this variation in the data. \Cref{tab:app-profile} reports a logistic regression of the deal indicator on the traders' profiles and the listing, estimated on the 9,679 held-out \edit{sessions} with complete profile data. Expensive listings are much less likely to end in a deal. Buyers with older accounts, buyers who spend more, and sellers with more feedback close more often, with diminishing returns in spending and in feedback, and business sellers close more often. Profiles matter for whether a deal happens but not for its price: a regression of the discount on the same variables explains 6.4 percent of its variance.

\begin{table}[htbp]
  \centering
  \small\color{red}
  \caption{Determinants of a deal: data and evaluation clone}
  \label{tab:app-profile}
  \begin{tabular}{@{}llcc@{}}
    \toprule
    & & \multicolumn{2}{c@{}}{\textbf{Odds ratio}} \\
    \cmidrule(l){3-4}
    \textbf{Variable} & \textbf{Side} & \textbf{Data} & \textbf{Evaluation clone} \\
    \midrule
    Buyer account age & Buyer & 1.11 [1.06, 1.16] & 1.12 \\
    Buyer spending (linear) & Buyer & 1.15 [1.10, 1.21] & 1.14 \\
    Buyer spending (quadratic) & Buyer & 0.98 [0.95, 1.00] & 0.99 \\
    Seller feedback (linear) & Seller & 1.23 [1.18, 1.29] & 1.19 \\
    Seller feedback (quadratic) & Seller & 0.87 [0.84, 0.90] & 0.90 \\
    Business seller & Seller & 1.19 [1.05, 1.34] & 1.01 \\
    Log list price & Listing & 0.61 [0.58, 0.64] & 0.57 \\
    \bottomrule
  \end{tabular}

  \medskip
  \begin{minipage}{0.88\linewidth}
    \footnotesize \textit{Notes:} Logistic regressions. Data: the 9,679 held-out \edit{sessions} with complete profile data, with 95 percent confidence intervals. Evaluation clone: its simulated \edit{sessions} on the same held-out \edit{sessions}. Odds ratios per standard deviation for the continuous variables (account age in years; the logarithms of the buyer's spending in the past twelve months, of the seller's total feedback, and of the list price), standardized on the data, and per unit for the indicator. Controls include the six largest categories.
  \end{minipage}
\end{table}

We then compare the simulations with the data on the same 9,679 \edit{sessions}, in four steps of increasing stringency. First, the overall deal rate is 42.7 percent in the data and 42.0 percent in simulation. Second, when we split the \edit{sessions} into a three-by-three grid of terciles of buyer account age and of seller size (transactions in the past twelve months), the simulated deal rate in every cell lies within the range that we would expect from comparing two independent samples of real \edit{sessions}. The mean absolute difference across cells is 0.9 percentage points. Third, when we estimate the logistic regression of \cref{tab:app-profile} on the simulated \edit{sessions}, every coefficient has the same sign as in the data, and the nonlinear patterns in buyer spending and seller feedback are preserved. Four of the seven odds ratios lie within the confidence interval of the data, and two more just outside it. The clone's one clear departure is for business sellers, whose advantage it understates (an odds ratio of 1.01 against 1.19, with an interval from 1.05 to 1.34). Fourth, a permutation test of the difference between real and simulated deal rates across the nine cells of the grid does not reject the hypothesis that the two come from the same distribution ($p = 0.57$).

\Cref{tab:app-segments} reports the deal rate by the seller's feedback count and by the list price, the two splits of \cref{subsec:fit}. The clone reproduces both gradients.

\begin{table}[htbp]
  \centering
  \small\color{red}
  \caption{Deal rate by seller experience and list price}
  \label{tab:app-segments}
  \begin{tabular}{@{}lcc@{}}
    \toprule
    & \textbf{Real} & \textbf{Evaluation clone} \\
    \midrule
    \multicolumn{3}{@{}l}{\emph{Seller's feedback count, by quarter}} \\
    \quad Lowest ($\le 86$) & 31.3\% & 31.7\% \\
    \quad Second (87--539) & 42.6\% & 42.2\% \\
    \quad Third (540--2,963) & 47.8\% & 46.9\% \\
    \quad Highest ($> 2{,}963$) & 48.5\% & 46.5\% \\
    \multicolumn{3}{@{}l}{\emph{List price, by fifth}} \\
    \quad Lowest ($\le \$18$) & 55.3\% & 55.5\% \\
    \quad Second (\$18--\$34) & 53.1\% & 53.5\% \\
    \quad Third (\$34--\$69) & 44.1\% & 42.9\% \\
    \quad Fourth (\$69--\$175) & 34.8\% & 33.5\% \\
    \quad Highest ($> \$175$) & 23.0\% & 21.1\% \\
    \bottomrule
  \end{tabular}

  \medskip
  \begin{minipage}{0.80\linewidth}
    \footnotesize \textit{Notes:} Real: the 10,000 held-out \edit{sessions}; evaluation clone: its 39,997 simulations on them. Cutoffs are quantiles of the held-out sample.
  \end{minipage}
\end{table}
\endgroup

\subsection{Fit of the Training Clone}
\label{app:fit-training}

\begingroup\color{red}
\Cref{subsec:fit} reports the fit of the evaluation clone. This subsection reports the same statistics for the training clone, the model against which every \edit{bargaining agent} in \cref{sec:performance} was built. It is compared with the same 10,000 held-out \edit{sessions}, which neither clone saw in training, simulated in the same way.

\Cref{tab:app-fit-training} shows that the training clone matches the data as closely as the evaluation clone does.

\begin{table}[htbp]
  \centering
  \small\color{red}
  \caption{Fit of the training clone}
  \label{tab:app-fit-training}
  \begin{tabular}{@{}lcc@{}}
    \toprule
    & \textbf{Real} & \textbf{Training clone} \\
    \midrule
    \multicolumn{3}{@{}l}{\emph{Outcomes}} \\
    \quad Deal rate & 42.1\% & 41.7\% \\
    \quad Discount from list price, given a deal: mean (standard deviation) & 21.1\% (12.4\%) & 21.2\% (12.7\%) \\
    \quad Discount from list price, given a deal: median & 18.9\% & 18.8\% \\
    \quad Length, given a deal / no deal (mean rounds) & 2.7 / 2.6 & 2.6 / 2.6 \\
    \quad Correlation of opening offer and final price, given a deal & 0.84 & 0.84 \\
    \multicolumn{3}{@{}l}{\emph{Prices (share of the list price)}} \\
    \quad Buyer's opening offer, given a deal & 0.751 & 0.751 \\
    \quad Final price, given a deal & 0.789 & 0.788 \\
    \quad Buyer's opening offer, given no deal & 0.623 & 0.621 \\
    \multicolumn{3}{@{}l}{\emph{Concession by round, given a deal / no deal}} \\
    \quad Round 1 & 0.46 / 0.29 & 0.45 / 0.30 \\
    \quad Round 2 & 0.34 / 0.15 & 0.27 / 0.17 \\
    \quad Round 3 & 0.35 / 0.20 & 0.36 / 0.19 \\
    \multicolumn{3}{@{}l}{\emph{Messages}} \\
    \quad Offers carrying a message & 2.7\% & 2.5\% \\
    \quad Offers carrying a message, deal / no deal & 2.0\% / 3.2\% & 1.8\% / 2.8\% \\
    \quad \edit{Sessions} with a message, deal / no deal & 2.9\% / 5.4\% & 2.7\% / 4.7\% \\
    \quad Offers without a message, once messaging has started & 91.8\% & 90.4\% \\
    \quad Messages with at least one label, buyer / seller & 82.2\% / 97.2\% & 84.4\% / 97.1\% \\
    \quad Labels per message, buyer / seller & 1.46 / 2.29 & 1.44 / 2.13 \\
    \quad Entropy of the label distribution, buyer / seller (bits) & 4.04 / 4.09 & 4.14 / 4.11 \\
    \quad Substantive moves wrapped in a softening label, buyer / seller & 34\% / 50\% & 30\% / 46\% \\
    \quad Total variation distance from the real label mix, buyer / seller & & 13\% / 10\% \\
    \quad Share of the gap the other side closes after a labeled message & 0.70 & 0.73 \\
    \multicolumn{3}{@{}l}{\emph{Timing}} \\
    \quad Change in the deal rate per standard deviation of the seller's response time & $+$0.024 & $+$0.034 \\
    \quad \edit{Reply time, median: buyer / seller (minutes)} & \edit{4 / 8} & \edit{5 / 8} \\
    \quad \edit{Replies within an hour: buyer / seller} & \edit{68\% / 69\%} & \edit{65\% / 68\%} \\
    \quad \edit{Buyer replies taking more than a day} & \edit{6.7\%} & \edit{7.7\%} \\
    \quad \edit{Time from opening offer to deal, median (minutes)} & \edit{56} & \edit{64} \\
    \bottomrule
  \end{tabular}

  \medskip
  \begin{minipage}{0.92\linewidth}
    \footnotesize \textit{Notes:} Real: the 10,000 held-out \edit{sessions} of \cref{subsec:fit}. Training clone: 39,998 simulated \edit{sessions}, four per held-out \edit{session}. The concession at a round is the share of the gap between the two standing offers that the responding party closes with its next offer. A softening label is one of the soften-delivery labels (gratitude, hope, apology); a substantive move is any other label. The total variation distance compares the shares of label occurrences. The change in the deal rate is the average marginal effect in a logit of the deal on the seller's mean response time.
  \end{minipage}
\end{table}

The patterns in which the training clone departs from the data are the same as for the evaluation clone. Its sellers concede less at the second round of \edit{sessions} that end in a deal (0.27 against 0.34), and among the most common labels its sellers state a firm limit and invoke a compromise less often, and cite market data more often, than the real sellers of the held-out sample; measured against the much larger training sample (\cref{tab:moves}), these gaps largely disappear. After a labeled message, the other side closes 0.73 of the gap in simulation and 0.70 in the data.

\paragraph{Response fit.}
\edit{On the same held-out turns as in \cref{app:fit-response}, the training clone's answers fit as closely as the evaluation clone's. As a buyer, its distance from the real mix of replies is 0.004 after a seller declines (noise floor 0.005), 0.006 after a counteroffer (0.012), and 0.024 to 0.036 after a first counteroffer, by its size (0.019 to 0.027). As a seller, it is 0.008 over all turns and 0.011 to 0.024 in answer to the buyer's opening offer.}

\paragraph{Outcomes by trader and listing characteristics.}
\Cref{tab:app-profile-training} repeats the regression of \cref{tab:app-profile} on the training clone's simulated \edit{sessions}. The simulations reproduce the regression: every coefficient has the same sign, and six of the seven odds ratios lie within the confidence interval of the data, the seventh, the curvature in seller feedback, just outside it. The training clone does not share the evaluation clone's understatement of the advantage of business sellers (1.10 against 1.19).

\begin{table}[htbp]
  \centering
  \small\color{red}
  \caption{Determinants of a deal: data and training clone}
  \label{tab:app-profile-training}
  \begin{tabular}{@{}llcc@{}}
    \toprule
    & & \multicolumn{2}{c@{}}{\textbf{Odds ratio}} \\
    \cmidrule(l){3-4}
    \textbf{Variable} & \textbf{Side} & \textbf{Data} & \textbf{Training clone} \\
    \midrule
    Buyer account age & Buyer & 1.11 [1.06, 1.16] & 1.11 \\
    Buyer spending (linear) & Buyer & 1.15 [1.10, 1.21] & 1.12 \\
    Buyer spending (quadratic) & Buyer & 0.98 [0.95, 1.00] & 0.97 \\
    Seller feedback (linear) & Seller & 1.23 [1.18, 1.29] & 1.20 \\
    Seller feedback (quadratic) & Seller & 0.87 [0.84, 0.90] & 0.92 \\
    Business seller & Seller & 1.19 [1.05, 1.34] & 1.10 \\
    Log list price & Listing & 0.61 [0.58, 0.64] & 0.59 \\
    \bottomrule
  \end{tabular}

  \medskip
  \begin{minipage}{0.88\linewidth}
    \footnotesize \textit{Notes:} Logistic regressions. Data: the 9,679 held-out \edit{sessions} of \cref{tab:app-profile}, with 95 percent confidence intervals. Training clone: its simulated \edit{sessions} on the held-out sample. Odds ratios per standard deviation for the continuous variables (account age in years; the logarithms of the buyer's spending in the past twelve months, of the seller's total feedback, and of the list price), standardized on the data, and per unit for the indicator. Controls include the six largest categories.
  \end{minipage}
\end{table}

On the 9,679 held-out \edit{sessions} with complete profile data, the deal rate is 42.7 percent in the data and 42.4 percent in simulation. When we split them into a three-by-three grid of terciles of buyer account age and of seller size (transactions in the past twelve months), the simulated deal rate in every cell lies within the range we would expect from comparing two independent samples of real \edit{sessions}, and the mean absolute difference across cells is 1.0 percentage point. A permutation test of the difference between real and simulated deal rates across the nine cells does not reject the hypothesis that the two come from the same distribution ($p = 0.64$).
\endgroup

\FloatBarrier
\section{Inference of Reservation Prices: Details}
\label{app:inference}

This appendix gives the probe design and the formal definitions behind the bounds of \cref{sec:reservation}, and the derivations and estimation details for the results of \cref{subsec:efficiency,subsec:division}. Throughout, fix one \edit{session}, with $p_0$, $b_1$, $s_1$, and $s_2$ as in \cref{sec:reservation}. Every quantity is conditional on the state at which the probe is placed, which we suppress from the notation.

\subsection{Probes}
\label{app:inference-probes}

Write $s \oplus g$ for the state that consists of $s$ followed by a counteroffer $g$ from the other side, here the seller. A \emph{probe} inserts a seller counteroffer at $g \in (b_1, p_0]$ into the \edit{session} at $s_2$ and reads the distribution of the buyer's response from the imitation model, $\hat{\bar\sigma}_b(\,\cdot \mid s_2 \oplus g)$. By \cref{as:rp}(i) and \cref{as:terminal}, an acceptance certifies $v \ge g$, a counteroffer at $b'$ certifies $v \ge b'$, and a terminal refusal certifies $v \le g$; a decline that the seller would follow with a new offer, a silence, or a message without an offer reveals nothing. Inserting the offer is legitimate under \cref{as:ci}: the offer is the seller's move, so it does not change the distribution of $v$ among the buyers at $s_2$, and the responses to offers at different prices sample the same population. We place the probes on a grid $G$ of twenty equally spaced prices, $b_1 + j\Delta$ for $j = 1, \dots, 20$ with $\Delta = (p_0 - b_1)/20$.

The responses are read from the imitation model exactly rather than sampled. A language model gives, at each state, the probability of each next token, and the first token of a turn names the action. The probability of an acceptance, a counteroffer, a decline, or a termination at $s_2 \oplus g$ is therefore read from one forward pass, under the same sampling distribution that generates the simulated \edit{sessions} of \cref{sec:imitation}. Two components of a response are not determined by the first token and are read from draws: the price of a counteroffer, and whether a decline is terminal. For the latter, we draw complete decline turns, append each to the history, and read exactly the probability that the seller then terminates; the terminal probability of a decline is the average over the draws.\footnote{One hundred continuations for the price of a counteroffer and $J = 10$ decline turns. The inserted counteroffer is given a response time of 56.5 minutes, the median for seller counteroffers in the data.}

\subsection{Bounds on the Distributions}
\label{app:inference-bounds}

For any probed price $g \in G$ and any threshold $t$, let $a_b(g, t)$ be the probability that the response at $g$ certifies $v \ge t$. By \cref{as:rp}(i), this is the probability of an acceptance, if $g \ge t$, plus the probability of a counteroffer at or above $t$. Let $e_b(g)$ be the probability that the response at $g$ certifies $v \le g$. By \cref{as:terminal}, this is the probability of a terminal refusal at $g$: the probability of a termination by the buyer, plus the probability of a decline times the probability that the seller then terminates. Each response that certifies $v \ge t$ comes from a buyer with $v \ge t$, and each terminal refusal at a probed price $g \le t$ from a buyer with $v \le t$. By \cref{as:ci} the responses at different probed prices can be pooled, so $\max_{g \in G} a_b(g, t)$ and $\max_{g \in G:\, g \le t} e_b(g)$ are lower bounds on $\Pr(v \ge t \mid s_2)$ and $\Pr(v \le t \mid s_2)$ respectively, and
\[
  \underline F_b(t) = \max_{g \in G:\, g \le t} e_b(g)
  \quad\text{and}\quad
  \overline F_b(t) = 1 - \max_{g \in G} a_b(g, t)
\]
bound the distribution of $v$ at $s_2$, at every grid point, as in \cref{eq:cdf-bounds}. The maximum uses every probe that is informative about $t$ and makes the bounds monotone in $t$. These are the bounds under the representative strategy $\bar\sigma_b$. Their estimates $\hat{\underline F}_b$ and $\hat{\overline F}_b$ replace $a_b$ and $e_b$ by the probabilities read from the imitation model $\hat{\bar\sigma}_b$, as in \cref{app:inference-probes}. The lower bound on the distribution rests on terminal refusals; the upper bound on acceptances and counteroffers. The two can cross only through a failure of the assumptions, or through sampling error in the two drawn components, so the frequency of crossings is a check on the assumptions, as in \citet{freyberger2025bargaining}.

The seller's bounds are obtained by probing $\hat{\bar\sigma}_s$ at $s_1$ with a buyer opening offer $h$ on a grid $H$ of twenty prices from 20 to 96 percent of the list price, $(0.20 + 0.04k)\,p_0$ for $k = 0, \dots, 19$. By \cref{as:rp}(ii), an acceptance means $c \le h$ and a counteroffer at $s'$ means $c \le s'$; by \cref{as:terminal}, a terminal refusal means $c \ge h$. With $a_s(h, t)$ the probability that the response at $h \in H$ certifies $c \le t$, $e_s(h)$ the probability of a terminal refusal at $h$, $F_s(t \mid s_1) = \Pr(c \le t \mid s_1)$, $\underline F_s(t) = \max_{h \in H} a_s(h, t)$ and $\overline F_s(t) = 1 - \max_{h \in H:\, h \ge t} e_s(h)$,
\begin{equation}
  \underline F_s(t) \;\le\; F_s(t \mid s_1) \;\le\; \overline F_s(t).
  \label{eq:cdf-bounds-seller}
\end{equation}
Their estimates $\hat{\underline F}_s$ and $\hat{\overline F}_s$ are read from the imitation model in the same way.
Under \cref{as:ci}, the distribution of $c$ is the same at $s_1$ and $s_2$, because the opening offer is the buyer's move.

\paragraph{From marginals to the objects of interest.}
The questions of \cref{subsec:efficiency,subsec:division} concern $v$ and $c$ together, and at states other than the opening: whether a failed \edit{session} could have ended in a deal is the question whether $v$ exceeded $c$, and how a deal's surplus was divided is the question where its price fell between $c$ and $v$. Two features of the construction make this possible. First, a probe can be placed at any public state at which the other side moves, since it replaces that side's move. For efficiency we probe at the opening, as above. For the division of surplus we probe at the state at which a deal closed, replacing the closing offer or the acceptance with an offer that is worse for the probed side, which bounds the surplus each side obtained from that deal; bounds on expected gains follow by integrating the bounds on the distributions over the support in \cref{as:support}. Second, by \cref{as:ci}, $v$ and $c$ are independent given the state, so bounds on the two marginal distributions bound the joint, and in particular the probability that $v$ exceeds $c$. The derivations specific to each object, and the selection correction needed when probing the side that accepted, are given below.

\subsection{Efficiency}
\label{app:inference-efficiency}

\paragraph{Upper bound on $\Pi$.}
Under \cref{as:ci}, $\Pr(v < c \mid s_2)$ is a functional of the two marginal distributions that rises when $F_b$ rises and when $c$ shifts up. Replacing $F_b$ by its lower bound $\underline F_b$ in \cref{eq:cdf-bounds} and $\Pr(c \ge t)$ by its lower bound $1 - \overline F_s$ from \cref{eq:cdf-bounds-seller} therefore bounds it from below. On the grid $t_k = b_1 + k\,(p_0 - b_1)/20$, $k = 1, \dots, 19$, with the buyer probed at $s_2$ and the seller at $s_1$ on the same grid and $\underline F_b(t_0) = 0$,
\begin{equation}
  \begin{aligned}
  \Pr(v < c \mid s_2) &\;\ge\; \sum_{k=2}^{19} \bigl[\underline F_b(t_{k-1}) - \underline F_b(t_{k-2})\bigr]\, \bigl[1 - \overline F_s(t_k)\bigr],\\
  \bar\Pi(s_2) &\;:=\; 1 - \sum_{k=2}^{19} \bigl[\underline F_b(t_{k-1}) - \underline F_b(t_{k-2})\bigr]\, \bigl[1 - \overline F_s(t_k)\bigr].
  \end{aligned}
  \label{eq:pi-upper}
\end{equation}
The offset of one grid step between the two hulls keeps $v < c$ strict. \Cref{eq:eff-bounds} in the text combines the two bounds on $\Pi$.

\paragraph{Estimation.}
For each \edit{session} we draw $K = 50$ continuations from $s_2$ with the imitation model in both seats, every turn sampled, until one side accepts or terminates. The share that end in a deal estimates $\delta(s_2)$. At the end of each failed continuation we append the buyer's repeat of $b^\ast$ and read the seller's acceptance probability exactly, as in \cref{app:inference-probes}; the terminal-refusal probabilities at the nineteen grid points are read in the same way.

\paragraph{\edit{Comparison with \citet{freyberger2025bargaining}.}}
\edit{Their preferred lower bound on impasse is 37 percent for the median product. To estimate a distribution from the data alone they pool \edit{sessions} of the same product, defined as a barcode and a condition: they keep products with at least 200 \edit{sessions}, drop the 54 percent of \edit{sessions} that overlap in time with another \edit{session} by the same trader, and are left with 12,012 \edit{sessions} over 36 products, almost all used goods. Our electronics sample is every listing in a category, and nearly a third of its listings are new (\cref{app:electronics}). The assumptions also differ: their lower bound rests on monotonicity restrictions across pairs of \edit{sessions}, ours on the counterfactual probe of \cref{eq:pi-lower}, which the imitation model makes possible and the data alone do not.}

\subsection{Division of Surplus}
\label{app:inference-division}

\paragraph{\edit{The seller's share.}}
\edit{We use a ratio of expected gains rather than the average of per-deal shares $(p - c)/(v - c)$, because the latter is undefined when $v = c$ and gives a deal with a trivial surplus the same weight as one with a large surplus. Bounds on the two gains bound the share, $\underline{W}_s/(\underline{W}_s + \bar W_b) \le \lambda_s \le \bar W_s/(\bar W_s + \underline{W}_b)$.}

\paragraph{Bounds on the gains.}
Each gain is the integral of a tail probability over the range of prices the deal left to that side, $\mathbb{E}[v - p \mid \text{deal}] = \int_p^{p_0} \Pr(v > t \mid \text{deal})\,dt$ and $\mathbb{E}[p - c \mid \text{deal}] = \int_0^p \Pr(c < t \mid \text{deal})\,dt$, with the limits from \cref{as:support}. We bound these probabilities by probing at the state where the deal closed. Let $s^+$ be the state after the offer of $p$ and before its acceptance. The buyer is probed with seller offers $t \in (p, p_0]$ and the seller with buyer offers $t \in [0, p)$, each probe placed in the position of the other side's move, as \cref{as:ci} requires: in place of the acceptance if the other side accepted, and in place of the offer $p$ if she made it. The bounds of \cref{app:inference-bounds}, computed at $s^+$ in place of $s_2$, then bound the tails: for $t > p$, $\Pr(v \ge t \mid s^+) \ge 1 - \overline F_b(t)$ and $\Pr(v \le t \mid s^+) \ge \underline F_b(t)$, and symmetrically for the seller below $p$. One correction is needed. A deal also conditions on the accepter's decision to accept $p$, which depends on her own value, so the accepters are a selected sample. Let $\alpha$ be the probability that the accepter accepts $p$ at $s^+$. If the buyer accepted, her lower bound on $\Pr(v \ge t \mid \text{deal})$ becomes $[\alpha - \overline F_b(t)]^+/\alpha$ and her upper bound $\min\{1, (1 - \underline F_b(t))/\alpha\}$, and symmetrically for the seller; the proposer's bounds are unchanged, because her value is independent of the acceptance under \cref{as:ci}. The accepter's lower bound is weak, and \cref{as:mono} tightens it.

Under \cref{as:mono}, a trader who would accept $t$ would also have accepted $p$, so of the accepters of $p$ at least a fraction $(1 - \overline F_b(t))/\alpha$ would have accepted $t$, and the accepter's lower bound becomes $\min\{1, (1 - \overline F_b(t))/\alpha\}$, and symmetrically for the seller. Integrating the lower and upper step functions over the probe grid gives bounds on each side's gain at the closing state, and their expectation over the deals reached from $s_2$ gives $\underline{W}_i$ and $\bar W_i$.

\paragraph{Estimation.}
We reuse the fifty continuations of each \edit{session} from \cref{subsec:efficiency}, draw up to ten of the deals among them, and probe each at its closing state with nine prices per side. The acceptance and terminal-refusal probabilities and $\alpha$ are read exactly from the imitation model, as in \cref{app:inference-probes}. Gains are measured as a share of the list price.

\edit{\Cref{tab:division} reports the numbers behind \cref{fig:division}, with the two gains that form the lower end of the seller's share.}
\begin{table}[htbp]
  \centering
  \small
  \caption{Division of surplus}
  \label{tab:division}
  \begin{tabular}{lrcccc}
    \toprule
    & & Seller's gain & Buyer's gain & \multicolumn{2}{c}{Seller's share $\lambda_s$} \\
    \cmidrule(lr){5-6}
    & $n$ & lower bound & upper bound & Lower & Upper \\
    \midrule
    \multicolumn{6}{l}{\textit{A. Simulated deals}} \\
    All listings & 6,169 & 0.074 & 0.064 & 0.534 & 0.891 \\
    \quad Seller's feedback count, lowest fifth ($\le 55$) & 1,223 & 0.040 & 0.044 & 0.475 & 0.900 \\
    \quad Second fifth (55--291) & 1,213 & 0.060 & 0.062 & 0.494 & 0.892 \\
    \quad Third fifth (291--1,146) & 1,214 & 0.080 & 0.069 & 0.535 & 0.888 \\
    \quad Fourth fifth (1,146--4,787) & 1,215 & 0.098 & 0.078 & 0.557 & 0.887 \\
    \quad Highest fifth ($> 4{,}787$) & 1,216 & 0.095 & 0.072 & 0.570 & 0.891 \\
    \midrule
    \multicolumn{6}{l}{\textit{B. Real deals}} \\
    All deals & 2,738 & & & 0.546 & 0.894 \\
    \quad Seller's feedback count, lowest fifth ($\le 102$) & 546 & & & 0.488 & 0.900 \\
    \quad Highest fifth ($> 5{,}407$) & 545 & & & 0.579 & 0.897 \\
    \bottomrule
  \end{tabular}

  \medskip
  \begin{minipage}{0.9\linewidth}
    \footnotesize \textit{Notes:} Gains are per \edit{session} as a share of the list price, with failed \edit{sessions} counted as zero; the two columns shown are the ones that form the lower end of the seller's share. Bounds use \cref{as:mono}. Panel A probes up to ten simulated deals per \edit{session} (50,210 in all); Panel B probes each real deal once, so its fifths are fifths of deals and have higher cutoffs. 95 percent confidence intervals from 1,000 bootstrap resamples over \edit{sessions} are within $\pm 0.02$ of every bound on the share.
  \end{minipage}
\end{table}

\FloatBarrier
\section{The Electronics Sample}
\label{app:electronics}
\definecolor{bluebottle}{RGB}{0,0,0}%
\newcommand{\editbruce}[1]{{\color{bluebottle}#1}}

\editbruce{This appendix describes the four electronics categories of Panel B of \cref{tab:efficiency}, the categories that \citet{freyberger2025bargaining} study, against the rest of the market: Consumer Electronics; Video Games \& Consoles; Cell Phones \& Accessories; and Computers, Tablets
\& Networking. Together they account for about one \edit{session} in ten, 9.6 percent of the held-out sample. Computers
are the largest of the four, at 3.9 percent of all \edit{sessions}, followed by video games at 2.8 percent, consumer
electronics at 1.8 percent, and cell phones at 1.2 percent. Table~\ref{tab:categories} describes the listings and the
traders in each category against the rest of the market. \Cref{subsec:efficiency} uses them.

Electronics are more expensive than the typical item, and they are bargained over soon after they are listed. The
median list price is \$87 in the four categories, twice the \$43 of the rest of the market, and it ranges from \$52 for
video games to \$125 for computers. Mean prices are closer, \$299 against \$267, because the rest of the market has a
long upper tail. Two thirds of the items are pre-owned, as in the market as a whole, but the mix varies. Nearly half of
consumer electronics listings are new, against fewer than one in five video game listings. Refurbished items and items
sold for parts, which are almost absent elsewhere, appear here: refurbished units make up 2 to 3 percent of consumer
electronics and computer listings, and broken games and consoles 2.5 percent of video game listings. Shipping is more
often free, in 86 percent of listings against 70 percent. The median \edit{session} opens six days after the item is
listed, against 23 days elsewhere, and three days for video games.

The sellers fall into two groups. Few in any of the four categories are registered businesses: 7.6 percent against
14.2 percent elsewhere, and 4 and 5 percent in computers and in cell phones. In computers, tablets and networking the
typical seller is nonetheless a high-volume trader. The median seller there has 1,074 feedback ratings, twice the
median elsewhere, sold \$64,580 on the platform in the past year, four times the median elsewhere, and has been on eBay
for almost 12 years. Sellers of cell phones and of video games are the opposite: their median seller has 152 and 215
feedback ratings and \$7,900 and \$6,600 in sales over the past year, and video game sellers have the shortest tenure
of any group, seven years. Top-rated status is about as common as in the rest of the market, except among cell phone sellers.

Buyers, by contrast, look much like buyers elsewhere. The median buyer in the four categories has 237 feedback ratings
and ten years on eBay, and 6.7 percent have fewer than ten ratings, against 240 ratings, 11 years and 6.3 percent in
the rest of the market. What differs is spending, which follows the prices of the category. The median buyer of
computers spent \$6,195 on eBay in the past year, more than twice the median elsewhere, while the median buyer of
consumer electronics spent the least, \$1,936.

\edit{Sessions} over electronics end in a deal less often. In the category samples of \cref{subsec:efficiency}, 1,500 \edit{sessions}
drawn at random from each category, the deal rate is 36.5 percent across the four, against 42.2 percent in the market
as a whole. Only consumer electronics matches the market, at 44.5 percent. Computers reach 37.1 percent, and video games
and cell phones fewer than one \edit{session} in three, 32.5 and 31.8 percent. The ordering lines up with the profiles
above: deals are rarest in video games and cell phones, where listings are freshest and sellers least experienced, and
most common in consumer electronics, where listings are the oldest of the four. A seller who listed the item days ago has had little time to
learn what it will fetch and may be slower to concede, but with four categories the pattern is suggestive, not a test.
The comparison also bears on \cref{subsec:efficiency}. \citet{freyberger2025bargaining} study products that are almost all used, while
nearly a third of the electronics listings in our sample are new.}

\begin{table}[!ht]
\editbruce{%
\centering
\caption[Summary statistics by category]{\editbruce{Summary statistics by category}}
\label{tab:categories}
\small
\renewcommand{\arraystretch}{1.1}
\setlength{\tabcolsep}{3pt}
\begin{tabular*}{\textwidth}{@{\extracolsep{\fill}} l ccccccc@{}}
\toprule
 & Consumer & Video & Cell & & All & Other & All \\
 & electronics & games & phones & Computers & four & categories & listings \\
\midrule
\multicolumn{8}{@{}l}{\emph{Panel A: Listings}} \\
Share of \edit{sessions} & 1.8\% & 2.8\% & 1.2\% & 3.9\% & 9.6\% & 90.4\% & 100\% \\
List price, median (\$) & 75 & 52 & 116 & 125 & 87 & 43 & 45 \\
List price, quartiles (\$) & 30--167 & 25--125 & 31--270 & 50--336 & 35--225 & 20--125 & 20--130 \\
New & 47.8\% & 18.8\% & 35.9\% & 30.3\% & 30.9\% & 31.0\% & 31.0\% \\
Pre-owned & 49.4\% & 78.6\% & 64.1\% & 66.9\% & 66.7\% & 63.7\% & 64.0\% \\
Free shipping & 83.7\% & 82.2\% & 90.6\% & 87.7\% & 85.7\% & 70.1\% & 71.6\% \\
Days since listed, median & 17 & 3 & 6 & 7 & 6 & 23 & 21 \\
\addlinespace
\multicolumn{8}{@{}l}{\emph{Panel B: Sellers}} \\
Business seller & 12.4\% & 10.5\% & 5.1\% & 4.1\% & 7.6\% & 14.2\% & 13.6\% \\
Top rated & 19.1\% & 15.6\% & 9.4\% & 21.8\% & 18.0\% & 19.7\% & 19.6\% \\
Feedback ratings, median & 535 & 215 & 152 & 1,074 & 408 & 549 & 539 \\
Sales in past year, median (\$000) & 29.1 & 6.6 & 7.9 & 64.6 & 18.0 & 15.6 & 15.8 \\
Years on eBay, median & 9.6 & 7.0 & 8.7 & 11.6 & 9.2 & 8.8 & 8.8 \\
\addlinespace
\multicolumn{8}{@{}l}{\emph{Panel C: Buyers}} \\
Feedback ratings, median & 213 & 189 & 162 & 330 & 237 & 240 & 240 \\
Fewer than ten ratings & 8.4\% & 6.5\% & 4.3\% & 6.7\% & 6.7\% & 6.3\% & 6.3\% \\
Spending in past year, median (\$) & 1,936 & 2,602 & 2,453 & 6,195 & 3,235 & 2,752 & 2,790 \\
Transactions in past year, median & 36 & 51 & 32 & 62 & 46 & 59 & 58 \\
Years on eBay, median & 11.5 & 10.2 & 9.8 & 9.7 & 10.2 & 10.8 & 10.7 \\
\addlinespace
\multicolumn{8}{@{}l}{\emph{Panel D: Outcomes}} \\
Deal rate & 44.5\% & 32.5\% & 31.8\% & 37.1\% & 36.5\% & -- & 42.2\% \\
\midrule
\edit{Sessions} (Panels A--C) & 178 & 276 & 117 & 390 & 961 & 9,039 & 10,000 \\
\bottomrule
\end{tabular*}

\vspace{3pt}
\begin{minipage}{\textwidth}
\footnotesize
Notes: The four categories are Consumer Electronics; Video Games \& Consoles; Cell Phones \& Accessories; and
Computers, Tablets \& Networking. Panels A--C: the listing, seller and buyer records of the 10,000 held-out sessions, a
uniform random sample of the cleaned US sessions. List price quartiles are the 25th and 75th percentiles. New includes ``new other'' and ``new with defects''; pre-owned includes the graded used
conditions; the remainder are refurbished, for parts, or have no recorded condition. Days since listed is counted at the
start of the \edit{session}, years on eBay to March 1, 2026. Panel D: the four categories from the samples of \cref{tab:efficiency}, Panel B (1,500 \edit{sessions} each); all listings from \cref{tab:summary}.
\end{minipage}}
\end{table}

\FloatBarrier
\section{Bargaining Agent Details}
\label{app:negotiators}

\providecommand{\edit}[1]{\textcolor{red}{#1}}
\begingroup\color{red}
This appendix describes the frontier LLMs, \edit{the untrained Qwen3-4B,} the model distilled from Gemini 3.5 Flash, and the rule-based strategies of \cref{sec:performance}. The trained \edit{bargaining agents} are described in \cref{app:rl}.

\subsection{Language Models}

\Cref{tab:app-models} lists the frontier LLMs \edit{and the untrained small model}. We access \edit{the frontier LLMs} through their providers' interfaces, with each provider's default sampling settings and each model's default level of reasoning\edit{; we serve Qwen3-4B ourselves, with its default sampling settings and without reasoning}.

\begin{table}[htbp]
  \centering
  \small
  \caption{Frontier LLMs}
  \label{tab:app-models}
  \begin{tabular}{@{}llll@{}}
    \toprule
    \textbf{Name in the paper} & \textbf{Model} & \textbf{Prompt} & \textbf{Messages} \\
    \midrule
    Gemini 3.5 Flash & Google Gemini 3.5 Flash & \edit{Base and full} & \edit{At most one} \\
    GPT-5.6 & OpenAI GPT-5.6 & \edit{Base and full} & \edit{At most one} \\
    Claude Haiku 4.5 & Anthropic Claude Haiku 4.5 & \edit{Base and full} & \edit{At most one} \\
    \edit{Qwen3-4B, untrained} & \edit{Alibaba Qwen3-4B} & \edit{Base} & \edit{At most one} \\
    \bottomrule
  \end{tabular}

  \medskip
  \begin{minipage}{0.86\linewidth}
    \footnotesize \textit{Notes:} \edit{Every result for these models in the paper uses the base prompt and allows at most one message in a \edit{session}; \cref{tab:app-additional,tab:app-realism} also report the frontier models with the full prompt, again with at most one message. The one exception is \cref{subsec:language}, which compares Gemini 3.5 Flash with a version of it that bargains over prices only.}
  \end{minipage}
\end{table}

\paragraph{Prompts.}
Every prompt gives the same information about the \edit{session}: the listing and the two profiles, in the same format as the input of the clones (\cref{subsec:sft}); the history of \edit{the bargaining so far}; the \edit{bargaining agent}'s own reservation price, its cost $c$ as a seller or its willingness to pay $v$ as a buyer, which the counterparty does not see; its objective, \cref{eq:surplus-objective}, stated in words, with a preference for closing within three days that is secondary to it; the number of turns left; and the actions available and the format of a reply. \edit{The two prompts differ in what they add.}

\edit{The \emph{base prompt}, used throughout the main text,} adds only the platform's conventions for making offers, as a description of how sellers (or buyers) on the platform make them. For a seller, these are: at most five counteroffers; a first counteroffer that comes down from the list price by between 14 and 67 percent of the gap to the buyer's offer, as most first counteroffers in the data do; after that, either holding the previous price or moving by at least 5 percent of the gap; never raising the price and never going below the cost; prices in whole dollars for items listed at \$10 or more; and no silence, that is, a reply to every offer. The buyer's conventions mirror these, with an opening offer between 42 and 87 percent of the list price.

\edit{The \emph{full prompt}, reported only in this appendix, states the same conventions as rules, adds a seventh (accept rather than counter when the counteroffer would be within 5 percent of the list price of the standing offer, provided the offer clears the reservation price), and adds two further blocks. The first gives facts about the market, from 831,234 real \edit{sessions} on other items: for each of four ranges of the buyer's opening offer, how often sellers replied by accepting, by countering with a small, medium, or large concession, or by declining; how often each reply led to a deal; the median price of those deals; and how long real traders take to reply. The buyer's version gives the same facts from the buyer's side. The second block is advice, organized around three levers: the choice of action, which trades a smaller sure gain against a larger uncertain one; the size and timing of price moves, which signal where one's limit lies; and the use of messages.}

\paragraph{Messages.}
\edit{A \edit{bargaining agent}} may attach a single message to a single counteroffer: at most 50 words, written in the plain and informal style of real traders, and never telling the other side what to do. The prompt shows eight real messages as examples of the style. These limits are the ones under which the clone answers a message as real traders do; real traders write a message in only a small share of their offers (\cref{subsec:fit}).

\paragraph{Response times and output format.}
Every move after the opening offer, other than walking away, must state a response time in whole minutes, within the platform's limits of 24 hours for a seller and 96 hours for a buyer. At each turn, the model returns one structured reply with the same fields as the output of the clones: an action, a price when the action is an offer or an acceptance, the strategies its message uses, the message, and the response time. A reply that cannot be read may be sent again up to twice (\cref{app:protocol}). A move that breaks a stated rule is recorded as it is, not corrected, and the counterparty answers it as it answers any other move. \edit{For example, on a pair of work trousers listed at \$25.49, with a drawn cost of \$10.20, the clone of the buyers opened at \$15. Gemini 3.5 Flash countered after 35 minutes at \$21 with the message ``These are specialty flame resistant pants in great shape. I can do \$21.'' The clone came up to \$20, and Gemini accepted after 45 minutes.}

\subsection{The Model Distilled from Gemini}

\edit{Consider a company that wants to build a \edit{bargaining agent} for this market but has no access to the platform's records of \edit{sessions}. The obvious route is to let a frontier LLM \edit{bargain} against itself and to distill that play into a small model that is cheap to run. We build this \edit{bargaining agent} as a benchmark. Gemini 3.5 Flash plays both sides of 9,833 listings from our training sample; each side is told only its role, its own reservation price, the objective in \cref{eq:surplus-objective}, and the platform's rules for making offers and writing messages, and nothing about how real buyers and sellers behave. We fine-tune the same small model as ours, Qwen3-4B, on the moves of the seller (for the seller) and of the buyer (for the buyer) in those games, keeping only games that respect the rules. The comparison with our trained \edit{bargaining agents}, which start from the same small model, isolates the value of the platform's data.}

The distilled \edit{bargaining agent} is built in three steps. First, Gemini 3.5 Flash plays both sides of 9,833 listings from the training sample, with a cost and a willingness to pay for each listing from the bounds of \cref{sec:reservation} computed with the training clone. Each side is told its role, its own reservation price, its objective, and the platform's rules: the conventions for making offers above, except the seventh, and the limits on messages, with at most one message per \edit{session}. It is told nothing about how real buyers and sellers behave. Gemini's buyer never opened high, so for the seller we replay the listings whose real \edit{session} opened at 60 percent of the list price or more, starting each game from the real buyer's opening offer. Second, we drop the games in which the side being learned breaks a rule: 23 for the seller and 7 for the buyer. Third, we fine-tune all the weights of Qwen3-4B on the seller's moves in these games (9,732 \edit{sessions}) for the seller, and on the buyer's moves (9,699 \edit{sessions}) for the buyer, for three passes over the data, with a learning rate of $10^{-5}$ on a cosine schedule and a batch of 32 \edit{sessions}. In the simulations it samples its moves at temperature 0.7, as our trained \edit{bargaining agents} do.

\subsection{Results for the Additional Bargaining Agents}
\label{app:additional-negotiators}

\Cref{tab:app-additional} reports the surplus of \edit{the frontier models with the full prompt, with at most one message,} and of the model distilled from Gemini, scored exactly as in \cref{tab:app-surplus-all}, next to the rows of that table \edit{they are} compared with.

\begin{table}[htbp]
  \centering
  \small
  \caption{Surplus of the additional \edit{bargaining agents}}
  \label{tab:app-additional}
  \begin{tabular}{lccccc}
    \toprule
    & Expected & Deal & \multicolumn{3}{c}{Surplus per listing (\$)} \\
    \cmidrule(lr){4-6}
    \edit{Bargaining agent} & surplus & rate & high & mid & low \\
    \midrule
    \multicolumn{6}{l}{\textit{A. Sellers, by setting of the cost $c$}} \\
    RL agent (\cref{tab:app-surplus-all}) & 0.279 & 0.479 & 8.23$^{*}$ & 13.30$^{*}$ & 17.37$^{*}$ \\
    \edit{Gemini 3.5 Flash, full prompt} & \edit{0.224} & \edit{0.364} & \edit{6.38}$^{*}$ & \edit{9.26}\phantom{$^{*}$} & \edit{10.29}$^{\dagger}$ \\
    Gemini 3.5 Flash (\cref{tab:app-surplus-all}) & 0.218 & 0.364 & \edit{6.56}$^{*}$ & 9.36\phantom{$^{*}$} & \edit{11.55}$^{\dagger}$ \\
    Distilled from Gemini & 0.214 & 0.319 & \edit{5.66}$^{*}$ & 8.05$^{\dagger}$ & 10.19$^{\dagger}$ \\
    \edit{GPT-5.6, full prompt} & \edit{0.213} & \edit{0.359} & \edit{5.76}\phantom{$^{*}$} & \edit{7.72}$^{\dagger}$ & \edit{10.32}$^{\dagger}$ \\
    \edit{GPT-5.6 (\cref{tab:app-surplus-all})} & \edit{0.211} & \edit{0.309} & \edit{5.67}\phantom{$^{*}$} & \edit{9.33}\phantom{$^{*}$} & \edit{10.12}$^{\dagger}$ \\
    Human sellers (clone) & 0.205 & 0.436 & 5.16\phantom{$^{*}$} & 9.08\phantom{$^{*}$} & \edit{13.51}\phantom{$^{*}$} \\
    \edit{Claude Haiku 4.5 (\cref{tab:app-surplus-all})} & \edit{0.202} & \edit{0.372} & \edit{5.86}$^{*}$ & \edit{8.59}\phantom{$^{*}$} & \edit{10.62}$^{\dagger}$ \\
    \edit{Claude Haiku 4.5, full prompt} & \edit{0.172} & \edit{0.411} & \edit{5.56}\phantom{$^{*}$} & \edit{8.49}\phantom{$^{*}$} & \edit{11.40}$^{\dagger}$ \\
    \midrule
    \multicolumn{6}{l}{\textit{B. Buyers, by setting of the willingness to pay $v$}} \\
    RL agent (\cref{tab:app-surplus-all}) & 0.127 & 0.470 & 12.71$^{*}$ & 10.45$^{*}$ & 9.66$^{*}$ \\
    \edit{GPT-5.6 (\cref{tab:app-surplus-all})} & \edit{0.108} & \edit{0.477} & \edit{9.32}$^{*}$ & \edit{9.64}$^{*}$ & \edit{7.87}$^{*}$ \\
    \edit{Gemini 3.5 Flash, full prompt} & \edit{0.106} & \edit{0.439} & \edit{9.84}$^{*}$ & \edit{9.12}$^{*}$ & \edit{7.09}$^{*}$ \\
    \edit{Gemini 3.5 Flash (\cref{tab:app-surplus-all})} & \edit{0.105} & \edit{0.477} & \edit{9.63}$^{*}$ & \edit{8.64}$^{*}$ & \edit{6.99}$^{*}$ \\
    \edit{GPT-5.6, full prompt} & \edit{0.103} & \edit{0.440} & \edit{9.16}$^{*}$ & \edit{8.06}$^{*}$ & \edit{6.86}$^{*}$ \\
    Distilled from Gemini & \edit{0.095} & 0.362 & 9.49$^{*}$ & 7.72$^{*}$ & 6.65$^{*}$ \\
    \edit{Claude Haiku 4.5, full prompt} & \edit{0.070} & \edit{0.559} & \edit{5.81}$^{\dagger}$ & \edit{4.06}$^{\dagger}$ & \edit{4.15}\phantom{$^{*}$} \\
    Human buyers (clone) & 0.073 & 0.436 & 7.31\phantom{$^{*}$} & 5.95\phantom{$^{*}$} & 4.33\phantom{$^{*}$} \\
    \edit{Claude Haiku 4.5 (\cref{tab:app-surplus-all})} & \edit{0.058} & \edit{0.426} & \edit{5.53}$^{\dagger}$ & \edit{4.87}$^{\dagger}$ & \edit{4.09}\phantom{$^{*}$} \\
    \bottomrule
  \end{tabular}

  \medskip
  \begin{minipage}{0.9\linewidth}
    \footnotesize \textit{Notes:} As in \cref{tab:app-surplus-all}: 5,987 listings; expected surplus averaged over the three settings; deal rate at the middle setting; dollars per listing at each setting, zero without a deal; $^{*}$ and $^{\dagger}$ mark rows above and below the human row at the same setting with a 95 percent bootstrap interval, paired by listing, that excludes zero. Draws per listing and setting: 2 for \edit{the frontier models}, 20 for the distilled model. \edit{Every \edit{bargaining agent} in the table may send one message in a \edit{session}; rows marked with \cref{tab:surplus} use the base prompt.}
  \end{minipage}
\end{table}

\edit{The full prompt, with its facts about the market and its advice, changes little. As a seller it raises Gemini 3.5 Flash's surplus from 0.218 to 0.224, by 0.006 (95 percent confidence interval 0.002 to 0.010), makes no difference for GPT-5.6 (0.002, $-$0.003 to 0.008), and lowers Claude Haiku 4.5's by 0.030 (0.025 to 0.036). As a buyer it makes no difference for Gemini ($-$0.001 to 0.003), lowers GPT-5.6's surplus by 0.006 (0.003 to 0.007), and raises Claude Haiku 4.5's by 0.012 (0.010 to 0.014). The RL agent is ahead of every version.}

\edit{Training on the platform's data, not distilling a frontier model, is what makes the difference. The model distilled from Gemini's play against itself does not even reach the model it imitates, on either side of the market. \edit{The RL agent}, the same small model trained against the clone of the market, \edit{earns 0.065 (0.061 to 0.068)} more than it as a seller. A company without the platform's records can copy a frontier model, but not what the frontier model does not know about this market: how real buyers and sellers respond to each move.}

\subsection{Rule-Based Strategies}

The rule-based strategies bargain over prices only. Each combines a rule for its next offer with a rule for accepting. The three time-dependent strategies of \citet{faratin1998negotiation} concede a share of the distance between their first counteroffer and their reservation price that depends on progress through the \edit{session}, $t \in [0,1]$: Boulware concedes late, with concession $t^5$; Linear concedes at a constant rate, with concession $t$; and Conceder concedes early, with concession $1 - (1-t)^3$. Tit-for-tat \citep{baarslag2013tit} matches the size of the other side's last concession.

In their classical form, these strategies make moves that real traders almost never make, such as a first counteroffer at the list price or a long series of very small steps; about 29 percent of the moves of Boulware and Tit-for-tat have no precedent in the data. The clone's answers to such moves are an extrapolation (\cref{subsec:fit}). We therefore express each strategy in the moves real traders make, while keeping its character. Progress is counted in the \edit{bargaining agent}'s own counteroffers, of which it makes at most five. Its first counteroffer concedes a fixed share of the gap to the buyer's offer, taken from the distribution of real first counteroffers: the 25th percentile for Boulware, the median for Linear and Tit-for-tat, and the 75th percentile for Conceder, and never more than half of the room between the list price and its cost. After that, it holds its price rather than move by less than 5 percent of the gap, prices in whole dollars, never raises its price or goes below its cost, and declines when its counteroffers run out. It accepts an offer that reaches the counteroffer it would make next, an offer within 5 percent of the list price of that counteroffer, and, at its last chance, any offer that clears its cost. A buyer follows the same rules in reverse, with an opening offer at the 25th percentile of real opening offers for Boulware (56 percent of the list price), the median for Linear and Tit-for-tat (70 percent), and the 75th percentile for Conceder (81 percent).
\endgroup

\FloatBarrier
\section{Reinforcement Learning Details}
\label{app:rl}
\providecommand{\edit}[1]{\textcolor{red}{#1}}

\begingroup\color{red}
This appendix describes how the trained \edit{bargaining agents} of \cref{sec:performance} are built. Both are Qwen3-4B, the base model of the clones, and both are built in the same four steps. A planner that knows the training clone's reply probabilities plays the training listings, and the small model learns to imitate it (\cref{subsec:rl-teacher}). Reinforcement learning against the training clone then improves on the imitation, first with prices alone and then with messages (\cref{subsec:rl-stages,subsec:rl-algorithm}). Throughout, the rules of \cref{subsec:rl-actions} \edit{rule out the out-of-distribution moves} that the trained \edit{bargaining agent} would otherwise exploit. Finally, at play time, the trained \edit{bargaining agent} can be combined with a search (\cref{subsec:rl-search}).
\endgroup

\subsection{The Training Problem}
\label{subsec:rl-problem}

The seller of a listing with list price $L$ has cost $c$, and it observes its cost along with the public state. Its reward from a \edit{session} that ends in the terminal state $s$ is its normalized surplus,
\begin{equation}
  r(s) = d(s)\,\frac{p(s) - c}{L - c},
  \label{eq:rl-reward}
\end{equation}
the quantity whose expectation is $U_s$ in \cref{eq:surplus-objective}.\footnote{In training we clip $r(s)$ to $[-1, 1]$, so that a few listings whose cost is close to the list price do not dominate the gradient. \edit{The benchmark scores are not clipped (\cref{app:protocol}); the RL agent never scores below $-1$.}} \edit{The buyer is the mirror image: it observes its willingness to pay $v$, and its reward is $d(s)\,(v - p(s))/v$, the quantity whose expectation is $U_b$. The reward depends on the outcome alone, not on the messages, the timing, or the number of turns. The price $p(s)$ is the standing offer at the moment of acceptance, as recorded by the environment, not the price that the accepting side writes into its acceptance, which a trained \edit{bargaining agent} could otherwise inflate.} We look for the seller strategy that solves
\begin{equation}
  \max_{\sigma_s}\;
  \mathbb{E}_{\sigma_s, \bar\sigma_b}\bigl[r(s)\bigr]
  \;-\; \beta\, \mathbb{E}_{\sigma_s, \bar\sigma_b}\Bigl[\,\sum_{k:\, \rho_k = s} \mathrm{KL}\bigl(\sigma_s(\cdot \mid s_k)\,\big\|\,\sigma_s^0(\cdot \mid s_k)\bigr)\Bigr],
  \label{eq:rl-objective}
\end{equation}
where $\bar\sigma_b$ is the \edit{training} clone of the buyers, held fixed, and the expectations are over listings, costs, and \edit{sessions}. \edit{The buyer's problem is the same with the roles exchanged.} Without the second term, \cref{eq:rl-objective} is the problem of finding a best response, in the sense of \cref{def:br}, to the representative strategy of the market's buyers. The second term is the standard Kullback--Leibler (KL) divergence penalty, which keeps the trained strategy close to a reference strategy $\sigma_s^0$ \citep{ziegler2019fine,ouyang2022training}. The clone is reliable in the states that human \edit{sessions} reach and less reliable elsewhere, where a high reward may reflect \edit{reward hacking} rather than a good strategy. The penalty keeps the trained seller where the clone can be trusted, much as \citet{jacob2022modeling} anchor a strategic agent to a model of human play. \edit{We set $\beta = 0.01$.}

\edit{We train on the 9,834 listings of the distillation sample, which share no item with the listings of \cref{sec:performance}. Each listing comes with one cost and one willingness to pay, the upper bound on $c$ and the median of the probe for $v$ that the procedure of \cref{sec:reservation} gives for that listing under the training clone.}

\subsection{The Starting Point: Learning from a Planner}
\label{subsec:rl-teacher}

The reference strategy $\sigma_s^0$ is also the starting point of training. One natural choice would be the clone of the sellers, $\bar\sigma_s$. It is not suitable, because the clone of the sellers does not know its cost: it imitates a population of sellers whose costs are not observed (\cref{sec:imitation}). A trained seller must condition on its cost. We therefore start from a strategy that does.\footnote{That is, the trained seller can learn whether and how to adapt its strategy to its cost $c$.}

\begingroup\color{red}
The strategy we start from is that of a planner. At each of its turns, the planner considers a grid of moves: accepting the standing offer, walking away, and counteroffers at a grid of prices, each made after one of three response times (4, 52, or 450 minutes for the seller; about 0, 11, or 407 minutes for the buyer, the typical fast, middling, and slow responses in the data). The move it makes is played with a response time drawn from real responses of that speed. Because the training clone is a language model, the planner can compute exactly the probability of each reply of the clone to each of its moves, and it scores each move by its expected reward, looking two of its own moves ahead. Its moves respect the platform's conventions for offers (\cref{app:negotiators}). The planner is an approximate best response to the training clone, restricted to a grid. It is too expensive to deploy, since every move requires the clone's reply probabilities for every candidate move, but it can teach.

The planner plays one \edit{session} on each training listing, against the training clone, and we fine-tune Qwen3-4B on its moves, three passes over the data. The resulting model, the \emph{student}, is our starting point $\sigma_s^0$ (and $\sigma_b^0$ for the buyer). It conditions on its cost, it keeps to the conventions, and it already earns nearly as much as the planner.\footnote{In earlier versions we started instead from a model fine-tuned to imitate a frontier model (GPT-5.6 or Gemini 3.5 Flash) playing against the clone. Reinforcement learning from those starting points reached a lower score than the student of the planner reaches before any reinforcement learning.}
\endgroup

\subsection{Two Stages of Training}
\label{subsec:rl-stages}

\begingroup\color{red}
In the first stage the \edit{bargaining agent} states only prices: each turn is an action, a price, and a response time, with no message. We train the student against the training clone by the algorithm of \cref{subsec:rl-algorithm}, for 100 iterations for the seller and 200 for the buyer, and keep the last iteration.

In the second stage the \edit{bargaining agent} learns to write messages. The model of the first stage plays the training listings again, and in each \edit{session} GPT-5.6 writes one message for it, on one of its counteroffers. Each message is modeled on a randomly drawn message of a real seller (or buyer): it carries the same strategy labels (\cref{sec:data}) and has about the same length, so that the messages resemble those of the market rather than those of a frontier model. Where the counterparty writes, a short reply is added in the same way. We keep the \edit{sessions} whose prices still respect the rules, fine-tune the first-stage model on them (two passes, at a low learning rate), and train the result by reinforcement learning once more, for 200 iterations, sampling the \edit{bargaining agent} at temperature 0.7. We keep iteration 200 for the seller and iteration 100 for the buyer.

The counterparty in the second stage is not the training clone. Messages are rare in the data (\cref{subsec:fit}), so the training clone has seen few of them, and almost no second messages. We therefore train the second stage against a third imitation model, trained in the same way on 294,938 sessions in which every session with a message is kept, about twelve times its share in the data, together with as many sessions without messages. This model responds to messages more strongly than buyers in general do, about three times as strongly, because the sessions it was trained on were selected in part on what the buyers wrote. A \edit{bargaining agent} trained against it could thus learn to write too much. We find no sign of this: the final seller writes a message in 18 percent of its \edit{sessions} against the evaluation clone, always within the limits of \cref{subsec:rl-actions}, and it scores the same against the training clone as the model of the first stage, which writes none. The selection of the second stage, by contrast, is made against the training clone, and none of the three imitation models is the evaluation clone.

Reinforcement learning can degrade the wording of messages, since the reward does not depend on it: in one of our runs, the messages had turned into strings of unrelated words by the 300th iteration, while the score kept rising. We monitor the wording by its likelihood under the base model, Qwen3-4B, a standard measure of fluency. The messages of the final seller and buyer are as fluent by this measure as those of real sellers and buyers (an average negative log-likelihood per token of 4.2 for the seller, against 4.2 for real sellers, and 4.0 for the buyer, against 4.6 for real buyers; lower is more fluent).
\endgroup

\subsection{Algorithm}
\label{subsec:rl-algorithm}

We solve \cref{eq:rl-objective} with group-relative policy optimization \citep{shao2024deepseekmath}, a variant of proximal policy optimization \citep{schulman2017proximal} that does not require a separately trained value function. Each iteration proceeds in three steps. First, we draw a batch of \edit{32} training listings, each with its cost. Second, for each listing, the current seller strategy $\sigma_s$ plays a group of $G \edit{{}= 16}$ \edit{sessions} against the clone of the buyers, which samples its actions at temperature one, and each \edit{session} receives the reward $r(s)$ of \cref{eq:rl-reward}. Third, each \edit{session}'s reward is compared with the others in its group: its advantage is its reward minus the group's mean reward, divided by the group's standard deviation. Every action the seller took in the \edit{session} inherits this advantage, and the strategy is updated to make actions with positive advantage more likely and actions with negative advantage less likely, subject to the clipping of proximal policy optimization and to the KL penalty of \cref{eq:rl-objective}.

Comparing each \edit{session} with others on the same listing and at the same cost removes the variation in reward that comes from the listing itself. Some listings are easy to sell at a good price and others are not; what the strategy should learn is which actions do better than the alternatives on a given listing. \edit{Only the trained \edit{bargaining agent}'s own words enter the update; the clone's turns are part of the input. For the seller, and for the buyer in the second stage, we average the loss over all the tokens of an iteration rather than over each \edit{session} separately, so that long \edit{sessions} are not down-weighted. We use a learning rate of $10^{-6}$, with clipping range $[0.8, 1.28]$.}

\subsection{Guarding against Reward Hacking}
\label{subsec:rl-actions}

Optimizing against a learned model carries a risk known as reward hacking: the trained agent may find and exploit \edit{moves to which the model answers unlike real traders} instead of learning to \edit{bargain} well \citep{amodei2016concrete,skalse2022defining,gao2023scaling}. In early runs, the trained seller found two such \edit{moves}, one involving silence and one involving messages\edit{, and later runs found more}.\footnote{The first concerns silence. In the data, a seller who ignored an offer is usually recorded as having ended the \edit{session}. A seller's silence appears as such only when the buyer came back, so the clone of the buyers has learned that silence is followed by a new offer, and it has not learned that silence often loses the deal. When we allowed the trained seller to stay silent, it learned to ignore nearly every offer until the buyer bid itself up: 87 percent of its turns were silences. Real buyers return after being ignored about 10 percent of the time. The second concerns messages. Messages accompany 2.4 percent of offers in the data (\cref{subsec:fit}), so the clone's reaction to a seller who writes at every turn is an extrapolation, and a trained seller allowed to write messages did so on three quarters of its turns. Both are limitations of the clone, not of the approach: a clone trained on data that record silences as such, or on more \edit{sessions} with messages, would not share them.}

\begingroup\color{red}
Our approach is to remove each exploitable move from the \edit{bargaining agent}'s choices rather than to hope that training will avoid it. A move that breaks one of the following rules ends the \edit{session} as a failure, with reward $-1$, below that of any \edit{session} played within the rules, so the \edit{bargaining agent} learns not to make it:
\begin{itemize}
  \item \textit{Both sides.} Prices are in whole cents. Each side makes at most five offers, the most any \edit{session} in the data contains. Every move carries a response time, within the platform's limits.
  \item \textit{Seller.} No counteroffer above the list price, which any buyer can simply pay. No counteroffer above the seller's own previous one. No acceptance of an offer below its cost, which can only lose money: early runs accepted such offers in a growing number of \edit{sessions}.
  \item \textit{Buyer.} No offer below 5 percent of the list price, and no opening offer below the range of real buyers' openings. A buyer trained without the first rule learned to place token bids, which real buyers place in 0.3 percent of \edit{sessions} and which the training clone accepts 18 percent of the time; a buyer trained against the third imitation model without the second learned to open below real buyers' range in 91 percent of its \edit{sessions}.
  \item \textit{Messages.} At most one message per \edit{session}, apart from replies to the counterparty's messages, of at most 50 words, attached to a counteroffer, and never telling the counterparty what to do. These are the limits within which the training clone's reaction to messages matches that of real traders.
\end{itemize}
Silence is not forbidden to the current \edit{bargaining agents}, but it is no longer exploited: the planner never stays silent, and the final seller does not stay silent in any of its turns against the evaluation clone. The rules leave the \edit{bargaining agent} every move that a real trader makes.
\endgroup

\subsection{Search at Play Time}
\label{subsec:rl-search}

\begin{figure}[htbp]
  \centering
  \includegraphics[width=\linewidth]{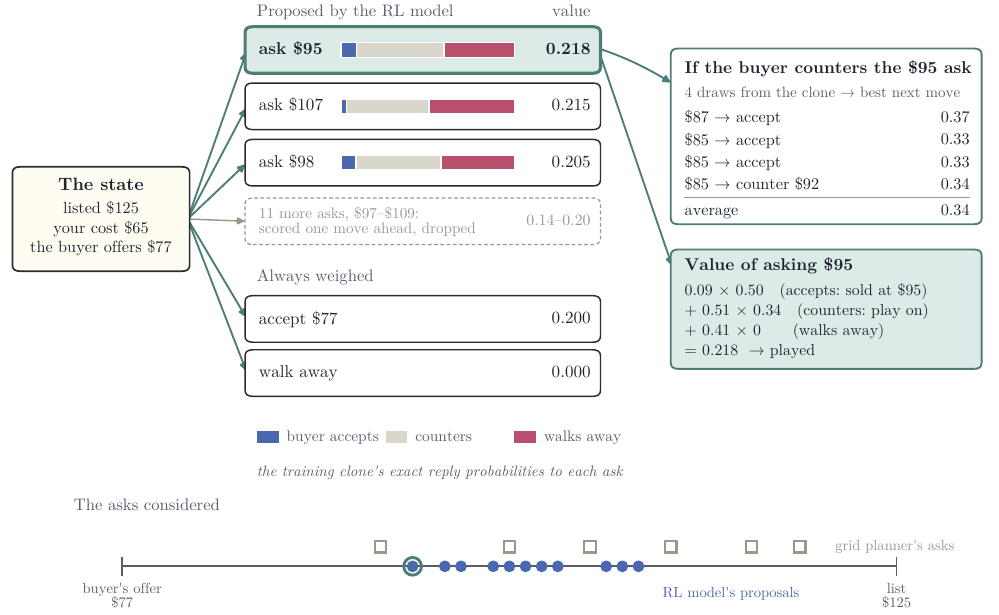}
  \caption{\edit{One search of the RL agent at play time}}
  \label{fig:search-tree}
  \medskip
  \begin{minipage}{0.95\linewidth}
    \footnotesize \edit{\textit{Notes:} One real benchmark state: a pressure cooker listed at \$125, the seller's cost \$65, and the buyer's opening offer of \$77. The trained \edit{bargaining agent} proposes sixteen asks, fourteen of them distinct and within the rules. Each is scored by the training clone's exact probabilities of accepting, countering and walking away (declines included, since a decline ends the \edit{session}), one move ahead; the three best are scored again two moves ahead, where each of the clone's sampled counters is answered by the best next move. Accepting the opening and walking away are always weighed. Values are seller utility, $(p-c)/(p_0-c)$. The ask of \$95 is played, narrowly ahead of accepting the opening. The bottom strip shows the asks the grid planner of \cref{subsec:rl-teacher} would consider at the same state: the model's proposals fall between them.}
  \end{minipage}
\end{figure}

\begingroup\color{red}
The planner of \cref{subsec:rl-teacher} and the trained \edit{bargaining agent} have complementary strengths. The planner computes the consequences of a move exactly, but only for the moves on its grid. The trained \edit{bargaining agent} proposes good moves of any form, but evaluates them only implicitly. The RL agent combines them, in the spirit of \citet{silver2016mastering}. At each of its turns, the trained \edit{bargaining agent} proposes 16 moves, sampled at temperature 0.7; moves that break a rule of \cref{subsec:rl-actions} are discarded; accepting the standing offer and walking away are added; and each remaining move is scored by the planner's method, one move ahead, with the three best scored again two moves ahead. The move with the highest score is played.
\Cref{fig:search-tree} shows one such search.
\endgroup

\begingroup\color{red}

The search uses the training clone, against which the \edit{bargaining agent} was trained; the evaluation clone, against which it plays in \cref{sec:performance}, is never consulted. Against the evaluation clone, the search adds 0.010 to the expected surplus of the trained \edit{bargaining agent} as a seller and \edit{0.016} as a buyer, and it also beats the planner itself, which searches over a grid, by 0.004 as a seller and 0.006 as a buyer. Its moves break a rule in fewer than 0.4 percent of \edit{sessions}, against about 4 percent for the trained \edit{bargaining agent} alone, because rule-breaking proposals are discarded. The search could in turn be used as a teacher for a further round of training, as in \citet{silver2016mastering}; we stop after one round.
\endgroup

\FloatBarrier
\section{Results at All Three Settings}
\label{app:settings}
\begin{figure}[htbp]
  \centering
  \includegraphics[width=0.72\linewidth]{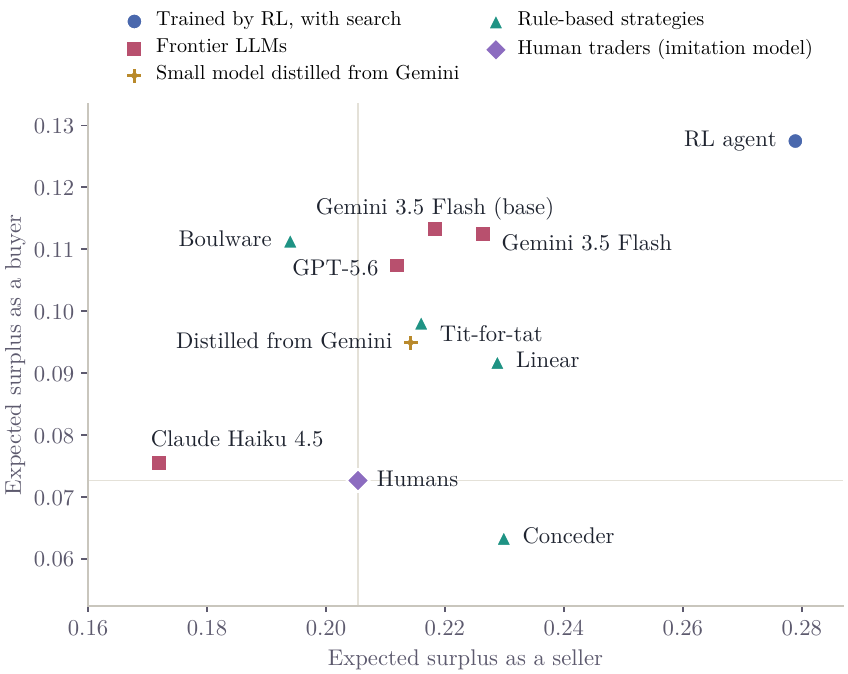}
  \caption{\edit{Surplus across \edit{bargaining agents} in the normalized objective. As \cref{fig:surplus}, with each axis the normalized objective of \cref{eq:surplus-objective} rather than dollars per listing, at the middle setting of the reservation price.}}
  \label{fig:app-surplus-normalized}
\end{figure}

\begingroup\color{red}
\Cref{fig:surplus} in \cref{sec:performance} shows the surplus of each \edit{bargaining agent} in dollars per listing at the middle settings of the reservation price, $c$ mid and $v$ mid. \Cref{fig:app-surplus-normalized} shows the same comparison in the normalized objective of \cref{eq:surplus-objective}, and \cref{tab:surplus} reports the numbers. \Cref{tab:app-surplus-all} reports them at all three settings, with the normalized objective averaged over them. The averages rank the \edit{bargaining agents} as the middle settings do, except for two pairs less than 0.001 apart at the middle setting: GPT-5.6 and the human sellers, and GPT-5.6 and Boulware as buyers. No \edit{bargaining agent}'s expected surplus moves by more than 0.003.

The conclusions of \cref{sec:performance} hold at every setting. As buyers, six of the nine \edit{bargaining agents} earn more than the human buyers at every setting of $v$. As sellers, no frontier model and no rule-based strategy earns more than the human sellers at every setting of $c$: several are ahead when costs are high, and all are level or behind when costs are low. Only the RL agent is ahead throughout, by \$3.08 to \$4.21 per listing. Averaged over the three settings, its lead as a seller over Gemini 3.5 Flash is 0.061 (95 percent confidence interval 0.056 to 0.064), and as a buyer over GPT-5.6 it is 0.019 (0.017 to 0.021).
\endgroup

\begin{table}[htbp]
  \centering
  \small
  \caption{\edit{Surplus across \edit{bargaining agents} at the middle setting}}
  \label{tab:surplus}
  \begin{tabular}{llccc}
    \toprule
    & & Expected & Deal & Surplus per \\
    \edit{Bargaining agent} & Group & surplus & rate & listing (\$) \\
    \midrule
    \multicolumn{5}{l}{\textit{A. Sellers, at $c$ mid}} \\
    RL agent & RL & \edit{0.280} & 0.479 & 13.30$^{*}$ \\
    Conceder & Rule-based & \edit{0.230} & 0.409 & 9.97$^{*}$ \\
    Linear & Rule-based & \edit{0.228} & 0.361 & 9.56$^{*}$ \\
    Gemini 3.5 Flash & Frontier & \edit{0.219} & 0.364 & 9.36\phantom{$^{*}$} \\
    Tit-for-tat & Rule-based & \edit{0.215} & 0.355 & 8.86\phantom{$^{*}$} \\
    Human sellers (clone) &  & \edit{0.208} & 0.436 & 9.08\phantom{$^{*}$} \\
    GPT-5.6 & Frontier & \edit{0.208} & 0.309 & 9.33\phantom{$^{*}$} \\
    Claude Haiku 4.5 & Frontier & \edit{0.201} & 0.372 & 8.59\phantom{$^{*}$} \\
    Boulware & Rule-based & \edit{0.193} & 0.251 & 7.19$^{\dagger}$ \\
    Qwen3-4B, untrained & Untrained & \edit{0.151} & 0.394 & 5.20$^{\dagger}$ \\
    \midrule
    \multicolumn{5}{l}{\textit{B. Buyers, at $v$ mid}} \\
    RL agent & RL & \edit{0.128} & 0.470 & 10.45$^{*}$ \\
    GPT-5.6 & Frontier & \edit{0.111} & 0.477 & 9.64$^{*}$ \\
    Boulware & Rule-based & \edit{0.111} & 0.515 & 9.39$^{*}$ \\
    Gemini 3.5 Flash & Frontier & \edit{0.105} & 0.477 & 8.64$^{*}$ \\
    Tit-for-tat & Rule-based & \edit{0.098} & 0.488 & 9.31$^{*}$ \\
    Linear & Rule-based & \edit{0.092} & 0.572 & 7.70$^{*}$ \\
    Human buyers (clone) &  & \edit{0.074} & 0.436 & 5.95\phantom{$^{*}$} \\
    Conceder & Rule-based & \edit{0.064} & 0.611 & 5.25$^{\dagger}$ \\
    Claude Haiku 4.5 & Frontier & \edit{0.060} & 0.426 & 4.87$^{\dagger}$ \\
    Qwen3-4B, untrained & Untrained & \edit{0.018} & 0.353 & 2.32$^{\dagger}$ \\
    \bottomrule
  \end{tabular}

  \medskip
  \begin{minipage}{0.9\linewidth}
    \footnotesize \textit{Notes:} 5,987 listings\edit{, at the middle setting of the reservation price ($c$ mid for sellers, $v$ mid for buyers); \cref{tab:app-surplus-all} reports all three settings}. Expected surplus is $U_s$ or $U_b$ in \cref{eq:surplus-objective}; listings count equally. Surplus per listing is $p - c$ for sellers and $v - p$ for buyers in dollars, zero without a deal. $^{*}$ and $^{\dagger}$: above and below the human row, with a 95 percent confidence interval for the difference, from a bootstrap paired by listing, that excludes zero. Rows are sorted by expected surplus. \edit{Draws per listing: 20, except 3 for the RL agent as a seller and 2 as a buyer, and 2 for the frontier models and the untrained Qwen3-4B. The frontier models are run with the base prompt of \cref{app:negotiators} and may send one message in a \edit{session}; a model distilled from Gemini's play is reported there. Qwen3-4B, untrained: the base model of the RL agent, with the base prompt and at most one message.}
  \end{minipage}
\end{table}

\begin{table}[htbp]
  \centering
  \small
  \caption{\edit{Surplus across \edit{bargaining agents} at the three settings}}
  \label{tab:app-surplus-all}
  \begin{tabular}{llccccc}
    \toprule
    & & Expected & Deal & \multicolumn{3}{c}{Surplus per listing (\$)} \\
    \cmidrule(lr){5-7}
    \edit{Bargaining agent} & Group & surplus & rate & high & mid & low \\
    \midrule
    \multicolumn{7}{l}{\textit{A. Sellers, by setting of the cost $c$}} \\
    \edit{RL agent} & \edit{RL} & \edit{0.279} & \edit{0.479} & \edit{8.23$^{*}$} & \edit{13.30$^{*}$} & \edit{17.37$^{*}$} \\
    Conceder & Rule-based & 0.230 & 0.409 & \edit{6.54}$^{*}$ & 9.97$^{*}$ & \edit{13.29}\phantom{$^{*}$} \\
    Linear & Rule-based & 0.229 & 0.361 & 6.39$^{*}$ & \edit{9.56}$^{*}$ & 12.50$^{\dagger}$ \\
    \edit{Gemini 3.5 Flash} & Frontier & \edit{0.218} & \edit{0.364} & \edit{6.56$^{*}$} & \edit{9.36\phantom{$^{*}$}} & \edit{11.55$^{\dagger}$} \\
    Tit-for-tat & Rule-based & 0.216 & 0.355 & \edit{5.91}$^{*}$ & 8.86\phantom{$^{*}$} & \edit{11.83}$^{\dagger}$ \\
    GPT-5.6 & Frontier & \edit{0.211} & \edit{0.309} & \edit{5.67}\phantom{$^{*}$} & \edit{9.33}\phantom{$^{*}$} & \edit{10.12}$^{\dagger}$ \\
    Human sellers (clone) & & 0.205 & 0.436 & 5.16\phantom{$^{*}$} & 9.08\phantom{$^{*}$} & \edit{13.51}\phantom{$^{*}$} \\
    Claude Haiku 4.5 & Frontier & \edit{0.202} & \edit{0.372} & \edit{5.86$^{*}$} & \edit{8.59}\phantom{$^{*}$} & \edit{10.62}$^{\dagger}$ \\
    Boulware & Rule-based & 0.194 & 0.251 & \edit{5.29}\phantom{$^{*}$} & \edit{7.19}$^{\dagger}$ & 9.15$^{\dagger}$ \\
    \edit{Qwen3-4B, untrained} & \edit{Untrained} & \edit{0.152} & \edit{0.394} & \edit{3.68}$^{\dagger}$ & \edit{5.20}$^{\dagger}$ & \edit{5.65}$^{\dagger}$ \\
    \midrule
    \multicolumn{7}{l}{\textit{B. Buyers, by setting of the willingness to pay $v$}} \\
    \edit{RL agent} & \edit{RL} & \edit{0.127} & \edit{0.470} & \edit{12.71$^{*}$} & \edit{10.45$^{*}$} & \edit{9.66$^{*}$} \\
    Boulware & Rule-based & 0.111 & 0.515 & 11.00$^{*}$ & 9.39$^{*}$ & 8.27$^{*}$ \\
    GPT-5.6 & Frontier & \edit{0.108} & \edit{0.477} & \edit{9.32}$^{*}$ & \edit{9.64}$^{*}$ & \edit{7.87}$^{*}$ \\
    \edit{Gemini 3.5 Flash} & Frontier & \edit{0.105} & \edit{0.477} & \edit{9.63$^{*}$} & \edit{8.64$^{*}$} & \edit{6.99$^{*}$} \\
    Tit-for-tat & Rule-based & 0.098 & 0.488 & 10.89$^{*}$ & 9.31$^{*}$ & 7.66$^{*}$ \\
    Linear & Rule-based & 0.092 & 0.572 & 8.85$^{*}$ & 7.70$^{*}$ & 6.34$^{*}$ \\
    Human buyers (clone) & & 0.073 & 0.436 & 7.31\phantom{$^{*}$} & 5.95\phantom{$^{*}$} & 4.33\phantom{$^{*}$} \\
    Conceder & Rule-based & 0.063 & 0.611 & 6.38$^{\dagger}$ & 5.25$^{\dagger}$ & 4.27\phantom{$^{*}$} \\
    Claude Haiku 4.5 & Frontier & \edit{0.058} & \edit{0.426} & \edit{5.53}$^{\dagger}$ & \edit{4.87}$^{\dagger}$ & \edit{4.09}\phantom{$^{*}$} \\
    \edit{Qwen3-4B, untrained} & \edit{Untrained} & \edit{0.017} & \edit{0.353} & \edit{2.38}$^{\dagger}$ & \edit{2.32}$^{\dagger}$ & \edit{1.39}$^{\dagger}$ \\
    \bottomrule
  \end{tabular}

  \medskip
  \begin{minipage}{0.9\linewidth}
    \footnotesize \textit{Notes:} \edit{The version of \cref{tab:surplus} for all three settings of the reservation price.} 5,987 listings. Expected surplus is $U_s$ or $U_b$ in \cref{eq:surplus-objective}, averaged over the three settings; listings count equally. Deal rate is at the middle setting. Surplus per listing is $p - c$ for sellers and $v - p$ for buyers in dollars, zero without a deal, at the high, middle, and low settings of the reservation price. $^{*}$ and $^{\dagger}$: above and below the human row at the same setting, with a 95 percent confidence interval for the difference, from a bootstrap paired by listing, that excludes zero. Rows are sorted by expected surplus. \edit{Draws per listing and prompts as in \cref{tab:surplus}.}
  \end{minipage}
\end{table}

\subsection{The Welfare Comparisons at the Ends of the Band}
\label{app:welfare-bands}

\Cref{fig:welfare} takes the clone's distribution at the midpoint of its band. \Cref{tab:welfare-bands} recomputes the clone's inferred surplus at the lower and the upper envelope of the band, with the \edit{bargaining agent} at its own middle setting, so that only the clone's assumed value or cost changes. \edit{The levels move, the comparisons hardly do: at every end the RL agent raises total surplus by about a third as a seller and by about 30 percent as a buyer, Gemini 3.5 Flash as a seller lowers it by 14 to 16 percent, and the \edit{bargaining agents} rank the same by the surplus they leave the clone.} The one comparison that depends on the end is what the RL agent as a buyer leaves the seller: more than human buyers do when the seller's cost is low, the same at the middle, and about a quarter less when it is high. The clone seller's figures move most because its probed cost distribution is wider than the buyers' value distribution.

\begin{table}[htbp]
  \centering
  \small
  \caption{The clone's surplus at the low, middle, and high ends of its band, in dollars per listing}
  \label{tab:welfare-bands}
  \begin{tabular}{lccc@{\hspace{2em}}ccc}
    \toprule
    & \multicolumn{3}{c}{\textit{A. Clone buyer, facing the \edit{bargaining agent} as seller}} & \multicolumn{3}{c}{\textit{B. Clone seller, facing it as buyer}} \\
    \cmidrule(lr){2-4} \cmidrule(l){5-7}
    \edit{Bargaining agent} & Low $v$ & Mid & High $v$ & Low $c$ & Mid & High $c$ \\
    \midrule
    RL agent & 4.84 & 6.81 & 8.44 & 15.11 & 9.07 & 3.96 \\
    Conceder & 3.75 & 5.47 & 6.80 & 24.70 & 16.04 & 8.65 \\
    Linear & 2.69 & 4.06 & 5.07 & 21.87 & 13.85 & 6.87 \\
    Gemini 3.5 Flash & 2.13 & 3.40 & 4.33 & 15.94 & 10.04 & 4.87 \\
    Tit-for-tat & 2.30 & 3.54 & 4.42 & 19.07 & 11.51 & 4.93 \\
    GPT-5.6 & 1.22 & 2.09 & 2.61 & 16.58 & 10.34 & 4.94 \\
    Claude Haiku 4.5 & 1.96 & 3.04 & 3.75 & 15.33 & 10.12 & 5.57 \\
    Boulware & 0.87 & 1.44 & 1.74 & 18.05 & 11.47 & 5.75 \\
    Humans (clone) & 4.33 & 5.95 & 7.31 & 13.51 & 9.08 & 5.16 \\
    Qwen3-4B, untrained & 5.41 & 6.93 & 8.21 & 12.63 & 8.94 & 5.61 \\
    \bottomrule
  \end{tabular}

  \medskip
  \begin{minipage}{0.95\linewidth}
    \footnotesize \textit{Notes:} 5,987 listings. The \edit{bargaining agent} plays at its own middle setting throughout; the clone on the other side has no drawn reservation price, so its surplus is inferred over its probed distribution, cut at the deal price, at the lower envelope, the midpoint, and the upper envelope of the band. Low and high refer to the clone's value in Panel A and to its cost in Panel B: a low value means less surplus for the clone buyer, a low cost more for the clone seller. The middle columns are the clone's surplus behind \cref{fig:welfare}. In the human rows both sides are the clone, with the human side's own surplus held at its middle setting.
  \end{minipage}
\end{table}

\subsection{\edit{How the Sessions End}}
\edit{\Cref{tab:behaviour} reports the numbers behind \cref{fig:endings}: how the \edit{sessions} end when the RL agent, Gemini 3.5 Flash or the human traders take each side.}
\begin{table}[htbp]
  \centering
  \small
  \caption{How the simulated \edit{sessions} end, with the \edit{bargaining agent} as the seller and as the buyer}
  \label{tab:behaviour}
  \setlength{\tabcolsep}{5pt}
  \begin{tabular}{lccc@{\hspace{2em}}ccc}
    \toprule
    & \multicolumn{3}{c}{\textit{A. As the seller}} & \multicolumn{3}{c}{\textit{B. As the buyer}} \\
    \cmidrule(lr){2-4} \cmidrule(l){5-7}
    & RL & Gemini & & RL & Gemini & \\
    & agent & 3.5 Flash & Humans & agent & 3.5 Flash & Humans \\
    \midrule
    Buyer accepts (\%) & 13.0 & 32.1 & 5.7 & 14.1 & 9.0 & 5.7 \\
    Seller accepts (\%) & 34.7 & 4.1 & 36.5 & 32.8 & 38.5 & 36.5 \\
    Deal rate (\%) & 47.7 & 36.2 & 42.2 & 46.9 & 47.5 & 42.2 \\
    Buyer quits (\%) & 49.1 & 63.6 & 43.0 & 26.6 & 24.2 & 43.0 \\
    Seller quits (\%) & 3.1 & 0.2 & 14.7 & 26.5 & 28.2 & 14.7 \\
    Deal price (\% of list) & 82.9 & 88.1 & 78.8 & 66.4 & 71.1 & 78.8 \\
    Seller's first counteroffer (median minutes) & 4 & \edit{25} & \edit{58} & -- & -- & -- \\
    \bottomrule
  \end{tabular}

  \medskip
  \begin{minipage}{0.95\linewidth}
    \footnotesize \textit{Notes:} The RL agent and Gemini 3.5 Flash play one side against the clone on the 5,987 listings, with the three settings of the reservation price pooled; the other side's moves in their columns are the clone's. Humans: \edit{the} 968,541 real \edit{sessions} \edit{of the training sample with a list price of at most \$10,000, as in the simulations,} both sides real, the same in both panels. A side quits when its move ends the \edit{session} without a deal, a buyer's decline of a counteroffer included.
  \end{minipage}
\end{table}

\begin{table}[htbp]
  \centering
  \small
  \caption{\edit{How the \edit{sessions} end, for every \edit{bargaining agent}}}
  \label{tab:behaviour-all}
  \setlength{\tabcolsep}{5pt}
  \begingroup\color{red}
  \begin{tabular}{lcccc@{\hspace{2em}}ccc}
    \toprule
    & \multicolumn{4}{c}{\textit{A. As the seller}} & \multicolumn{3}{c}{\textit{B. As the buyer}} \\
    \cmidrule(lr){2-5} \cmidrule(l){6-8}
    & Deal & Seller & Seller & Deal & Deal & Buyer & Deal \\
    & rate & accepts & quits & price & rate & quits & price \\
    \midrule
    RL agent & 47.7 & 34.7 & 3.1 & 82.9 & 46.9 & 26.6 & 66.4 \\
    Gemini 3.5 Flash & 36.2 & 4.1 & 0.2 & 88.1 & 47.5 & 24.2 & 71.1 \\
    GPT-5.6 & 31.6 & 2.5 & 0.1 & 90.8 & 46.9 & 21.0 & 69.1 \\
    Boulware & 25.3 & 6.6 & 0.0 & 94.3 & 51.6 & 14.1 & 68.9 \\
    Conceder & 40.9 & 18.2 & 0.0 & 85.7 & 60.9 & 12.3 & 79.1 \\
    Linear & 36.2 & 15.3 & 0.1 & 88.4 & 56.9 & 13.6 & 73.7 \\
    Tit-for-tat & 35.6 & 15.4 & 0.0 & 88.7 & 48.7 & 21.4 & 68.4 \\
    Humans & 42.2 & 36.5 & 14.7 & 78.8 & 42.2 & 43.0 & 78.8 \\
    \bottomrule
  \end{tabular}
  \endgroup

  \medskip
  \begin{minipage}{0.95\linewidth}
    \footnotesize \edit{\textit{Notes:} Percent of \edit{sessions}, and the deal price in percent of the list price among deals, as in \cref{tab:behaviour}, whose RL agent, Gemini 3.5 Flash and human rows are repeated here. Each \edit{bargaining agent} plays one side against the clone on the 5,987 listings, with the three settings of the reservation price pooled; the frontier models use the base prompt with at most one message, as everywhere in the main text. The rule-based strategies decline only when their offers run out (\cref{app:negotiators}), so the quits in their rows are those declines.}
  \end{minipage}
\end{table}

\subsection{\edit{Answering a Buyer's Message}}
\label{app:msg-opening}
\edit{\Cref{tab:msg-opening-detail} reports the experiment of \cref{subsec:language} in full: the talking seller against the silent one, with the paired difference and its interval, after a buyer's opening with a message and after the same opening with the message removed. In dollars, the talking seller earns \$0.86 more per \edit{session} after a buyer's message, 4.5 percent more, and nothing more after the same opening without it. The dollar gain is less precise than the gain in surplus, because dollars weight the expensive listings heavily, so the text reports the surplus.}

\begin{table}[htbp]
  \centering
  \small
  \caption{\edit{The talking and the silent RL seller after a buyer's opening with a message, in full}}
  \label{tab:msg-opening-detail}
  \begingroup\color{red}
  \begin{tabular}{lccc}
    \toprule
    & Talking & Silent & Talking $-$ silent \\
    \midrule
    \multicolumn{4}{@{}l}{\textit{A. Buyer opened with a message}} \\
    Expected surplus & 0.310 & 0.290 & $+$0.020 \,($+$0.014, $+$0.026) \\
    Deal rate (\%) & 51.6 & 48.0 & $+$3.6 \,($+$2.7, $+$4.5) \\
    Seller's surplus per \edit{session} (\$) & 20.05 & 19.19 & $+$0.86 \,($+$0.31, $+$1.46) \\
    Deal price (\% of list) & 84.4 & 83.8 & \\
    Seller's first counteroffer (\% of list) & 92.0 & 91.7 & \\
    Seller writes a message (\% of \edit{sessions}) & 69.0 & -- & \\
    \addlinespace
    \multicolumn{4}{@{}l}{\quad\textit{Buyer's answer to the first counteroffer (\%)}} \\
    \quad Walks away at once & 47.4 & 59.9 & $-$12.4 \,($-$14.0, $-$10.8) \\
    \quad Stays in the \edit{session} & 33.8 & 20.3 & $+$13.4 \,($+$12.0, $+$14.8) \\
    \quad Accepts & 18.8 & 19.8 & $-$1.0 \,($-$2.1, $+$0.2) \\
    \addlinespace
    \multicolumn{4}{@{}l}{\quad\textit{Of the buyers who stay (\%)}} \\
    \quad Reach a deal & 48.6 & 43.2 & $+$5.3 \,($+$2.2, $+$8.4) \\
    \quad Walk away later & 49.8 & 56.1 & $-$6.3 \,($-$9.4, $-$3.1) \\
    \midrule
    \multicolumn{4}{@{}l}{\textit{B. Same opening, message removed}} \\
    Expected surplus & 0.295 & 0.287 & $+$0.008 \,($+$0.003, $+$0.013) \\
    Deal rate (\%) & 48.8 & 48.2 & $+$0.6 \,($-$0.3, $+$1.5) \\
    Seller's surplus per \edit{session} (\$) & 19.15 & 19.16 & $-$0.02 \,($-$1.26, $+$1.16) \\
    Deal price (\% of list) & 83.9 & 83.7 & \\
    Seller's first counteroffer (\% of list) & 92.2 & 92.2 & \\
    Seller writes a message (\% of \edit{sessions}) & 28.6 & -- & \\
    \addlinespace
    \multicolumn{4}{@{}l}{\quad\textit{Buyer's answer to the first counteroffer (\%)}} \\
    \quad Walks away at once & 55.4 & 54.4 & $+$1.0 \,($-$0.4, $+$2.5) \\
    \quad Stays in the \edit{session} & 29.2 & 32.9 & $-$3.6 \,($-$5.1, $-$2.2) \\
    \quad Accepts & 15.4 & 12.8 & $+$2.6 \,($+$1.6, $+$3.6) \\
    \addlinespace
    \multicolumn{4}{@{}l}{\quad\textit{Of the buyers who stay (\%)}} \\
    \quad Reach a deal & 52.3 & 51.9 & $+$0.4 \,($-$2.3, $+$3.1) \\
    \quad Walk away later & 47.5 & 47.7 & $-$0.3 \,($-$3.0, $+$2.5) \\
    \bottomrule
  \end{tabular}
  \endgroup

  \medskip
  \begin{minipage}{0.9\linewidth}
    \footnotesize \edit{\textit{Notes:} 1,972 listings, five \edit{sessions} each (9,860), at the middle setting of the seller's cost. The openings are those of 30 draws of the clone's opening on each listing of \cref{sec:performance} that carry a message, 1.5 percent of the draws; a listing with fewer than five reuses them in turn; the dollar rows use the 9,790 \edit{sessions} on listings of at most \$10,000. Deal price is among deals. The talking seller writes on 97 percent of its first counteroffers after a buyer's message and on 32 percent after the same opening without one. Differences are paired by opening; 95 percent intervals in parentheses, from a bootstrap over listings with the five \edit{sessions} of a listing drawn together. The buyer's answers are shares of the first counteroffers, about 70 percent of \edit{sessions} for both sellers; a walk-away and a decline both end the \edit{session}. The rest of the buyers who stay end when the seller quits. Over all the \edit{sessions} of \cref{sec:performance}, with one opening drawn per listing, the talking seller earns $+$0.006 ($-$0.004, $+$0.015) more than the silent one.}
  \end{minipage}
\end{table}

\FloatBarrier
\section{Are the Simulated Moves Realistic?}
\label{app:realism}

\providecommand{\edit}[1]{\textcolor{red}{#1}}
\begingroup\color{red}
The evaluation clone learned how traders answer the moves that human traders make. Its answers to moves that humans never make are an extrapolation, and a \edit{bargaining agent} could score well by exploiting them. This appendix describes how we check that the \edit{bargaining agents} of \cref{sec:performance} make the moves that humans make. By the measure below, 1.2 percent of real seller moves are unusual; every seller but the untrained Qwen3-4B makes unusual moves in 1.1 to 1.8 percent of its moves, and none owes more than 3.3 percent of its surplus to \edit{sessions} that contain one.

\paragraph{Sellers.}
We describe the situation of a seller's move by the number of counteroffers it has made, the buyer's opening and latest offers, the seller's standing price, the gap between the two sides, the buyer's last concession, the list price, and the age of the listing, and we describe the move by its kind (accept, counter, decline, or walk away) and, for a counteroffer, by whether it holds, raises, or lowers the price and by how much. For each move we find the 1,000 real seller moves made in the most similar situations, among 1,326,814 real seller moves, and compute the share of them that are of the same kind and, for a counteroffer, of the same price class. A move is \emph{unusual} if this share is below the first percentile of the same share for real moves, which we compute by scoring 30,000 real moves, each against the others. By construction, about 1 percent of real moves are unusual; the realized share is 1.2 percent. \Cref{tab:app-realism} reports the share of unusual moves for each seller, and the share of its expected surplus that comes from \edit{sessions} containing at least one. \edit{The exception is the untrained Qwen3-4B: most of its unusual moves are first counteroffers that give up too much of the room or none of it, which are rare among real sellers.}

\begin{table}[htbp]
  \centering
  \small
  \caption{How often the \edit{bargaining agents}' moves are unusual}
  \label{tab:app-realism}
  \begin{tabular}{@{}lcc@{\hspace{2em}}lcc@{}}
    \toprule
    \multicolumn{3}{@{}c}{\textit{A. Sellers}} & \multicolumn{3}{c@{}}{\textit{B. Buyers}} \\
    \cmidrule(r{2em}){1-3} \cmidrule{4-6}
    & Unusual & Surplus from & & Unusual & Surplus from \\
    \edit{Bargaining agent} & moves & such \edit{sessions} & \edit{Bargaining agent} & moves & such \edit{sessions} \\
    \midrule
    RL agent & 1.4\% & 1.2\% & RL agent & 0.3\% & 1.3\% \\
    RL policy alone & 1.3\% & 1.4\% & RL policy alone & 0.3\% & 1.4\% \\
    \edit{Conceder} & \edit{1.8\%} & \edit{2.6\%} & \edit{Boulware} & \edit{5.7\%} & \edit{5.4\%} \\
    \edit{Linear} & \edit{1.5\%} & \edit{2.5\%} & \edit{GPT-5.6} & \edit{1.1\%} & \edit{0.6\%} \\
    \edit{Gemini 3.5 Flash} & \edit{1.1\%} & \edit{1.6\%} & \edit{Gemini 3.5 Flash} & \edit{0.5\%} & \edit{0.3\%} \\
    Tit-for-tat & 1.3\% & 1.1\% & Tit-for-tat & 1.5\% & 1.6\% \\
    \edit{GPT-5.6} & \edit{1.2\%} & \edit{2.0\%} & \edit{Linear} & \edit{1.3\%} & \edit{0.4\%} \\
    \edit{Claude Haiku 4.5} & \edit{1.6\%} & \edit{3.3\%} & \edit{Conceder} & \edit{1.3\%} & \edit{0.4\%} \\
    \edit{Boulware} & \edit{1.4\%} & \edit{1.9\%} & \edit{Claude Haiku 4.5} & \edit{4.5\%} & \edit{1.4\%} \\
    \edit{Qwen3-4B, untrained} & \edit{19.1\%} & \edit{20.6\%} & \edit{Qwen3-4B, untrained} & \edit{3.6\%} & \edit{0.4\%} \\
    Distilled from Gemini & 0.9\% & 1.3\% & Distilled from Gemini & 1.4\% & 1.2\% \\
    \addlinespace
    \multicolumn{3}{@{}l}{\edit{\textit{Full prompt, at most one message}}} & \multicolumn{3}{l@{}}{\edit{\textit{Full prompt, at most one message}}} \\
    \edit{Gemini 3.5 Flash} & \edit{0.7\%} & \edit{0.9\%} & \edit{Gemini 3.5 Flash} & \edit{0.8\%} & \edit{0.4\%} \\
    \edit{GPT-5.6} & \edit{1.0\%} & \edit{1.6\%} & \edit{GPT-5.6} & \edit{1.4\%} & \edit{2.3\%} \\
    \edit{Claude Haiku 4.5} & \edit{1.0\%} & \edit{1.2\%} & \edit{Claude Haiku 4.5} & \edit{3.2\%} & \edit{3.6\%} \\
    \addlinespace
    Human sellers & 1.2\% & & Human buyers & 1.7\% & \\
    \bottomrule
  \end{tabular}

  \medskip
  \begin{minipage}{0.92\linewidth}
    \footnotesize \textit{Notes:} \edit{Sessions} against the evaluation clone, in the order of \cref{tab:app-surplus-all}. Panel A: share of a seller's moves that are unusual (see text), and share of its expected surplus that comes from \edit{sessions} with at least one unusual move; human sellers are 30,000 real moves, each scored against the others. Panel B: the same for buyers, whose moves are scored against 1,765,933 real buyer moves, including their opening offers; the surplus column is the share of the buyer's score; human buyers are 30,000 real buyer moves, each scored against the others. \edit{In the upper rows, the frontier models and the untrained Qwen3-4B use the base prompt and may send one message, as in \cref{tab:surplus}; under ``Full prompt'', the frontier models use the full prompt, again with at most one message. The model distilled from Gemini 3.5 Flash is reported in \cref{app:negotiators}.}
  \end{minipage}
\end{table}

\paragraph{Buyers.}
We score every buyer move in the same way, against the 1,000 real buyer moves made in the most similar situations, the opening offer included; for the opening, the situation is the listing. By this measure, 1.7 percent of real buyer moves are unusual. Most buyers make unusual moves less often than that (\cref{tab:app-realism}); Boulware, the most frequent exception (5.7 percent), makes small, steady raises late in a \edit{session}, which are rare among real buyers. A buyer's most consequential move is its opening offer, and here one \edit{bargaining agent} stands out. The trained buyer opens below 42 percent of the list price in 45 percent of its \edit{sessions}, against 10 percent for human buyers; with search, it does so in 36 percent. These openings are low but not outlandish (0.2 percent fall below 30 percent of the list price, against 3.6 percent for human buyers), and they are common enough in the data for the clone to have learned how sellers answer them: real sellers decline 67 percent of openings below 42 percent of the list price, and the evaluation clone, answering the trained buyer, 59 percent.

\paragraph{Messages.}
We compare the messages of the \edit{bargaining agents} that write them with real messages in two ways. The first is what a message does: each message carries the strategy labels of \cref{app:labels}, and we measure the distance between a \edit{bargaining agent}'s mix of labels and that of real messages by half the sum of the absolute differences in the share of messages carrying each label, which is zero for the same mix. The second is how a message reads: its average negative log-likelihood per token under the base model, Qwen3-4B, which is lower for smoother, more predictable text. The trained \edit{bargaining agents}' messages are the closest to real ones on both counts. Their label mix is at a distance of 0.63 to 0.66 from that of real sellers, against 0.90 to 1.55 for the other \edit{bargaining agents} that write messages, and at 0.34 to 0.35 from that of real buyers, against 0.99 to 1.44. Gemini and its distilled model mostly argue from the value of the item, which real sellers do in 10 percent of their messages and the distilled seller in 98 percent. The trained seller's messages read like those of real sellers (a negative log-likelihood of 4.2 per token, against 4.2), while Gemini's and the distilled seller's are smoother (3.7 to 3.8), in the register of a language model rather than of a person\edit{; those of GPT-5.6 and Claude Haiku 4.5 are in between (4.0 and 4.1). The untrained Qwen3-4B's are the smoothest (3.2) because it repeats itself: only half of its messages as a seller, and 5 percent as a buyer, differ from one another}.
\endgroup

\FloatBarrier
\section{Gains by Category and Profile}
\label{app:breakdown}
\edit{This appendix gives the numbers behind the comparison by trader experience in \cref{sec:performance} (\cref{fig:who-gains}), and further splits by the item's category and price. \Cref{tab:breakdown} gives the \edit{bargaining agents}' gains over the real traders by category, and \cref{tab:profile} the premiums of the traders' profiles, for the real traders and for the \edit{bargaining agents} on the same listings. The benchmark numbers are at the middle setting of the reservation price.}

\begingroup\color{red}
Some further numbers. \textit{Business sellers} accept the buyer's opening offer in 42 percent of their \edit{sessions}, against 31 percent for other sellers, and close 55 percent, against 43; the RL agent's gain over the human seller is \edit{0.026} on their listings and \edit{0.075} on the others, a difference of \edit{0.049 (0.028 to 0.071)}. \textit{Cheap items:} the RL agent gains most on the cheapest fifth of listings within their category (median list price \$11), \edit{0.094} over the human seller and \edit{0.082} over the human buyer, against \edit{0.054} and \edit{0.031} on the most expensive fifth (median \$325).
\endgroup

\begin{table}[htbp]
  \centering
  \small\color{red}
  \caption{Gains by category}
  \label{tab:breakdown}
  \setlength{\tabcolsep}{4pt}
  \begin{tabular}{@{}lcccccccc@{}}
    \toprule
    & \multicolumn{4}{c}{Benchmark (\cref{sec:performance})} & \multicolumn{3}{c}{Round trip (\cref{subsec:arbitrage})} \\
    \cmidrule(lr){2-5}\cmidrule(lr){6-8}
    & & \multicolumn{2}{c}{Seller} & Buyer & & \multicolumn{2}{c}{Profit, \% of list} \\
    \cmidrule(lr){3-4}\cmidrule(lr){7-8}
    Category & Listings & $-$ human & $-$ Gemini & $-$ human & Listings & RL agent & Gemini \\
    \midrule
    Business \& industrial & 255 & \edit{0.106} & \edit{0.059} & \edit{0.078} & 49 & 12.7 & \edit{8.1} \\
    Computers \& networking & 338 & \edit{0.092} & \edit{0.071} & \edit{0.045} & 50 & 5.6 & \edit{2.8} \\
    Toys \& hobbies & 967 & \edit{0.083} & \edit{0.058} & \edit{0.046} & 50 & 5.8 & \edit{4.1} \\
    Home \& garden & 463 & \edit{0.079} & \edit{0.055} & \edit{0.050} & 50 & 7.5 & \edit{4.8} \\
    Sports cards \& memorabilia & 978 & \edit{0.068} & \edit{0.050} & \edit{0.052} & 49 & 7.8 & \edit{1.6} \\
    Collectibles & 952 & \edit{0.066} & \edit{0.059} & \edit{0.076} & 50 & 14.5 & \edit{9.5} \\
    Health \& beauty & 291 & \edit{0.059} & \edit{0.064} & \edit{0.050} & 50 & 7.4 & \edit{3.8} \\
    Sporting goods & 392 & \edit{0.056} & \edit{0.046} & \edit{0.048} & 50 & 7.2 & \edit{3.5} \\
    Jewelry \& watches & 370 & \edit{0.049} & \edit{0.066} & \edit{0.073} & 48 & 10.2 & \edit{5.2} \\
    Clothing, shoes \& accessories & 981 & \edit{0.048} & \edit{0.079} & \edit{0.082} & 50 & 13.0 & \edit{7.6} \\
    \midrule
    All & 5,987 & \edit{0.068} & \edit{0.061} & \edit{0.061} & 496 & 9.2 & \edit{5.1} \\
    \bottomrule
  \end{tabular}

  \medskip
  \begin{minipage}{0.95\linewidth}
    \footnotesize \textit{Notes:} Benchmark: the expected surplus of the RL agent as a seller minus that of the human seller and of Gemini 3.5 Flash \edit{(base prompt, at most one message)} on the same listings, and as a buyer minus that of the human buyer, \edit{at the middle setting of the reservation price}. The human traders are the real \edit{sessions} on each listing, scored by inference as the human benchmark of \cref{tab:surplus}; they score slightly differently from the evaluation clone, so the differences in the last row are not those of \cref{sec:performance}. Round trip: profit with four resale attempts (\cref{eq:roundtrip}) of the RL agent and of Gemini 3.5 Flash, \edit{with the base prompt and at most one message, as in \cref{tab:surplus}}. Rows are sorted by the RL agent's gain over the human seller.
  \end{minipage}
\end{table}

\begin{table}[htbp]
  \centering
  \small\color{red}
  \caption{Premiums of the traders' profiles}
  \label{tab:profile}
  \begin{tabular}{@{}lccccc@{}}
    \toprule
    & Real & RL & RL policy & Gemini & Evaluation \\
    Experienced group & traders & agent & alone & 3.5 Flash & clone \\
    \midrule
    \multicolumn{6}{l}{\textit{A. Seller's surplus, by the seller's profile}} \\
    Business seller & \edit{0.040$^{*}$} & \edit{$-$0.010\phantom{$^{*}$}} & \edit{0.006\phantom{$^{*}$}} & \edit{$-$0.014\phantom{$^{*}$}} & \edit{0.023$^{*}$} \\
    Feedback ratings & \edit{0.067$^{*}$} & \edit{0.005\phantom{$^{*}$}} & \edit{0.026$^{*}$} & \edit{0.009\phantom{$^{*}$}} & \edit{0.051$^{*}$} \\
    Top Rated & \edit{0.019$^{*}$} & \edit{$-$0.003\phantom{$^{*}$}} & \edit{0.008$^{*}$} & \edit{0.004\phantom{$^{*}$}} & \edit{0.015$^{*}$} \\
    Transactions, 12 months & \edit{0.011\phantom{$^{*}$}} & \edit{0.005\phantom{$^{*}$}} & \edit{0.008\phantom{$^{*}$}} & \edit{0.018$^{*}$} & \edit{0.014$^{*}$} \\
    Tenure & \edit{0.017\phantom{$^{*}$}} & \edit{$-$0.006\phantom{$^{*}$}} & \edit{0.011$^{*}$} & \edit{0.005\phantom{$^{*}$}} & \edit{0.025$^{*}$} \\
    \midrule
    \multicolumn{6}{l}{\textit{B. Buyer's surplus, by the buyer's profile}} \\
    Feedback ratings & \edit{0.015$^{*}$} & \edit{0.036$^{*}$} & \edit{0.036$^{*}$} & \edit{0.028$^{*}$} & \edit{0.013$^{*}$} \\
    Tenure & \edit{0.012$^{*}$} & \edit{0.022$^{*}$} & \edit{0.030$^{*}$} & \edit{0.023$^{*}$} & \edit{0.009$^{*}$} \\
    Transactions, 12 months & \edit{0.018$^{*}$} & \edit{0.033$^{*}$} & \edit{0.028$^{*}$} & \edit{0.024$^{*}$} & \edit{0.013$^{*}$} \\
    Spending, 12 months & \edit{0.021$^{*}$} & \edit{0.039$^{*}$} & \edit{0.040$^{*}$} & \edit{0.028$^{*}$} & \edit{0.015$^{*}$} \\
    \midrule
    \multicolumn{6}{l}{\textit{C. Seller's surplus, by the buyer's profile}} \\
    Feedback ratings & \edit{0.054$^{*}$} & \edit{0.044$^{*}$} & \edit{0.052$^{*}$} & \edit{0.050$^{*}$} & \edit{0.047$^{*}$} \\
    Tenure & \edit{0.046$^{*}$} & \edit{0.060$^{*}$} & \edit{0.066$^{*}$} & \edit{0.072$^{*}$} & \edit{0.054$^{*}$} \\
    Transactions, 12 months & \edit{0.036$^{*}$} & \edit{0.022$^{*}$} & \edit{0.022$^{*}$} & \edit{0.031$^{*}$} & \edit{0.022$^{*}$} \\
    Spending, 12 months & \edit{0.037$^{*}$} & \edit{0.058$^{*}$} & \edit{0.051$^{*}$} & \edit{0.064$^{*}$} & \edit{0.033$^{*}$} \\
    \bottomrule
  \end{tabular}

  \medskip
  \begin{minipage}{0.95\linewidth}
    \footnotesize \textit{Notes:} 5,987 listings. Each entry is the difference in expected surplus, \edit{at the middle setting of the reservation price}, between the experienced group and the rest, estimated by regression with a dummy for each category and quintile of the list price within it: business against other sellers, Top Rated against other sellers, and otherwise the top against the bottom quarter. Real traders: the real \edit{sessions} on the listings, scored as the human benchmark of \cref{tab:surplus}. The other columns are the \edit{bargaining agents}, and the evaluation clone playing both sides, on the same listings, so they measure what comes with the listing rather than with the trader. $^{*}$: 95 percent confidence interval, from robust standard errors, that excludes zero.
  \end{minipage}
\end{table}

\FloatBarrier
\section{Head to Head}
\label{app:h2h}

\edit{In \cref{sec:performance} each \edit{bargaining agent} faced the evaluation clone. \Cref{tab:h2h} instead pairs the trained seller with the trained buyer, the policies of the RL agent without its search, each told only its own reservation price, at all nine combinations of the settings of $c$ and $v$, and compares the value they create, $W = v - c$ on a deal and zero otherwise, with the value created when the evaluation clone plays both sides, computed as for the human benchmark. The two trained \edit{bargaining agents} create more value than the clone at every combination, and the gap grows with the room for a deal. They do so by closing more deals, and they split the value they create roughly evenly. A market in which both sides are represented by trained \edit{bargaining agents} would thus be more efficient than the current one, not merely a transfer from one side to the other. Two caveats apply. Neither \edit{bargaining agent} was trained against the other: each was trained against the clone of human traders, and a market in which both sides delegate would, in time, call for \edit{bargaining agents} trained against each other. And this comparison involves no clone, so the human benchmark is the only part of it that rests on the evaluation clone.}

\begin{table}[htbp]
  \centering
  \small
  \caption{\edit{Head to head: the trained seller against the trained buyer}}
  \label{tab:h2h}
  \begin{tabular}{llccccc}
    \toprule
    & & & \multicolumn{3}{c}{\edit{Trained pair (\$ per listing)}} & \edit{Evaluation clone} \\
    \cmidrule(lr){4-6}
    \edit{$c$} & \edit{$v$} & \edit{Deal rate} & \edit{$W$} & \edit{Seller} & \edit{Buyer} & \edit{$W$ (\$)} \\
    \midrule
    \edit{high} & \edit{high} & \edit{0.596} & \edit{15.32$^{*}$} & \edit{6.71} & \edit{8.60} & \edit{12.47} \\
    \edit{high} & \edit{mid} & \edit{0.545} & \edit{12.90$^{*}$} & \edit{6.03} & \edit{6.86} & \edit{11.11} \\
    \edit{high} & \edit{low} & \edit{0.492} & \edit{10.62$^{*}$} & \edit{5.38} & \edit{5.24} & \edit{9.49} \\
    \edit{mid} & \edit{high} & \edit{0.666} & \edit{22.79$^{*}$} & \edit{10.42} & \edit{12.37} & \edit{16.39} \\
    \edit{mid} & \edit{mid} & \edit{0.621} & \edit{19.81$^{*}$} & \edit{9.50} & \edit{10.30} & \edit{15.03} \\
    \edit{mid} & \edit{low} & \edit{0.575} & \edit{16.75$^{*}$} & \edit{8.66} & \edit{8.09} & \edit{13.42} \\
    \edit{low} & \edit{high} & \edit{0.736} & \edit{29.96$^{*}$} & \edit{13.89} & \edit{16.07} & \edit{20.82} \\
    \edit{low} & \edit{mid} & \edit{0.696} & \edit{26.46$^{*}$} & \edit{12.82} & \edit{13.64} & \edit{19.46} \\
    \edit{low} & \edit{low} & \edit{0.656} & \edit{22.88$^{*}$} & \edit{11.75} & \edit{11.13} & \edit{17.84} \\
    \bottomrule
  \end{tabular}

  \medskip
  \begin{minipage}{0.9\linewidth}
    \footnotesize \edit{\textit{Notes:} 5,987 listings, 20 draws per listing and combination. $W = v - c$ on a deal, zero otherwise; seller and buyer columns split it into $p - c$ and $v - p$. The last column is the evaluation clone playing both sides, with $W$ computed as for the human benchmark (deal rate 0.436). $^{*}$: above the clone, with a 95 percent confidence interval for the difference, from a bootstrap paired by listing, that excludes zero. The trained pair is the policy alone, without search.}
  \end{minipage}
\end{table}

\FloatBarrier
\section{The Round-Trip Test}
\label{app:roundtrip}

Running the ideal test on the live market would require buying and reselling a large number of real items. We can instead run exactly the same round trip against the clones, with the clone of the sellers and the clone of the buyers in place of the humans. By \cref{subsec:fit}, we expect the profit against the clones to be a good predictor of the profit against the real market. \edit{As in \cref{sec:performance}, both sides of the market are played by the clone, which none of the \edit{bargaining agents} was built with.}

\paragraph{Implementation.}
Two choices remain, and we make both conservatively, so as to make it harder for the AI pair to turn a profit.

The first choice is the inputs of the two agents. We give the AI buyer a willingness to pay equal to the list price, and the AI seller a cost of zero \edit{at its first attempt}. A buyer that values every item at its list price is naively optimistic about what its partner can resell the item for, and so is willing to pay more on the buy leg than a more careful buyer would.

The second choice is how many chances the AI seller has to resell the item. We allow up to $K = 4$ attempts \edit{in total}. Allowing several attempts is necessary: only about 40 percent of \edit{sessions} in the market end in a deal (\cref{subsec:summary}), so a seller with a single attempt would fail to resell most items, and no seller could turn a profit. At the same time, additional attempts do not make the test lenient. No number of attempts lets the seller sell above the list price, which is the buyer's willingness to pay on the buy leg.

Formally, for each listing $L$ with list price $L_L$, let $q_L$ be the probability that the AI buyer buys the item and $p_L$ the expected price it pays when it does. For the resale, let $R_L^k$ be the expected revenue from reselling with $k$ attempts remaining. We compute it recursively,
\begin{equation}
  R_L^k = \Pr\nolimits_k(\text{deal}) \, \mathbb{E}_k[\text{price} \mid \text{deal}] + \bigl(1 - \Pr\nolimits_k(\text{deal})\bigr) R_L^{k-1},
  \qquad \edit{R_L^{0} = 0,}
  \label{eq:resale}
\end{equation}
where the deal probability and the expected price refer to the AI seller's \edit{session} with the clone of the buyers at that attempt. An item that fails to sell is worth the value of the next attempt. Accordingly, at each attempt the AI seller holds out for at least that value, that is, it \edit{bargains} with a reservation price of $R_L^{k-1}$\edit{, which is zero at the last attempt}. The round-trip profit, normalized by the list price and averaged over the set of listings $\mathcal{L}$, is
\begin{equation}
  \Pi = \frac{1}{|\mathcal{L}|} \sum_{L \in \mathcal{L}} q_L \, \frac{R_L^K - p_L}{L_L}.
  \label{eq:roundtrip}
\end{equation}
\edit{An item the buyer does not buy contributes zero, and a pair that pays more than it can resell for contributes a loss.}

\begingroup\color{red}
We run the test on 496 listings from the benchmark sample of \cref{sec:performance}, those of a random sample of 500 with a list price of at most \$10,000, with 10 \edit{sessions} per listing on the buy leg and at each attempt of the resale. The protocol is that of \cref{sec:performance} (\cref{app:protocol}), with one difference: on the buy leg, a decline by the clone of the sellers does not end the \edit{session}, so that the AI buyer may make a new offer. The language models are told that they are resellers: the buyer that it buys in order to resell and may not pay more than the list price, and the seller that its reservation price is what it expects to net if the sale fails and it tries again. Every \edit{bargaining agent} that is a language model may send one message per \edit{session}.
\endgroup

\begin{figure}[htbp]
  \centering
  \includegraphics[width=0.98\linewidth]{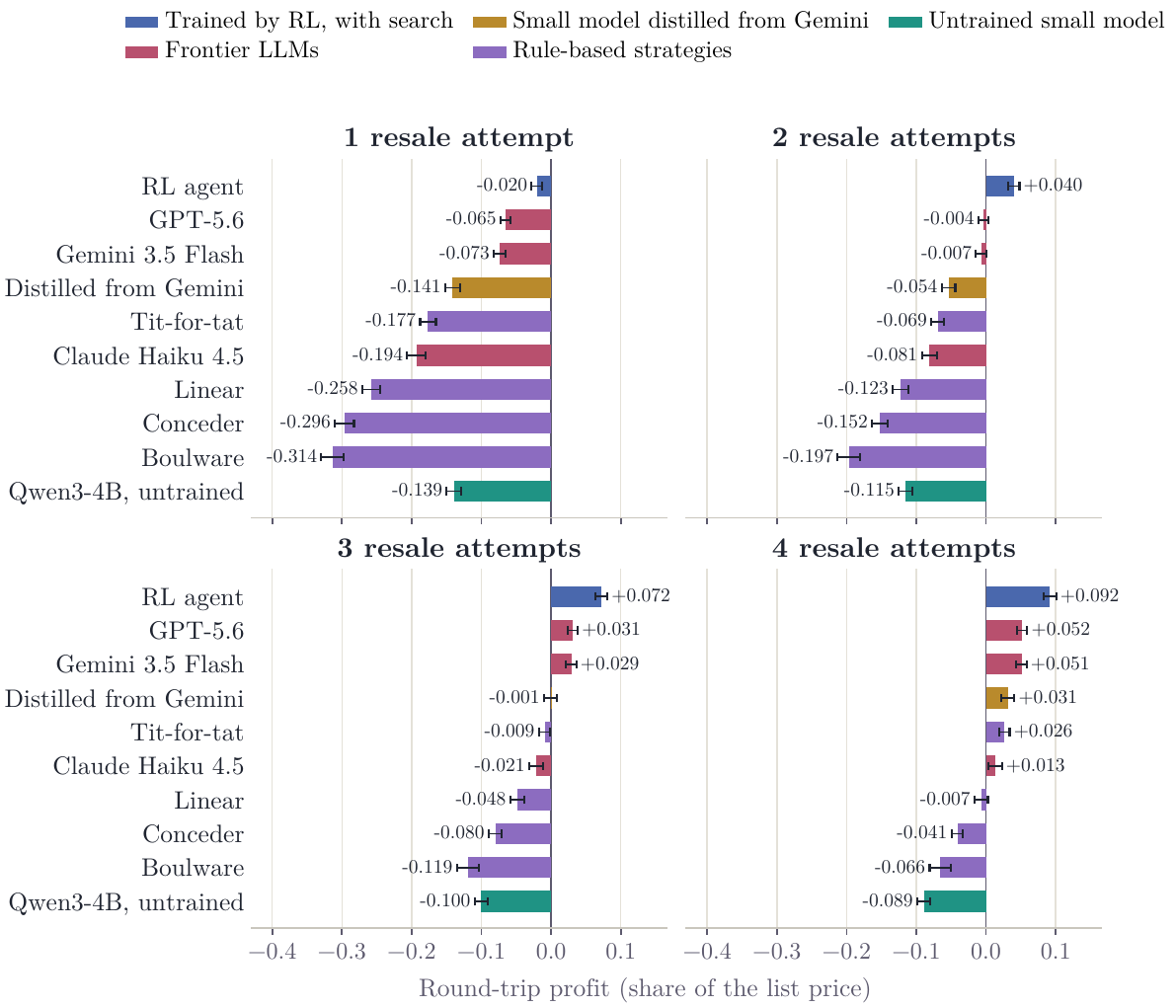}
  \caption{\edit{Round-trip profit by number of resale attempts. Each bar is one \edit{bargaining agent}, playing both the buyer and the seller against the clone, with its 95 percent confidence interval from a bootstrap over listings. Profit is a share of the list price (\cref{eq:roundtrip}). \edit{Bargaining agents} are in the same order in every panel, by their profit with four attempts. 496 listings, 10 \edit{sessions} per listing on the buy leg and at each resale attempt.}}
  \label{fig:roundtrip-results}
\end{figure}

\paragraph{Results for all bargaining agents.}
\begingroup\color{red}
We run the test for the \edit{bargaining agents} of \cref{sec:performance}, with the same \edit{bargaining agent} playing both the buyer and the seller: \edit{the RL agent}; the three frontier LLMs, with the base prompt and at most one message; the model distilled from Gemini; the four rule-based strategies (\cref{app:negotiators}); and Qwen3-4B without training, the base model of the RL agent. \Cref{fig:roundtrip-results} reports the round-trip profit with one to four resale attempts, and \cref{tab:roundtrip} its parts.

With four attempts, the \edit{RL agent earns} the most: 9.2 percent of the list price (95 percent confidence interval 8.3 to 10.1). The best frontier LLMs, Gemini 3.5 Flash and GPT-5.6, earn about 5 percent, and Claude Haiku 4.5 \edit{about 1 percent}. The model distilled from Gemini earns less than the model it imitates, and of the rule-based strategies only Tit-for-tat turns a profit. The untrained Qwen3-4B makes the largest loss, 8.9 percent of the list price (7.9 to 9.9): it buys about a third of the items, as Gemini 3.5 Flash and GPT-5.6 do, but pays 83 percent of the list price for them and resells them for about half of it. The order is close to that of \cref{sec:performance}, and it is obtained here without any inference on reservation prices.

The number of attempts matters. With a single attempt every \edit{bargaining agent} makes a loss, since many of the items it buys fail to sell. Each further attempt resells some of the items that earlier attempts failed to sell, and profits rise for every \edit{bargaining agent}. With two attempts, only the \edit{RL agent turns} a profit.

The \edit{RL agent} and the frontier LLMs profit in different ways. Gemini 3.5 Flash and GPT-5.6 are selective buyers: they buy about a third of the items, cheaply, at under two thirds of the list price, but resell them for less than three quarters of it. The \edit{RL agent buys} nearly twice as often and \edit{pays} more, but \edit{resells} for much more, about 85 percent of the list price. \edit{Its} advantage lies in the resale. Claude Haiku 4.5 and the rule-based strategies buy \edit{about} as often as the \edit{RL agent}, \edit{at about the same price or more,} but resell for less (\cref{tab:roundtrip}).
\endgroup

\subsection{Round-Trip Profit by Number of Resale Attempts}

\begingroup\color{red}
\Cref{tab:roundtrip} reports the round-trip profit of \cref{subsec:arbitrage} for one to four resale attempts, with its parts: the share of items the buyer buys, the price it pays, and what the seller resells them for with four attempts. The test uses 496 listings and 10 \edit{sessions} per listing on the buy leg and at each resale attempt, against the evaluation clone in both seats. \edit{Sessions} in which the \edit{bargaining agent} replies later than the platform allows are dropped (\cref{app:protocol}); one buy-leg \edit{session} of GPT-5.6, which the model provider refused, is missing.

\begin{table}[htbp]
  \centering
  \small\color{red}
  \caption{Round-trip profit by number of resale attempts}
  \label{tab:roundtrip}
  \begin{tabular}{@{}llrrrrrrr@{}}
    \toprule
    & & \multicolumn{4}{c}{\textbf{Profit, by resale attempts}} & \textbf{Bought} & \textbf{Paid} & \textbf{Resold} \\
    \cmidrule(lr){3-6}
    \textbf{\edit{Bargaining agent}} & \textbf{Group} & 1 & 2 & 3 & 4 & (\%) & & (4 att.) \\
    \midrule
    RL agent & Trained & $-$0.020 & 0.040 & 0.072 & 0.092 & 65 & 0.73 & 0.86 \\
    RL policy alone & Trained & $-$0.077 & 0.017 & 0.055 & 0.078 & 58 & 0.72 & 0.83 \\
    GPT-5.6 & Frontier & $-$0.065 & $-$0.004 & 0.031 & 0.052 & 31 & 0.61 & 0.70 \\
    Gemini 3.5 Flash & Frontier & $-$0.073 & $-$0.007 & 0.029 & 0.051 & 34 & 0.64 & 0.73 \\
    Distilled from Gemini & Distilled & $-$0.141 & $-$0.054 & $-$0.001 & 0.031 & 44 & 0.70 & 0.69 \\
    Tit-for-tat & Rule-based & $-$0.177 & $-$0.069 & $-$0.009 & 0.026 & 54 & 0.73 & 0.74 \\
    Claude Haiku 4.5 & Frontier & $-$0.194 & $-$0.081 & $-$0.021 & 0.013 & 56 & 0.76 & 0.73 \\
    Linear & Rule-based & $-$0.258 & $-$0.123 & $-$0.048 & $-$0.007 & 72 & 0.81 & 0.77 \\
    Conceder & Rule-based & $-$0.296 & $-$0.152 & $-$0.080 & $-$0.041 & 78 & 0.85 & 0.79 \\
    Boulware & Rule-based & $-$0.314 & $-$0.197 & $-$0.119 & $-$0.066 & 65 & 0.78 & 0.64 \\
    Qwen3-4B, untrained & Untrained & $-$0.139 & $-$0.115 & $-$0.100 & $-$0.089 & 34 & 0.83 & 0.51 \\
    \bottomrule
  \end{tabular}

  \medskip
  \begin{minipage}{0.92\linewidth}
    \footnotesize \textit{Notes:} Round-trip profit $\Pi$ (\cref{eq:roundtrip}), as a share of the list price, against the evaluation clone in both seats; the same \edit{bargaining agent} plays the buyer and the seller. Bought: the share of items the buyer buys, $q_L$, averaged over listings. Paid: the price it pays, $p_L$, as a share of the list price. Resold: the expected resale revenue with four attempts, $R_L^4$, as a share of the list price. The frontier LLMs and the untrained Qwen3-4B use the base prompt and may send one message in a \edit{session}, as in \cref{tab:surplus}. 496 listings, 10 \edit{sessions} per listing on the buy leg and at each resale attempt. 95 percent confidence intervals from a bootstrap over listings are about $\pm 0.008$ for the trained and frontier \edit{bargaining agents} and up to $\pm 0.016$ for the rule-based ones.
  \end{minipage}
\end{table}
\endgroup

\FloatBarrier

\end{document}